\documentclass[]{bytedance_seed}

\usepackage[toc,page,header]{appendix}

\usepackage{minitoc}
\usepackage{amssymb}
\usepackage{longtable}

\title{FACTO-ACKS2: A charge-density-informed machine learning interatomic potential for reactive electrode-electrolyte interfaces}

\author[1]{Taiping Hu}
\author[1,2,\dagger]{Runze Liu}
\author[1,3,\dagger]{Li Fu}
\author[1]{Chang Han}
\author[1]{Siyuan Liu}
\author[1]{Tianze Zheng}
\author[1]{Sheng Gong}
\author[1,3,\dagger]{Bin Jin}
\author[1]{Xinyan Wang}
\author[1,*]{Wen Yan}
\author[1,*]{Kuang Yu}
\author[1,*]{Shenzhen Xu}

\affiliation[1]{ByteDance Seed}
\affiliation[2]{University of California San Diego}
\affiliation[3]{Peking University}

\contribution[\dagger]{Work done as interns at ByteDance Seed}
\contribution[*]{Corresponding authors}

\abstract{
Machine learning interatomic potentials (MLIPs) have substantially advanced atomistic simulations of bulk materials, yet their application to lithium-ion battery solid-electrolyte interfaces (SEIs) remains challenging. Electrochemical reactions involve charge transfer, interfacial polarization, and variable ionic charge states, thus demanding an explicitly long-range electrostatic interaction formulation, whereas existing electrostatic MLIPs rely either on arbitrary partial-charge partitioning or on latent charges without self-consistent charge equilibration. Here we introduce \textbf{FACTO-ACKS2}, a charge-density-informed framework that couples a local equivariant FACTO model with our proposed core-valence Atom-Condensed Kohn-Sham DFT Approximated to Second Order (ACKS2) nonlocal self-consistent electrostatic module. The framework is trained end-to-end against smeared reciprocal-space charge densities together with total energies and atomic forces, without requiring partition-derived atomic charge labels. We further construct a dataset containing more than 124 thousand interfacial configurations for metallic Li, lithiated graphite, and lithiated silicon anodes, paired with electrolyte formulations covering 3 common lithium salts, 20 primary electrolyte solvents, and 20 additives. Extensive evaluations demonstrate that FACTO-ACKS2 not only achieves high accuracy within explored formulation spaces, but also generalizes robustly across long-timescale reactive trajectories, large-size interfacial systems, and even solvent and additive molecules unseen in our training set. Overall, by integrating reciprocal-space charge density, energy, and force supervision, FACTO-ACKS2 enables predictive, first-principles-accurate simulations of complex electrochemical interfaces while maintaining explicit electronic fidelity. 
}

\date{\today}
\correspondence{Wen Yan at \email{wen.yan@bytedance.com}, Kuang Yu at \email{kuangyu.2025@bytedance.com} and Shenzhen Xu at \email{xushenzhen@bytedance.com}}

\newcommand{\doi}[1]{doi: \begingroup\urlstyle{rm}\href{https://doi.org/#1}{\nolinkurl{#1}}\endgroup}

\begin{document}
\maketitle

%不需要目录就注释掉 注意目录不要和第一页放在一块 要有\newpage
%\newpage
%\tableofcontents
%\newpage

% =========================================================================
% File: sections/introduction.tex
% =========================================================================
\section{Introduction}
\label{sec:intro}
% =========================================================================

The electrochemical performance, rate capability, and calendar life of lithium-ion batteries are fundamentally governed by the microscopic structure and chemical reactivity of the solid-electrolyte interface (SEI)~\cite{Xu2004ChemRev,Xu2014ChemRev}. During initial charging and subsequent cycling, electrolyte salts, solvents, and functional additives undergo competing interfacial reactions~\cite{Peled1979JES,Verma2010EA,Cheng2016AdvSci,Peled2017JES,Takenaka2021AdvMater}. Resolving these elementary reaction pathways and the resulting interfacial morphology requires atomistic simulations that simultaneously achieve quantum-mechanical accuracy for bond breaking and charge redistribution while accessing nanosecond timescales and multi-thousand-atom spatial dimensions. Conventional \textit{ab initio} molecular dynamics (AIMD) based on density functional theory (DFT) has provided valuable mechanistic insights into early-stage interfacial decomposition~\cite{Leung2010PCCP,Kamphaus2019ACSAMI}, yet its cubic computational scaling ($\mathcal{O}(N^3)$) restricts simulations to a few hundred atoms over tens of picoseconds.

Machine learning interatomic potentials (MLIPs) have emerged as a powerful paradigm to overcome this accuracy-efficiency tradeoff by learning high-dimensional potential energy surfaces directly from first-principles reference data~\cite{Behler2007PRL,Zhang2018PRL,Unke2021ChemRev,Batzner2022NatCommun,Batatia2022MACE,Musaelian2023NatCommun,Deng2023NMI,Liao2024ICLR,Park2024JCTC}. Rapid progress in modern MLIPs has enabled atomistic simulations with near-DFT fidelity across diverse materials at orders-of-magnitude lower computational cost than \textit{ab initio} methods. However, mainstream MLIPs predominantly rely on a locality assumption (the nearsightedness principle), decomposing the total energy into atomic contributions governed by finite-ranged local environments, typically using cutoff radii of $5\text{-}6~\text{\AA}$. Although high-capacity local MLIPs can achieve strong energy and force accuracy in charge-neutral phases with strong ionic screening, a purely short-range formulation remains physically incomplete at heterogeneous SEIs: it omits explicit long-range electrostatics beyond local cutoffs, provides no access to spatial charge-density distributions or interfacial charge transfer, and cannot respond to variations in the net electron count~\cite{Anstine2023JPCA}.

Incorporating explicit long-range electrostatic interactions into local MLIPs has therefore attracted growing attention in systems where the long-range electrostatic physics plays a dominant role~\cite{Anstine2023JPCA,Ghasemi2015PRB,Ko2021NatCommun,Unke2021SpookyNet}. Existing electrostatic MLIPs can be categorized along two design perspectives: \textit{how atomic charges are determined and how electrostatic degrees of freedom are supervised}. First, regarding charge determination, one class of models predicts atomic or latent charges directly from finite-cutoff local descriptors via a neural network readout before evaluating Coulomb interactions, without the process of global charge equilibration~\cite{Unke2019JCTC,Song2024JCTC,Cheng2025npj,King2025NatCommun,Kim2025JCTC}. Conversely, nonlocal self-consistent models, such as fourth-generation neural network potentials~\cite{Ghasemi2015PRB,Ko2021NatCommun,Unke2021SpookyNet}, use local features to predict environment-dependent physical parameters (e.g., atomic electronegativities and hardnesses) rather than charges directly, and then determine the atomic charges by self-consistently minimizing a global electrostatic energy functional under charge conservation, thereby enabling nonlocal charge redistribution across the system. However, existing models predominantly adopt the electronegativity equalization method (EEM)~\cite{Mortier1986JACS} or charge equilibration (QEq)~\cite{Rappe1991JPC} method, both of which approximate the nonlocal Kohn-Sham kinetic energy semi-locally and consequently suffer from unphysical fractional-charge dissociation limits~\cite{Chen2007CPL,Verstraelen2013JCP}. The Atom-Condensed Kohn-Sham DFT Approximated to Second Order (ACKS2) model~\cite{Verstraelen2013JCP} resolves this issue by introducing an explicit electronic kinetic energy response term and has been used as the long-range model in a recent electrostatic MLIP developed by Han and Kim~\cite{Han2026JCTC}. Second, regarding supervision strategy, conventional charge-equilibrated MLIPs fit electrostatic parameters explicitly to atomic partial charges derived from empirical partitioning schemes~\cite{Ko2021NatCommun,Unke2021SpookyNet}, introducing inevitable arbitrariness as partial charges are not quantum-mechanical observables~\cite{Meister1994JPC,FonsecaGuerra2004JCC,Wiberg2018JOC,Cho2020CPHC}. Note that Han and Kim~\cite{Han2026JCTC} also used the Hirshfeld charge~\cite{Hirshfeld1977TCA} as fitting labels. Alternatively, latent-charge schemes omit charge-related loss terms and train solely on total energies and forces~\cite{Song2024JCTC,Cheng2025npj,King2025NatCommun,Kim2025JCTC}. While this strategy avoids empirical charge partitioning, the learned latent charges serve merely as internal variables for fitting the potential energy surface, which may not be able to represent physically meaningful charge distributions.

Moreover, the development of a transferable interfacial MLIP is also severely constrained by the scarcity of first-principles training data across the vast combinatorial chemical space of battery electrolytes~\cite{Ko2026AI4S}. Although large-scale datasets and transferable MLIPs have recently been established for organic molecules and liquid electrolytes, such as QRNN~\cite{Dajnowicz2022JPCB}, SPICE~\cite{Eastman2023SciData}, MACE-OFF~\cite{Kovacs2025JACS}, and BAMBOO~\cite{Gong2025NMI}, these efforts remain restricted to non-reactive molecular or bulk-liquid environments. While large-scale solid-liquid interface datasets, notably OC25~\cite{Sahoo2025OC25} and SoLiD26~\cite{Busk2026SoLiD26}, have very recently emerged, they are tailored primarily toward electrocatalytic surfaces in aqueous or simple single-solvent media rather than multi-component battery electrolytes. Consequently, a comprehensive, high-level DFT dataset that systematically captures strong interfacial polarization, reductive ring-opening, defluorination, and radical recombination covering representative anode materials and multi-component electrolyte formulations remains absent.

In this work, we address both methodological and data bottlenecks by introducing \textbf{FACTO-ACKS2}, a charge-density-informed framework that couples the local equivariant FACTO MLIP~\cite{Liu2026FACTO} with our proposed explicit core-valence ACKS2 long-range electrostatic module~\cite{Verstraelen2013JCP}. In the dual-charge ACKS2 implementation, each atom is represented by a fixed point-charge ionic core and a variable Gaussian valence electron distribution, establishing a direct physical correspondence with pseudopotential KS-DFT calculations. Crucially, rather than relying on partitioned atomic partial charges or leaving latent charges unsupervised, we develop a joint optimization strategy that supervises the coupled model end-to-end using Gaussian-smeared reciprocal-space DFT charge densities alongside total energies and atomic forces, avoiding the need for partitioned atomic-charge labels. Furthermore, we curate a comprehensive DFT-$\mathrm{r^2SCAN}$-level~\cite{Furness2020JPCL} anode-electrolyte interfacial reaction dataset spanning three representative anodes (metallic lithium, lithiated graphite, and lithiated silicon), three common lithium salts ($\mathrm{LiPF_6}$, $\mathrm{LiFSI}$, and $\mathrm{LiTFSI}$), 20 solvents and diluents, and 20 electrolyte additives. Extensive benchmarks demonstrate that FACTO-ACKS2 simultaneously achieves first-principles fidelity in energies, forces, and charge densities while generalizing robustly across long-timescale reactive dynamics, extended system sizes, unseen electrolyte molecules, and variable interfacial charge states.
% =========================================================================
% File: sections/methodology principles.tex
% =========================================================================
\section{MethodologicalPrinciples}
\label{sec:methodological_principles}
% =========================================================================

\begin{figure}[!t]
    \centering
    \includegraphics[width=\textwidth]{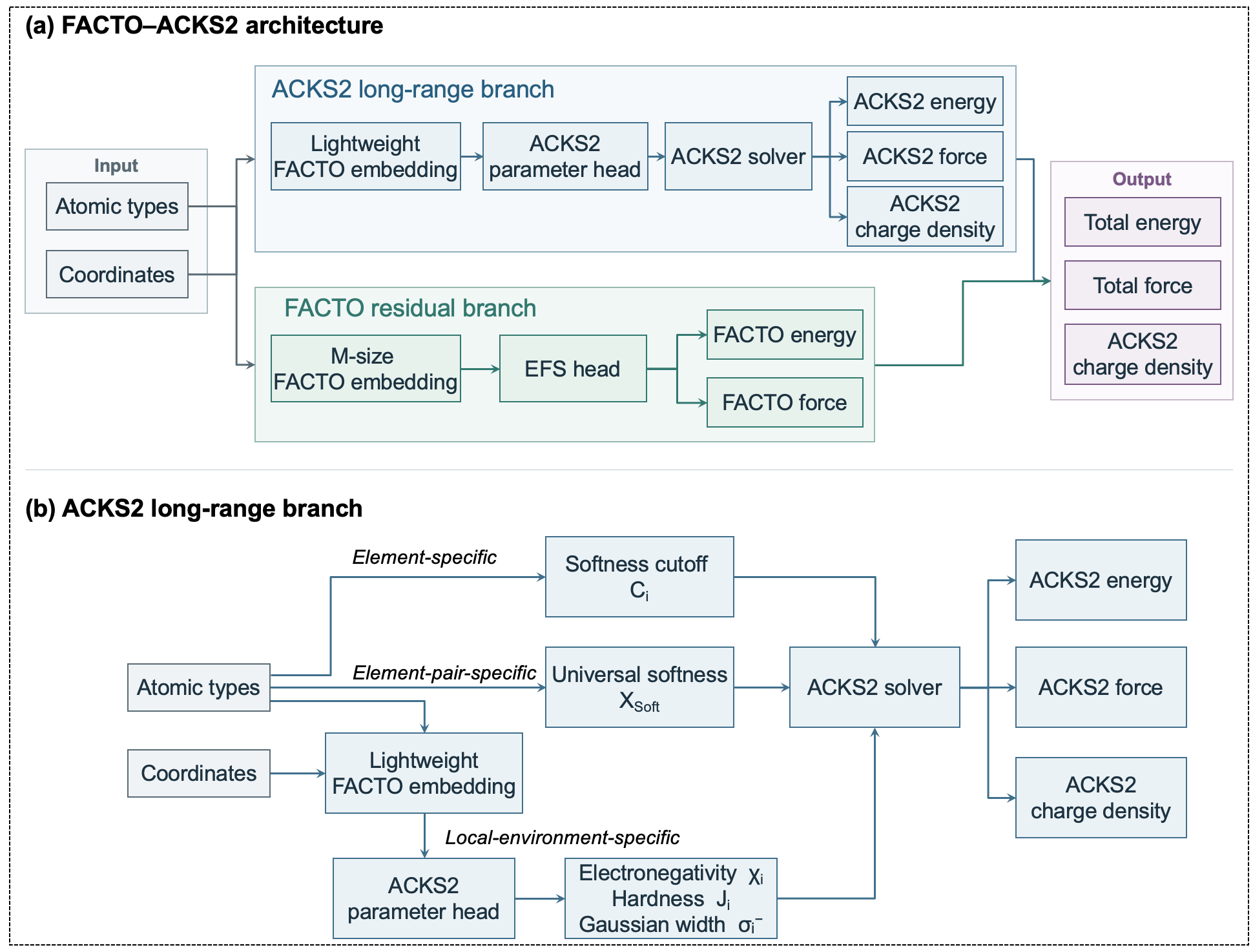}
    \caption{\textbf{Overview of the FACTO-ACKS2 joint learning framework.} (\textbf{a}) Dual-branch architecture coupling the ACKS2 long-range electrostatic branch with the FACTO short-range residual branch. A medium-size (M) and a lightweight FACTO backbone~\cite{Liu2026FACTO} are employed in the residual and ACKS2 branches, respectively (refer to Section~\ref{sec:nn_training} for more details). (\textbf{b}) A local FACTO embedding and parameter head predict environment-dependent electronegativities, hardnesses, and valence Gaussian widths for each atom. Softness cutoff radii and amplitudes are trainable element-specific and element-pair-specific parameters, respectively. In addition to the species and coordinates shown, the periodic cell and prescribed total system charge enter the electrostatic calculation (ACKS2 solver), returning energies, forces, and charge densities contributed by the ACKS2 branch.}
    \label{fig:framework}
\end{figure}

FACTO-ACKS2 decomposes the total potential energy into a short-range FACTO residual branch and a long-range ACKS2 electrostatic branch (Fig.~\ref{fig:framework}a). Given the nuclear coordinates $\{\mathbf{R}_i\}_{i=1}^{N}$, atomic species, and the prescribed total system charge $Q_{\mathrm{Total}}$, the two parallel branches contribute additively to the total potential energy and atomic forces:
\begin{align}
E_{\mathrm{Total}} &= E_{\mathrm{Residual}} + E_{\mathrm{ACKS2}}, \label{eq:etot} \\
\mathbf{F}_{\mathrm{Total}} &= \mathbf{F}_{\mathrm{Residual}} + \mathbf{F}_{\mathrm{ACKS2}} = -\nabla_{\mathbf{R}} E_{\mathrm{Residual}} - \nabla_{\mathbf{R}} E_{\mathrm{ACKS2}}. \label{eq:ftot}
\end{align}
In this decomposition, the ACKS2 branch resolves global charge equilibration and returns equilibrated atomic charges, their associated electrostatic and electronic kinetic energy $E_{\mathrm{ACKS2}}$, atomic forces $\mathbf{F}_{\mathrm{ACKS2}}$, and a reciprocal-space charge density (detailed formulations of the ACKS2 branch are provided in Section~\ref{sec:methods_acks2} and the Supplementary Information). The FACTO residual branch mainly accounts for short-range contributions to the potential energy that are not represented by the ACKS2 functional. Thus, total energies and forces receive contributions from both branches, whereas the predicted charge density is supplied by ACKS2. The two parameter sets are optimized jointly under a composite training objective.

\subsection{Reciprocal-Space Charge Density Supervision and Fourier Transform}
\label{sec:kspace_supervision}

To avoid the arbitrariness of empirical atomic-charge partitioning~\cite{Meister1994JPC,FonsecaGuerra2004JCC,Wiberg2018JOC,Cho2020CPHC}, we propose supervising the ACKS2 branch against the smeared three-dimensional charge density distribution in reciprocal space based on three considerations:
\begin{itemize}
\item \textbf{Arbitrariness of real-space grid comparison:} Directly comparing three-dimensional charge densities by discretizing real space onto a numerical mesh suffers from practical ambiguities, as choices of grid topology, relative alignment, and mesh resolution introduce substantial numerical arbitrariness, especially across heterogeneous supercells of varying sizes.
\item \textbf{Natural discretization and physical cutoff in reciprocal space:} Comparing charge densities in reciprocal space provides a far more tractable and well-defined alternative. For any periodic supercell, the wavevector ($\mathbf{k}$-point) sampling density in reciprocal space is naturally and uniquely determined by the supercell dimensions, avoiding manual grid-partitioning choices. Moreover, imposing a spherical wavevector cutoff $|\mathbf{k}| \le k_{\mathrm{cut}}$ ($k_{\mathrm{cut}} = 4.0~\mathrm{Bohr^{-1}}$ in this work) carries a clear physical meaning, corresponding to the high-frequency spatial cutoff of real-space charge-density fluctuations.
\item \textbf{Gaussian smearing of near-nuclear charge density oscillations:} Because capturing interfacial charge redistribution and long-range electrostatics does not require resolving the rapidly oscillating electron density in the immediate vicinity of atomic nuclei, we introduce a unified Gaussian kernel $G_{\sigma_{\mathrm{common}}}(\mathbf{r})$ of width $\sigma_{\mathrm{common}}$ to smear out high-frequency near-nuclear density oscillations identically in both the reference DFT and model-predicted charge densities:
\end{itemize}
\begin{align}
\rho^{\mathrm{smr}}(\mathbf{r}) &= \int \rho(\mathbf{r}') G_{\sigma_{\mathrm{common}}}(\mathbf{r} - \mathbf{r}')\,\mathrm{d}\mathbf{r}', \label{eq:rho_smr_real} \\
G_{\sigma_{\mathrm{common}}}(\mathbf{r}) &= \frac{1}{(2\pi \sigma_{\mathrm{common}}^2)^{3/2}} \exp\!\left(-\frac{|\mathbf{r}|^2}{2\sigma_{\mathrm{common}}^2}\right), \label{eq:g_common_real}
\end{align}
where $\rho^{\mathrm{smr}}(\mathbf{r})$ is the smeared real-space charge density and $\rho(\mathbf{r}')$ denotes the real-space charge density of either reference DFT or ACKS2. By the convolution theorem, real-space Gaussian smoothing reduces in reciprocal space to a multiplicative Gaussian damping envelope:
\begin{align}
\tilde{\rho}^{\mathrm{smr}}(\mathbf{k}) &= \tilde{\rho}(\mathbf{k})\,\tilde{G}_{\sigma_{\mathrm{common}}}(\mathbf{k}), \label{eq:rho_smr_k} \\
\tilde{G}_{\sigma_{\mathrm{common}}}(\mathbf{k}) &= \exp\!\left(-\frac{1}{2}|\mathbf{k}|^2 \sigma_{\mathrm{common}}^2\right). \label{eq:g_common_k}
\end{align}
Here $\tilde{\rho}^{\mathrm{smr}}(\mathbf{k})$ and $\tilde{\rho}(\mathbf{k})$ denote the smeared and unsmeared reciprocal-space charge densities, respectively,
\begin{align}
\tilde{\rho}(\mathbf{k}) &= \frac{1}{\Omega} \int_{\Omega} \rho(\mathbf{r}) e^{-\mathrm{i}\mathbf{k}\cdot\mathbf{r}}\,\mathrm{d}\mathbf{r}, \label{eq:ft_rho} \\
\tilde{\rho}^{\mathrm{smr}}(\mathbf{k}) &= \frac{1}{\Omega} \int_{\Omega} \rho^{\mathrm{smr}}(\mathbf{r}) e^{-\mathrm{i}\mathbf{k}\cdot\mathbf{r}}\,\mathrm{d}\mathbf{r}, \label{eq:ft_rho_smr}
\end{align}
where $\Omega$ is the volume of the periodic supercell. Requiring the Gaussian envelope $\tilde{G}_{\sigma_{\mathrm{common}}}(\mathbf{k})$ to attenuate to $10^{-3}$ at the cutoff wavevector $k_{\mathrm{cut}} = 4.0~\mathrm{Bohr^{-1}}$ uniquely determines the common smearing width as $\sigma_{\mathrm{common}} = 0.93~\mathrm{Bohr}$.

In pseudopotential-based KS-DFT calculations, each atom $i$ is naturally represented as a point-like ionic core carrying a fixed effective nuclear charge $Z_i$ (determined by the pseudopotential valence configuration) at position $\mathbf{R}_i$, together with a continuous signed valence electronic charge density $\rho_{\mathrm{valence}}(\mathbf{r}) \le 0$ evaluated on a real-space grid. The reciprocal-space ionic core charge density $\tilde{\rho}_{\mathrm{DFT}}^{\mathrm{core}}(\mathbf{k})$ and valence charge density $\tilde{\rho}_{\mathrm{DFT}}^{\mathrm{valence}}(\mathbf{k})$ are obtained via Fourier transformation as:
\begin{align}
\tilde{\rho}_{\mathrm{DFT}}^{\mathrm{core}}(\mathbf{k}) &= \frac{1}{\Omega} \sum_{i=1}^{N} Z_i e^{-\mathrm{i}\mathbf{k}\cdot\mathbf{R}_i}, \label{eq:dft_core_k} \\
\tilde{\rho}_{\mathrm{DFT}}^{\mathrm{valence}}(\mathbf{k}) &= \frac{1}{\Omega} \int_{\Omega} \rho_{\mathrm{valence}}(\mathbf{r}) e^{-\mathrm{i}\mathbf{k}\cdot\mathbf{r}}\,\mathrm{d}\mathbf{r}. \label{eq:dft_val_k}
\end{align}
Because $\rho_{\mathrm{valence}}(\mathbf{r})$ integrates to the total signed valence electronic charge, the net smeared DFT reciprocal-space charge density serving as our supervision target is given by:
\begin{equation}
\tilde{\rho}_{\mathrm{DFT}}^{\mathrm{smr}}(\mathbf{k}) = \tilde{G}_{\sigma_{\mathrm{common}}}(\mathbf{k})\,\tilde{\rho}_{\mathrm{DFT}}(\mathbf{k}) = \tilde{G}_{\sigma_{\mathrm{common}}}(\mathbf{k}) \left[\tilde{\rho}_{\mathrm{DFT}}^{\mathrm{core}}(\mathbf{k}) + \tilde{\rho}_{\mathrm{DFT}}^{\mathrm{valence}}(\mathbf{k})\right]. \label{eq:dft_smr_k}
\end{equation}

\subsection{Physical Foundation of ACKS2 and the Dual-Charge Core-Valence Formulation}
\label{sec:acks2_foundation}

Conventional EEM~\cite{Mortier1986JACS} and QEq~\cite{Rappe1991JPC} models approximate the Hartree term via a second-order expansion in atomic charges. The well-known shortcomings of the EEM and QEq models are that they allow unphysical through-space charge transfer over arbitrary distances, leading to fractional molecular charges in the bond-dissociation limit and cubic scaling of the static dipole polarizability with system size~\cite{Chen2007CPL,Verstraelen2013JCP}. ACKS2~\cite{Verstraelen2013JCP} overcomes both fundamental limitations by introducing the electronic kinetic energy $T_{\mathrm{s}}[\rho]$ in the energy functional and expressing it via a Legendre transform~\cite{Lieb1983IJQC,Verstraelen2013JCP} of the ground-state energy $E_{\mathrm{gs}}^{\circ}[\tilde{u}, N_{\mathrm{e}}]$ of $N_{\mathrm{e}}$ non-interacting fermions in a trial KS potential $\tilde{u}(\mathbf{r})$. Specifically, applying the ground-state variational principle to the non-interacting reference system yields the dual inequality
\begin{equation}
T_{\mathrm{s}}[\rho] \ge E_{\mathrm{gs}}^{\circ}[\tilde{u}, N_{\mathrm{e}}] - \int \rho(\mathbf{r})\tilde{u}(\mathbf{r})\,\mathrm{d}\mathbf{r}; \label{eq:lieb_ineq}
\end{equation}
writing $T_{\mathrm{s}}[\rho]$ as the supremum over $\tilde{u}(\mathbf{r})$ and expanding the trial potential around the reference KS potential $u_{\mathrm{ref}}(\mathbf{r})$ in the basis of dimensionless atoms-in-molecules (AIM) weight functions $\{w_i(\mathbf{r})\}$ with scalar atomic potential amplitudes $\{U_i\}$ lead to the foundational ACKS2 ansatz~\cite{Verstraelen2013JCP}:
\begin{equation}
\begin{cases}
\displaystyle T_{\mathrm{s}}[\rho] = \sup_{\tilde{u}} \left\{ E_{\mathrm{gs}}^{\circ}[\tilde{u}, N_{\mathrm{e}}] - \int \rho(\mathbf{r})\tilde{u}(\mathbf{r})\,\mathrm{d}\mathbf{r} \right\}, \\[10pt]
\displaystyle \tilde{u}(\mathbf{r}) = u_{\mathrm{ref}}(\mathbf{r}) + \sum_{i=1}^{N} U_i w_i(\mathbf{r}).
\end{cases} \label{eq:acks2_ansatz}
\end{equation}
Expanding this Legendre functional to second order in both the atomic population deviations $\{q_i\}$ and the dual atomic potential variables $\{U_i\}$ under the zero-mean gauge constraint $\sum_{i=1}^{N} U_i = 0$ (since $\sum_i w_i(\mathbf{r}) = 1$) yields the second-order ACKS2 kinetic energy functional:
\begin{equation}
T_{\mathrm{ACKS2}}(q_1, \dots, q_N) = \max_{\substack{\{U_i\} \\ \sum_i U_i = 0}} \left\{ \frac{1}{2} \sum_{i,j=1}^{N} U_i X_{ij} U_j + \sum_{i=1}^{N} (\mu_{\mathrm{s},i} + U_i)q_i \right\}, \label{eq:t_acks2}
\end{equation}
where $\mu_{\mathrm{s},i}$ is the KS kinetic contribution to the atomic chemical potential (which can be absorbed into the intrinsic atomic electronegativity), and $X_{ij}$ is the atom-condensed KS linear response matrix. For detailed theoretical derivations, please refer to Ref.~\cite{Verstraelen2013JCP}.

The total energy functional of ACKS2 is expressed as the original QEq energy $E_{\mathrm{QEq}}$ plus the kinetic energy functional $T_{\mathrm{ACKS2}}$:
\begin{equation}
E_{\mathrm{ACKS2}} = E_{\mathrm{QEq}} + T_{\mathrm{ACKS2}}. \label{eq:e_acks2_decomp}
\end{equation}
For simplicity, we express the ACKS2 energy functional in the form of a quadratic function of the variables $\mathbf{q} = (q_1, q_2, \dots, q_N)^{\mathsf{T}}$ and $\mathbf{U} = (U_1, U_2, \dots, U_N)^{\mathsf{T}}$:
\begin{equation}
E_{\mathrm{ACKS2}}(\mathbf{q}, \mathbf{U}) = \boldsymbol{\chi}^{\mathsf{T}}\mathbf{q} + \frac{1}{2}\mathbf{q}^{\mathsf{T}}\mathbf{J}\mathbf{q} + \mathbf{q}^{\mathsf{T}}\mathbf{U} + \frac{1}{2}\mathbf{U}^{\mathsf{T}}\mathbf{X}\mathbf{U}, \label{eq:e_acks2_quad}
\end{equation}
where $\boldsymbol{\chi} = (\chi_1, \chi_2, \dots, \chi_N)^{\mathsf{T}}$ is a column vector consisting of atomic electronegativities, $\mathbf{J}$ is the hardness matrix, and $\mathbf{X} = [X_{ij}]$ is the softness matrix. Minimizing $E_{\mathrm{ACKS2}}$ over atomic charges at fixed total system charge $\mathbf{1}^{\mathsf{T}}\mathbf{q} = Q_{\mathrm{Total}}$, together with the maximization over the auxiliary potential under the constraint $\mathbf{1}^{\mathsf{T}}\mathbf{U} = 0$, leads to charge redistributions through both electrostatic and kinetic-response contributions. For more details, please refer to Section~\ref{sec:si_pristine} and Ref.~\cite{Verstraelen2013JCP}.

As shown in the Fourier-transform formulation above, pseudopotential DFT inherently partitions each atom into a fixed point-like ionic core and a diffuse valence electron distribution. Standard ACKS2 formulations~\cite{Verstraelen2013JCP}, however, represent each atom by a single net charge (such as a single Gaussian charge distribution), obscuring the physical distinction between rigid ionic cores and polarizable valence electron clouds when matching DFT charge densities. To achieve a physically consistent correspondence with pseudopotential DFT, we propose a dual-charge ACKS2 framework that explicitly separates ionic core and valence electron degrees of freedom. We define the net charge $q_i$ of an atom $i$ as:
\begin{equation}
q_i = q_i^+ + q_i^-, \label{eq:dual_charge}
\end{equation}
where $q_i^+ \equiv Z_i > 0$ denotes the fixed point-charge ionic core determined by the pseudopotential, and $q_i^- < 0$ denotes the variable spherical Gaussian valence electron charge characterized by a specific environment-dependent width $\sigma_i^-$. Under this dual-charge representation, we can also write the total ACKS2 energy functional (see Section~\ref{sec:methods_acks2} and the Supplementary Information) and employ the Lagrange multiplier method to solve this linear system and obtain the equilibrated valence charges $\mathbf{q}^-$ and auxiliary potentials $\mathbf{U}$.

Once $\mathbf{q}^-$ is solved, the real-space Gaussian valence electron density $\rho_{\mathrm{ACKS2}}^{\mathrm{valence}}(\mathbf{r}) = \sum_{i=1}^{N} q_i^- G_{\sigma_i^-}(\mathbf{r} - \mathbf{R}_i)$ is analytically Fourier-transformed into reciprocal space:
\begin{equation}
\tilde{\rho}_{\mathrm{ACKS2}}^{\mathrm{valence}}(\mathbf{k}) = \frac{1}{\Omega} \sum_{i=1}^{N} q_i^- e^{-\mathrm{i}\mathbf{k}\cdot\mathbf{R}_i} \exp\!\left(-\frac{1}{2}|\mathbf{k}|^2 (\sigma_i^-)^2\right). \label{eq:acks2_val_k}
\end{equation}
Combining $\tilde{\rho}_{\mathrm{ACKS2}}^{\mathrm{valence}}(\mathbf{k})$ with the point-core structure factor $\tilde{\rho}_{\mathrm{ACKS2}}^{\mathrm{core}}(\mathbf{k}) = \frac{1}{\Omega}\sum_{i=1}^{N} q_i^+ e^{-\mathrm{i}\mathbf{k}\cdot\mathbf{R}_i} = \frac{1}{\Omega}\sum_{i=1}^{N} Z_i e^{-\mathrm{i}\mathbf{k}\cdot\mathbf{R}_i}$ and multiplying by the common Gaussian filter $\tilde{G}_{\sigma_{\mathrm{common}}}(\mathbf{k})$ yields the smeared reciprocal-space ACKS2 charge density:
\begin{equation}
\tilde{\rho}_{\mathrm{ACKS2}}^{\mathrm{smr}}(\mathbf{k}) = \tilde{G}_{\sigma_{\mathrm{common}}}(\mathbf{k})\left[\tilde{\rho}_{\mathrm{ACKS2}}^{\mathrm{core}}(\mathbf{k}) + \tilde{\rho}_{\mathrm{ACKS2}}^{\mathrm{valence}}(\mathbf{k})\right]. \label{eq:acks2_smr_k}
\end{equation}

\subsection{Joint Training Architecture and Loss Function}
\label{sec:joint_training_loss}

As illustrated in Fig.~\ref{fig:framework}a, the FACTO-ACKS2 framework employs two independent equivariant FACTO embedding networks~\cite{Liu2026FACTO} to parameterize the short-range residual branch and the long-range ACKS2 branch in parallel. Both branches take atomic species and coordinates as input. In the FACTO residual branch, a medium-size (M) FACTO backbone~\cite{Liu2026FACTO} encodes local many-body atomic environments and maps them through a linear readout head to predict the short-range residual energy $E_{\mathrm{Residual}}$ and conservative residual forces $\mathbf{F}_{\mathrm{Residual}} = -\nabla_{\mathbf{R}} E_{\mathrm{Residual}}$ (network hyperparameters are detailed in Section~\ref{sec:nn_training}). Concurrently, in the ACKS2 branch (Fig.~\ref{fig:framework}b), a lightweight FACTO embedding network and parameter head predict three local-environment-specific parameters for each atom $i$, including the electronegativity $\chi_i^0$, the atomic hardness $J_i$, and the valence Gaussian width $\sigma_i^-$, while the softness cutoff radius $C_i$ and the softness scaling factor $X_{\mathrm{soft}}$, two additional parameters introduced by the ACKS2 method, are treated as trainable element-specific and element-pair-specific parameters, respectively. These parameters, together with the nuclear coordinates and atomic species, are fed into the dual-charge ACKS2 KKT solver to compute the ACKS2 energy $E_{\mathrm{ACKS2}}$, atomic forces $\mathbf{F}_{\mathrm{ACKS2}}$, and reciprocal-space charge density $\tilde{\rho}_{\mathrm{ACKS2}}(\mathbf{k})$ (subsequently transformed to the smeared $\tilde{\rho}_{\mathrm{ACKS2}}^{\mathrm{smr}}(\mathbf{k})$). Finally, the energy and force contributions from both branches are summed to yield the total potential energy $E_{\mathrm{Total}}$ and total atomic forces $\mathbf{F}_{\mathrm{Total}}$, together with the ACKS2 charge density $\tilde{\rho}_{\mathrm{ACKS2}}^{\mathrm{smr}}(\mathbf{k})$.

Both branches are jointly optimized end-to-end by minimizing a composite objective function $\mathcal{L}_{\mathrm{Total}}$ that combines the per-atom energy mean absolute error (MAE, $\mathcal{L}_E$), the atom-wise force-vector Euclidean ($\ell_2$) error ($\mathcal{L}_F$), the normalized reciprocal-space charge density error ($\mathcal{L}_{\tilde{\rho}} / s_{\tilde{\rho}}$), and a physical valence-charge sign penalty ($\mathcal{L}_{\mathrm{penalty}}$):
\begin{equation}
\mathcal{L}_{\mathrm{Total}} = w_E \mathcal{L}_E + w_F \mathcal{L}_F + w_{\tilde{\rho}} \frac{\mathcal{L}_{\tilde{\rho}}}{s_{\tilde{\rho}}} + \mathcal{L}_{\mathrm{penalty}}, \label{eq:loss_total}
\end{equation}
with loss weights set to $(w_E, w_F, w_{\tilde{\rho}}) = (3.0, 3.0, 4.0)$. For a training batch of $N_{\mathrm{frames}}$ interfacial structures, where structure $b$ contains $N_b$ atoms and $N_{\mathbf{k},b}$ reciprocal-space grid points within $0 < |\mathbf{k}| \le k_{\mathrm{cut}}$, the four loss terms are defined as:
\begin{align}
\mathcal{L}_E &= \frac{1}{N_{\mathrm{frames}}} \sum_{b=1}^{N_{\mathrm{frames}}} \frac{1}{N_b} \left| E_{\mathrm{Total},b} - \left( E_{\mathrm{DFT},b} - \sum_{i=1}^{N_b} E_{\mathrm{ref}}(Z_{b,i}) \right) \right|, \label{eq:loss_e} \\
\mathcal{L}_F &= \frac{1}{\sum_{b=1}^{N_{\mathrm{frames}}} N_b} \sum_{b=1}^{N_{\mathrm{frames}}} \sum_{i=1}^{N_b} \left\| \mathbf{F}_{\mathrm{Total},b,i} - \mathbf{F}_{\mathrm{DFT},b,i} \right\|_2, \label{eq:loss_f} \\
\mathcal{L}_{\tilde{\rho}} &= \frac{1}{N_{\mathrm{frames}}} \sum_{b=1}^{N_{\mathrm{frames}}} \left( \sqrt{\frac{1}{N_{\mathbf{k},b}} \sum_{\mathbf{k}} \left[\operatorname{Re}\Delta\tilde{\rho}_b^{\mathrm{smr}}(\mathbf{k})\right]^2} + \sqrt{\frac{1}{N_{\mathbf{k},b}} \sum_{\mathbf{k}} \left[\operatorname{Im}\Delta\tilde{\rho}_b^{\mathrm{smr}}(\mathbf{k})\right]^2} \right), \label{eq:loss_rho} \\
\mathcal{L}_{\mathrm{penalty}} &= \frac{1}{N_{\mathrm{frames}}} \sum_{b=1}^{N_{\mathrm{frames}}} \frac{1}{N_b} \sum_{i=1}^{N_b} \lambda_q \operatorname{sigmoid}\!\left(k_q\,q_{b,i}^-\right), \label{eq:loss_pen}
\end{align}
where $E_{\mathrm{ref}}(Z_{b,i})$ is a fixed pre-calibrated element-specific atomic reference energy, $\Delta\tilde{\rho}_b^{\mathrm{smr}}(\mathbf{k}) = \tilde{\rho}_{\mathrm{ACKS2},b}^{\mathrm{smr}}(\mathbf{k}) - \tilde{\rho}_{\mathrm{DFT},b}^{\mathrm{smr}}(\mathbf{k})$ denotes the complex residual of the Gaussian-smeared reciprocal-space charge density, and $s_{\tilde{\rho}}$ is a scalar normalization factor initialized from the mean $\mathcal{L}_{\tilde{\rho}}$ of the first global training batch and held frozen thereafter so that the density term $\mathcal{L}_{\tilde{\rho}}/s_{\tilde{\rho}}$ is commensurate in magnitude with $\mathcal{L}_E$ and $\mathcal{L}_F$. Finally, the frame- and atom-averaged sigmoidal penalty $\mathcal{L}_{\mathrm{penalty}}$ (with $\lambda_q = 100$ and $k_q = 500~e^{-1}$, corresponding to a sharp transition width of $\sim 1/500~e$ near zero) discourages non-negative valence charges in accordance with the physical definition of valence electrons.
% =========================================================================
% File: sections/Results.tex
% =========================================================================
\section{Results}
\label{sec:results}
% =========================================================================

\subsection{In-Distribution Performance on Training and Held-Out Test Sets}
\label{sec:id_performance}

We construct a comprehensive interfacial dataset (see Section~\ref{sec:dataset_al} for dataset generation) comprising 124,046 DFT-$\mathrm{r^2SCAN}$-labeled configurations, covering three representative anode materials (metallic Li, lithiated graphite, and amorphous lithiated silicon) combined with electrolyte formulations spanning 3 common lithium salts ($\mathrm{LiPF_6}$, $\mathrm{LiFSI}$, and $\mathrm{LiTFSI}$), 20 primary solvent/diluent molecules, and 20 additive molecules (see Figs.~\ref{fig:id_perf}a and~\ref{fig:id_perf}b). The complete list of these molecules is provided in Supplementary Table~\ref{tab:si_electrolytes}. We then randomly split this interfacial dataset into a training set (90\%) and a held-out test set (10\%). Fig.~\ref{fig:id_perf}c compares the predictions of the jointly trained FACTO-ACKS2 model against reference DFT values across the training and held-out test sets for all three supervised quantities. On the training and test sets, FACTO-ACKS2 yields per-atom energy root-mean-square errors (RMSEs) of $0.746$ and $0.751~\mathrm{meV\cdot atom^{-1}}$, respectively, and Cartesian force component RMSEs of $0.0308$ and $0.0492~\mathrm{eV\cdot\text{\AA}^{-1}}$, respectively. For the smeared reciprocal-space charge density $\tilde{\rho}^{\mathrm{smr}}(\mathbf{k})$, the RMSEs are $2.15 \times 10^{-5}~e\cdot\text{\AA}^{-3}$ on the training set and $2.14 \times 10^{-5}~e\cdot\text{\AA}^{-3}$ on the test set. Correspondingly, the coefficients of determination ($R^2$) are $0.9988$ on both the training and test sets. These results indicate that incorporating explicit ACKS2 electrostatics and reciprocal-space charge-density supervision preserves sub-meV energy accuracy and low force errors on heterogeneous interfacial configurations while simultaneously providing self-consistent spatial charge-density predictions.

\begin{figure}[!t]
    \centering
    \includegraphics[width=0.95\textwidth]{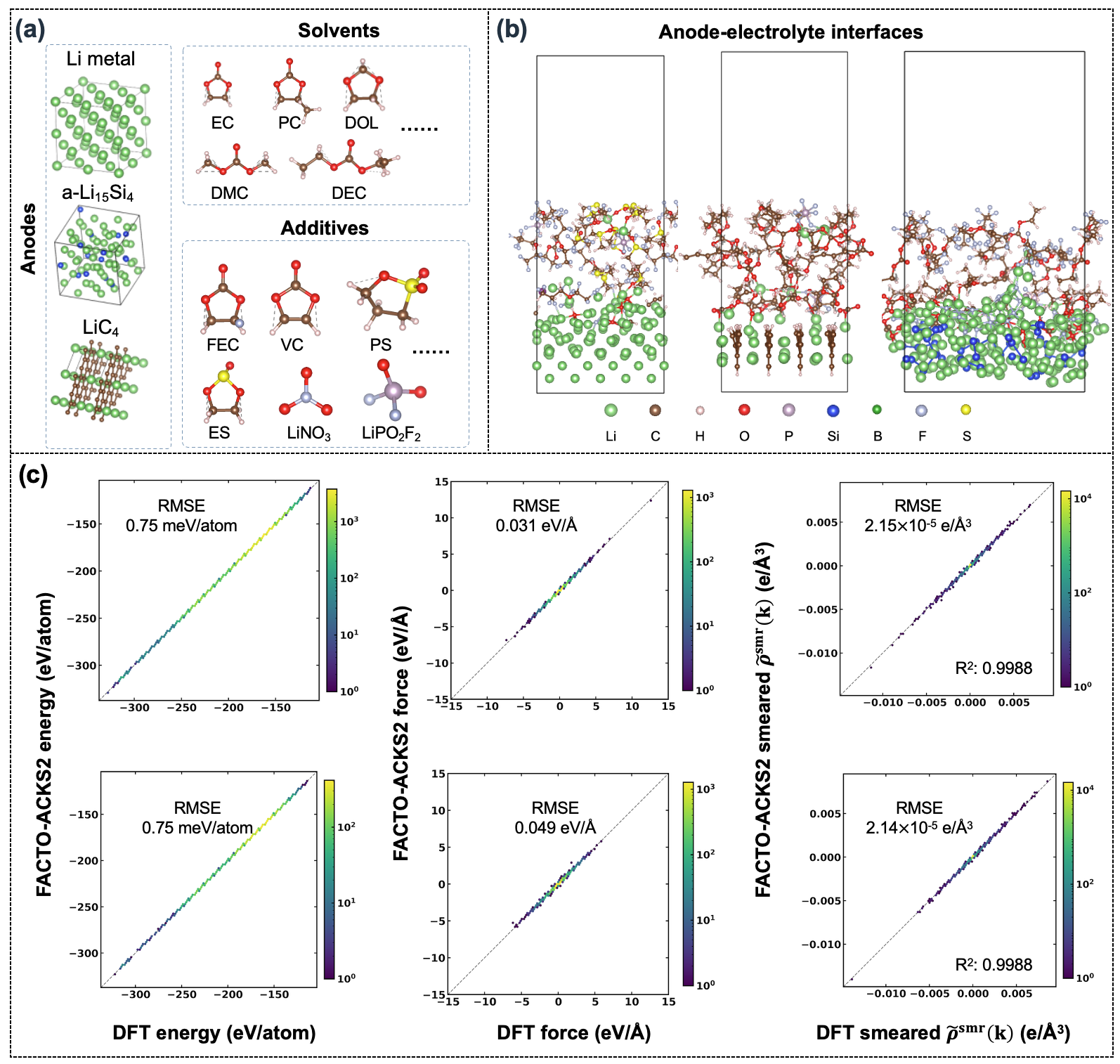}
    \caption{\textbf{Dataset overview and in-distribution performance of FACTO-ACKS2 on the training and held-out test sets.} (\textbf{a}) Chemical building blocks of the interfacial reaction dataset, comprising three representative anode materials together with representative species from the library of 20 primary solvents/diluents (upper right) and 20 electrolyte additives. Complete solvent and additive information is listed in Supplementary Table~\ref{tab:si_electrolytes}. (\textbf{b}) Side-view atomic snapshots of representative interfacial slab configurations from the dataset. (\textbf{c}) Parity plots comparing FACTO-ACKS2 predictions against reference DFT values for per-atom total energy (left), Cartesian atomic force components (middle), and combined real and imaginary parts of the Gaussian-smeared reciprocal-space charge density $\tilde{\rho}^{\mathrm{smr}}(\mathbf{k})$ (right) across the training set (upper) and the held-out test set (bottom). Color bars indicate point density on a logarithmic scale, and dashed diagonal lines denote exact agreement.}
    \label{fig:id_perf}
\end{figure}

\subsection{Molecular Dynamics Stability and Out-of-Distribution Transferability}
\label{sec:ood_transferability}

While static evaluations on a random test split measure in-distribution interpolation, practical atomistic simulations of electrochemical interfaces require stable trajectory propagation over hundreds of picoseconds and transferability across larger supercells and new electrolyte components. We thus evaluate the frozen FACTO-ACKS2 model across three out-of-distribution (OOD) test sets: (i) $500~\mathrm{ps}$ molecular dynamics (MD) trajectories within the explored formulation space, (ii) expanded interfacial supercells with total atom counts up to 2,500 within the explored chemical space, and (iii) $50~\mathrm{ps}$ MD trajectories of electrolyte formulations containing unseen solvent and additive molecules. As a supplementary test (see Supplementary Note~\ref{sec:si_note_nonneutral} and Supplementary Fig.~\ref{fig:si_nonneutral}), we also evaluate the transferability of the ACKS2 model across variable total electron numbers ($Q_{\mathrm{Total}} \neq 0$).

\subsubsection{Long-Timescale MD Simulations in Explored Formulation Space}
\label{sec:ood_longmd}

\begin{figure}[!t]
    \centering
    \includegraphics[width=0.95\textwidth]{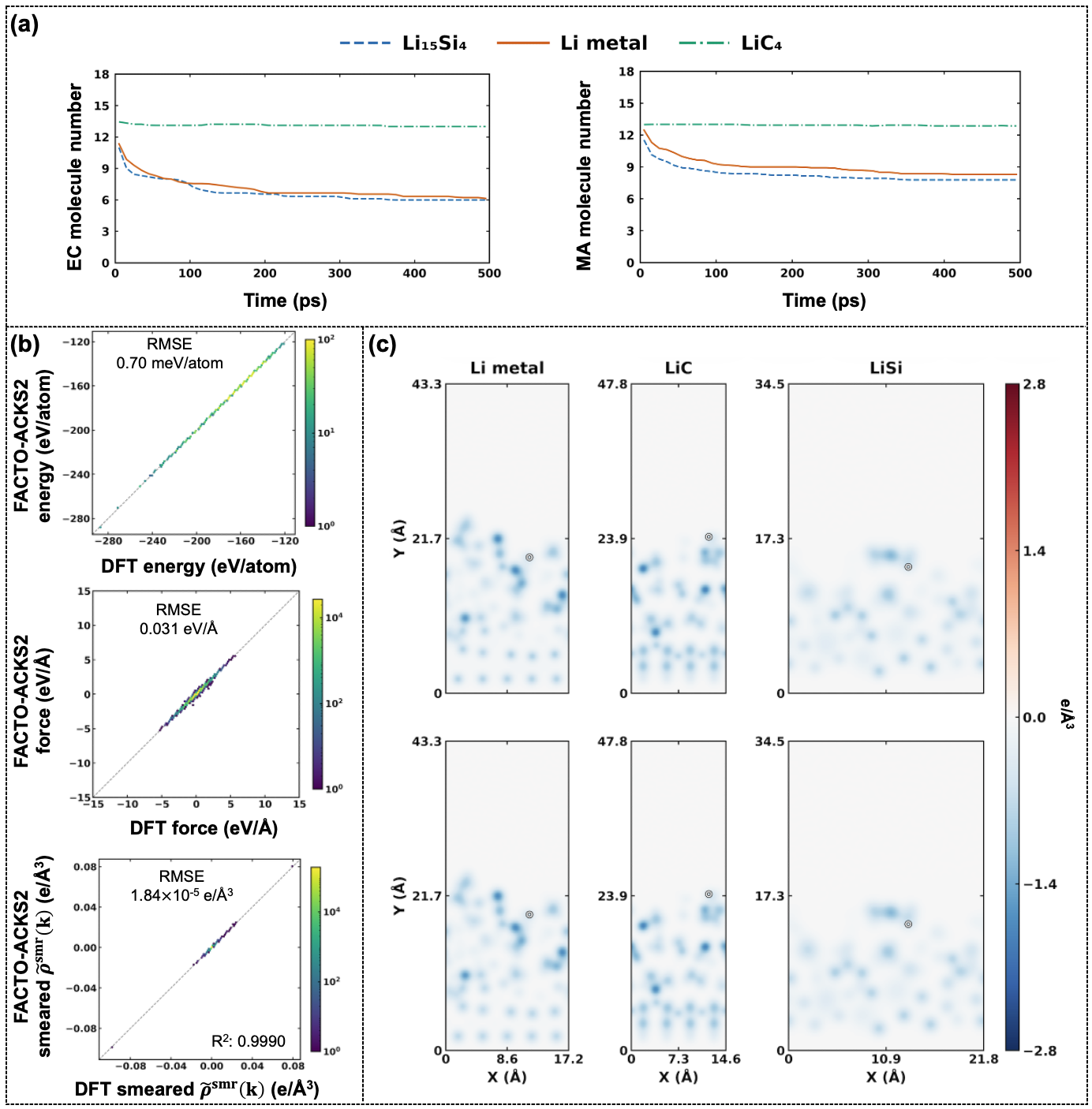}
    \caption{\textbf{Evaluation of FACTO-ACKS2 over $500~\mathrm{ps}$ reactive MD trajectories within the explored formulation space.} (\textbf{a}) Time evolution of the numbers of EC (left) and MA (right) molecules at the SEIs. Counts are averaged over non-overlapping $10~\mathrm{ps}$ windows within each trajectory, followed by equal-weight averaging across nine EC-containing or fourteen MA-containing formulations for each electrode. (\textbf{b}) Parity plots comparing FACTO-ACKS2 predictions with DFT reference values for energy per atom, Cartesian force components, and Gaussian-smoothed reciprocal-space valence electronic charge-density coefficients from top to bottom. Dashed diagonal lines indicate perfect agreement, and colors represent the number of data points in each hexagonal bin on a logarithmic scale. (\textbf{c}) Real-space cross-sections of the smoothed valence electronic charge density (upper: DFT; lower: FACTO-ACKS2) reconstructed from reciprocal-space coefficients for representative $\mathrm{Li}$ metal, $\mathrm{LiC_4}$, and $\mathrm{Li_{15}Si_4}$ interfaces (left to right). Each column shows the same $XY$ plane through a selected atom, whose projected position is marked by a circle.}
    \label{fig:ood_longmd}
\end{figure}

To examine whether FACTO-ACKS2 remains reliable on interfacial configurations generated after extended MD evolution, we randomly select 100 electrolyte formulations from the explored formulation space and pair each with the three anodes to construct 300 interfacial systems. We perform $500~\mathrm{ps}$ $NVT$ simulations at $300~\mathrm{K}$ for each system and analyze the solvent molecule count as a function of simulation time (see Fig.~\ref{fig:ood_longmd}a). The simulation timescale of $500~\mathrm{ps}$ is sufficient for the current scale of interface configurations, as the number of undissociated electrolyte molecules reaches a plateau. We then extract 10 snapshots at $10~\mathrm{ps}$ intervals from the final $100~\mathrm{ps}$ of each trajectory, yielding a total of 3,000 configurations used in the subsequent DFT re-labeling. Across all 3,000 evolved snapshots, FACTO-ACKS2 achieves a per-atom energy RMSE of $0.701~\mathrm{meV\cdot atom^{-1}}$, a Cartesian force component RMSE of $0.0311~\mathrm{eV\cdot\text{\AA}^{-1}}$, and a smeared reciprocal-space charge density RMSE of $1.84 \times 10^{-5}~e\cdot\text{\AA}^{-3}$ (Fig.~\ref{fig:ood_longmd}b), comparable to the errors observed on the static test split. To further evaluate the ability of FACTO-ACKS2 to describe electronic degrees of freedom, we perform inverse Fourier transformation of $\tilde{\rho}^{\mathrm{smr}}(\mathbf{k})$ to reconstruct the smeared three-dimensional real-space valence charge density $\rho^{\mathrm{smr}}(\mathbf{r})$ and visualize two-dimensional cross-sections passing through randomly selected atoms (Fig.~\ref{fig:ood_longmd}c). The smeared real-space valence charge density predicted by the ACKS2 branch agrees closely with the corresponding DFT reference slices. This indicates that FACTO-ACKS2 maintains electronic fidelity while achieving low energy and force errors over sub-nanosecond reactive trajectories.

\subsubsection{System-Size Scalability in Explored Formulation Space}
\label{sec:ood_size}

\begin{figure}[!t]
    \centering
    \includegraphics[width=0.95\textwidth]{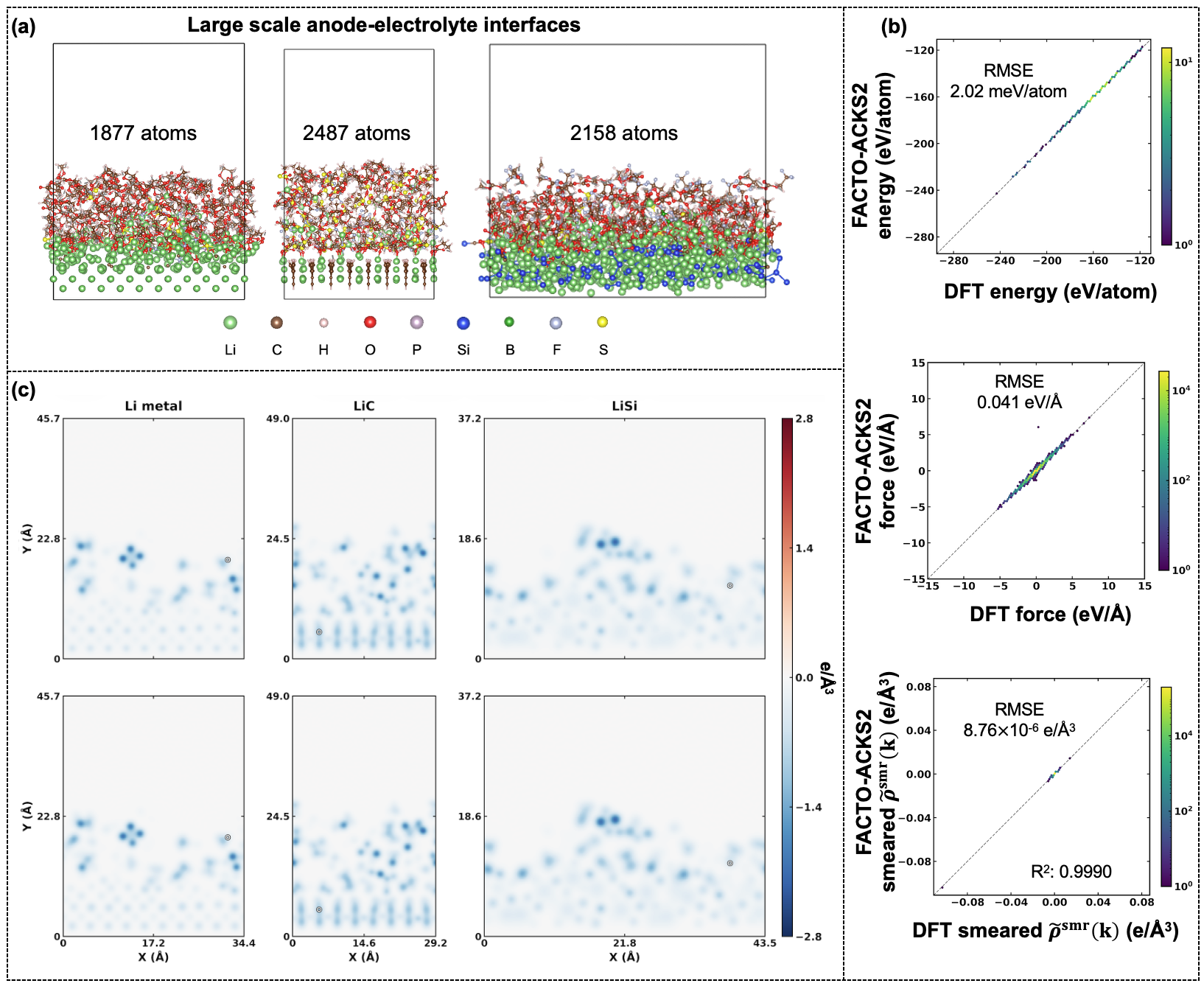}
    \caption{\textbf{System-size scalability evaluation on large-scale interfacial models after $500~\mathrm{ps}$ MD evolution.} (\textbf{a}) Representative atomic configurations of expanded interfacial supercells extracted from the final frame. (\textbf{b}) Parity plots of per-atom energy, Cartesian force components, and smeared reciprocal-space charge density $\tilde{\rho}^{\mathrm{smr}}(\mathbf{k})$. (\textbf{c}) Comparisons of reference DFT (upper row) and ACKS2-predicted (lower row) smeared real-space charge density cross-sections across expanded $\mathrm{Li}$ metal, $\mathrm{LiC_4}$, and $\mathrm{Li_{15}Si_4}$ interfacial slabs, where $X$ ($\text{\AA}$) and $Y$ ($\text{\AA}$) denote the lateral and slab-normal coordinates and the target symbol ($\odot$) marks the selected atom defining the cross-sectional plane.}
    \label{fig:ood_size}
\end{figure}

To evaluate spatial transferability to larger interfacial supercells after long-timescale evolution, we construct 300 expanded interfacial systems (containing 1,631-2,500 atoms per supercell; representative atomic configurations are shown in Fig.~\ref{fig:ood_size}a) spanning the three anodes and 100 explored electrolyte formulations. We note that capping the benchmark system size at 2,500 atoms does not reflect an intrinsic scaling limit of FACTO-ACKS2, but rather approaches the practical computational limit of reference DFT calculations. All 300 systems complete 500,000 $NVT$ MD steps ($500~\mathrm{ps}$ with a $1~\mathrm{fs}$ timestep) at $300~\mathrm{K}$ without trajectory instability. We extract the final frame of each trajectory to yield 300 configurations used in the DFT labeling. On this expanded-size benchmark, FACTO-ACKS2 maintains low prediction errors, with a per-atom energy RMSE of $2.02~\mathrm{meV\cdot atom^{-1}}$, a force component RMSE of $0.041~\mathrm{eV\cdot\text{\AA}^{-1}}$, and a smeared reciprocal-space charge density RMSE of $8.76 \times 10^{-6}~e\cdot\text{\AA}^{-3}$ (Fig.~\ref{fig:ood_size}b). Smeared real-space charge density cross-sections reconstructed from Fourier coefficients around representative atoms remain in close agreement with reference DFT results (Fig.~\ref{fig:ood_size}c). These low errors for energies, forces, and electronic degrees of freedom demonstrate that the FACTO-ACKS2 model scales reliably to multi-thousand-atom electrode-electrolyte interfaces.

\subsubsection{Generalization to Unseen Solvent and Additive Molecules}
\label{sec:ood_molecules}

\begin{figure}[!t]
    \centering
    \includegraphics[width=0.95\textwidth]{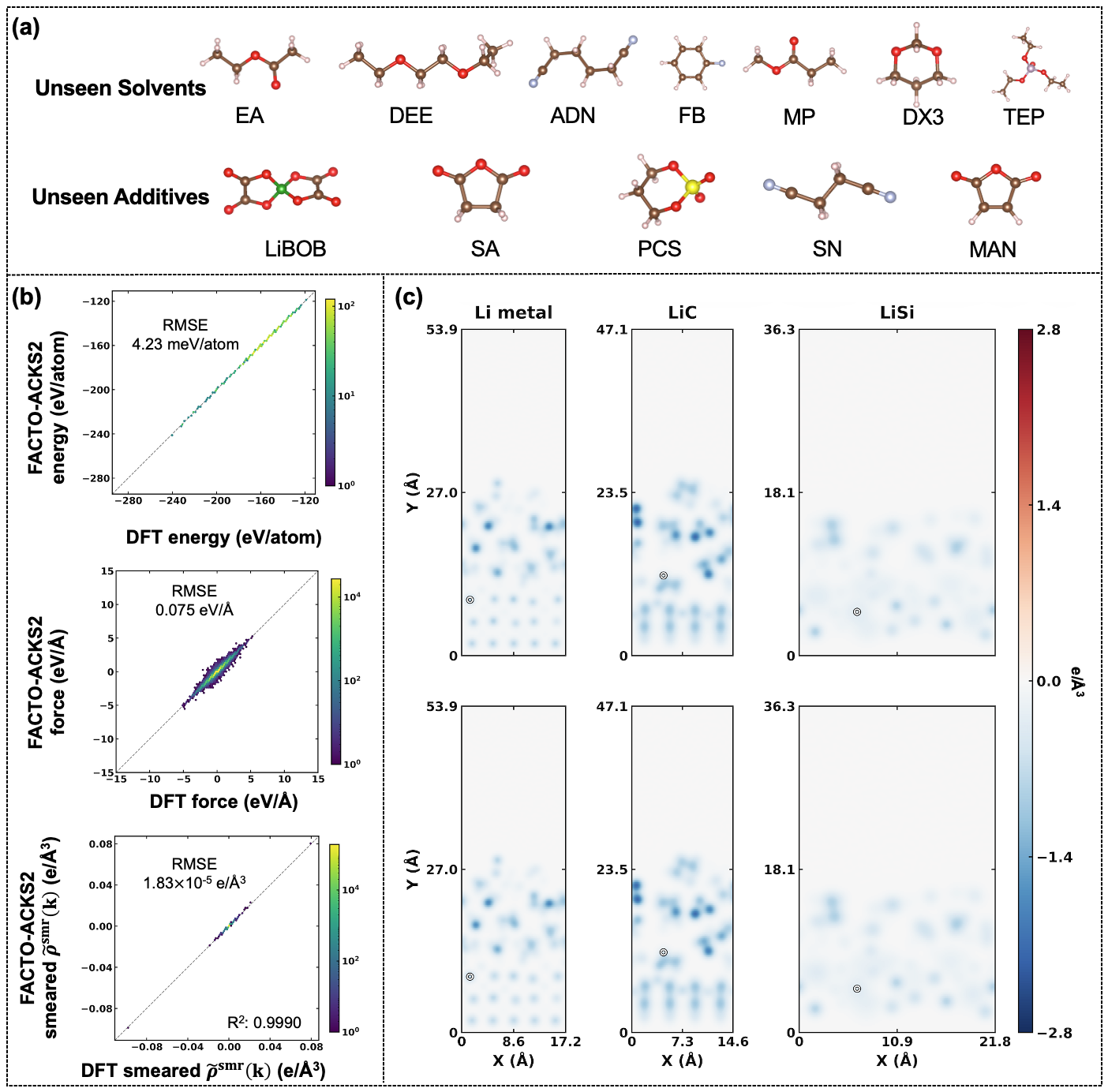}
    \caption{\textbf{Chemical out-of-distribution (OOD) generalization to electrolyte formulations containing unseen solvent and additive molecules.} (\textbf{a}) Unseen solvents and additives used to construct the out-of-distribution formulations. (\textbf{b}) Parity plots comparing FACTO-ACKS2 predictions with DFT reference values for energy per atom, Cartesian force components, and Gaussian-smoothed reciprocal-space valence electronic charge density $\tilde{\rho}^{\mathrm{smr}}(\mathbf{k})$, from top to bottom. Dashed diagonal lines indicate perfect agreement, and colors represent the number of data points in each hexagonal bin on a logarithmic scale. (\textbf{c}) Real-space cross-sections of the smoothed valence electronic charge density reconstructed from reciprocal-space coefficients for representative $\mathrm{Li}$ metal, $\mathrm{LiC_4}$, and $\mathrm{Li_{15}Si_4}$ interfaces (left to right). The upper and lower rows show DFT and FACTO-ACKS2 results, respectively. Each column compares the same $XY$ plane through a selected atom, whose projected position is marked by a circle. All maps share a common color scale, with negative values reflecting the electronic charge convention.}
    \label{fig:ood_mol}
\end{figure}

To assess the transferability of FACTO-ACKS2 to unseen electrolyte components, we randomly sample 100 electrolyte formulations from an expanded formulation space in which each formulation contains at least one unseen primary solvent or additive (see Fig.~\ref{fig:ood_mol}a), and pair them with the three anodes to build 300 interfacial systems. We then perform $50~\mathrm{ps}$ $NVT$ simulations at $300~\mathrm{K}$ for each system, and sample configurations at $1~\mathrm{ps}$ intervals between $41$ and $50~\mathrm{ps}$, resulting in 3,000 configurations used for labeling. Across these unseen molecular formulations, FACTO-ACKS2 achieves a per-atom energy RMSE of $4.23~\mathrm{meV\cdot atom^{-1}}$, a force component RMSE of $0.075~\mathrm{eV\cdot\text{\AA}^{-1}}$, and a smeared reciprocal-space charge density RMSE of $1.83 \times 10^{-5}~e\cdot\text{\AA}^{-3}$, while faithfully reproducing the smeared DFT real-space charge density distributions across all three anode interfaces (Figs.~\ref{fig:ood_mol}b and~\ref{fig:ood_mol}c). These results support the cross-formulation transferability of FACTO-ACKS2 to novel electrolyte compositions.

% =========================================================================
% File: sections/Discussion.tex
% =========================================================================
\section{Discussion}
\label{sec:discussion}
% =========================================================================

The development of FACTO-ACKS2 addresses several longstanding methodological challenges in the atomistic modeling of electrochemical interfaces. First, to the best of our knowledge, this work establishes the first joint training framework for MLIPs that directly utilizes smeared reciprocal-space charge density as a primary supervision target alongside total energies and atomic forces. Existing electrostatic MLIPs either supervise against pre-partitioned partial charges~\cite{Unke2019JCTC,Ghasemi2015PRB,Ko2021NatCommun,Unke2021SpookyNet,Han2026JCTC}, which are inherently non-unique across heterogeneous SEIs~\cite{Meister1994JPC,FonsecaGuerra2004JCC,Wiberg2018JOC,Cho2020CPHC}, or omit charge supervision altogether by inferring latent charges solely from energies and forces~\cite{Song2024JCTC,Cheng2025npj,King2025NatCommun,Kim2025JCTC}, which cannot recover the true spatial electron distribution. By supervising the Gaussian-smeared reciprocal-space charge density, FACTO-ACKS2 grounds nonlocal charge equilibration in an unambiguous quantum-mechanical observable without artificial partitioning assumptions. Even without any atomic partial charge labels during training, the equilibrated ACKS2 charges still retain correct chemical intuition. For example, the predicted net charge of Li atoms remains close to zero ($q_{\mathrm{Li}} \approx 0~e$) within the interior of the metallic Li electrode, increases progressively across the interfacial transition region, and reaches $\sim +0.64~e$ for solvated $\mathrm{Li^+}$ ions in the liquid electrolyte, naturally distinguishing metallic electrode and ionic electrolyte environments (Supplementary Fig.~\ref{fig:si_li_charge}).

Second, adopting the ACKS2 formalism~\cite{Verstraelen2013JCP} in place of conventional EEM or QEq models~\cite{Mortier1986JACS,Rappe1991JPC} endows the long-range electrostatic module with the correct physical asymptotic behavior during chemical bond cleavage. Because the standard QEq model omits the electronic kinetic energy response to charge fluctuations, it behaves as an idealized metallic conductor across arbitrary distances and suffers from the fractional-charge dissociation catastrophe~\cite{Chen2007CPL,Verstraelen2013JCP}, predicting spurious nonzero partial charges even when a bond is stretched to infinite separation. By contrast, the ACKS2 model itself incorporates the second-order Kohn-Sham non-interacting electronic kinetic energy response via the distance-dependent bond-softness matrix and auxiliary atomic potentials, which penalizes unphysical long-range charge transfer once interatomic distances exceed the softness cutoff. Benchmark tests of Li atomic charges along the bond dissociation pathway for a diatomic $\mathrm{Li\text{-}F}$ molecule (see Supplementary Note~\ref{sec:si_note_lif} and Supplementary Fig.~\ref{fig:si_lif}) confirm that the intrinsic advantage of the ACKS2 formalism is faithfully preserved under our proposed dual-charge extension.

Third, the range-separated architecture of FACTO-ACKS2 achieves a clean division of physical labor between two branches. In purely local or message-passing equivariant GNNs~\cite{Batzner2022NatCommun,Batatia2022MACE,Park2024JCTC}, attempting to capture long-range electrostatic screening requires deep message-passing hierarchies that inflate the effective receptive field and degrade parallel scalability. In FACTO-ACKS2, long-range Coulomb interactions, slab dipole corrections, and macroscopic charge responses to variable electron counts ($Q_{\mathrm{Total}} \neq 0$) are handled explicitly and self-consistently by the dual-charge ACKS2 branch (see Supplementary Note~\ref{sec:si_note_nonneutral} and Supplementary Fig.~\ref{fig:si_nonneutral}). Consequently, the high-body-order equivariant FACTO residual branch~\cite{Liu2026FACTO} can dedicate its full representational capacity to short-range interactions within a compact cutoff.

Finally, the coupling of this physically grounded architecture with our high-coverage interfacial reaction dataset yields strong out-of-distribution transferability. As demonstrated by our comprehensive OOD benchmarks, a single unified FACTO-ACKS2 model maintains sub-millielectronvolt to few-millielectronvolt energy accuracy and high charge-density fidelity across $500~\mathrm{ps}$ reactive MD trajectories, expanded multi-thousand-atom interfacial supercells, electrolyte formulations containing unseen solvent and additive molecules, and non-neutral interfaces with variable electron numbers.
% =========================================================================
% File: sections/Conclusion.tex
% =========================================================================
\section{Conclusion}
\label{sec:conclusion}
% =========================================================================

In summary, we develop FACTO-ACKS2, a charge-density-informed MLIP that couples a local equivariant FACTO residual network with a nonlocal self-consistent dual-charge core-valence ACKS2 electrostatic module for atomistic simulations of lithium-ion battery SEIs. By supervising both branches jointly against reference DFT total energies, atomic forces, and Gaussian-smeared reciprocal-space charge densities, our approach eliminates the arbitrariness of empirical atomic charge partitioning while preserving exact charge conservation, correct neutral bond-dissociation asymptotics, and physical responsiveness to variable interfacial electron counts. In addition, we curate a comprehensive DFT-$\mathrm{r^2SCAN}$-level anode-electrolyte interfacial reaction dataset spanning three representative anodes across a broad electrolyte chemical space. Extensive benchmarks confirm that FACTO-ACKS2 delivers DFT-level fidelity in energies, forces, and smeared real/reciprocal-space charge densities while generalizing robustly across sub-nanosecond reactive trajectories, multi-thousand-atom supercells, and unseen electrolyte molecules, paving the way for predictive atomistic design of battery interphases.
% =========================================================================
% File: sections/Methods.tex
% =========================================================================
\section{Methods}
\label{sec:methods}
% =========================================================================

\subsection{Dual-Charge ACKS2 Energy Formulation and Constrained Solver}
\label{sec:methods_acks2}

In our proposed dual-charge core-valence ACKS2 framework, each atom $i \in \{1, \dots, N\}$ located at position $\mathbf{R}_i$ in a periodic simulation supercell of volume $\Omega$ carries a net atomic charge $q_i = q_i^+ + q_i^-$, decomposed into a fixed point-like ionic core charge $q_i^+ \equiv Z_i > 0$ (determined by the valence configuration of the pseudopotential) and a variable Gaussian valence electron distribution $q_i^- < 0$ with environment-dependent width $\sigma_i^- > 0$:
\begin{equation}
\rho_i(\mathbf{r}) = q_i^+\delta(\mathbf{r}-\mathbf{R}_i) + q_i^- G_{\sigma_i^-}(\mathbf{r} - \mathbf{R}_i), \label{eq:rho_i_dual}
\end{equation}
where $\delta(\mathbf{r} - \mathbf{R}_i)$ is the three-dimensional Dirac delta function centered at $\mathbf{R}_i$, and $G_{\sigma_i^-}(\mathbf{r} - \mathbf{R}_i)$ is a normalized Gaussian distribution describing the spatially distributed valence electronic charge:
\begin{equation}
G_{\sigma_i^-}(\mathbf{r} - \mathbf{R}_i) = \frac{1}{\left[2\pi (\sigma_i^-)^2\right]^{3/2}} \exp\!\left(-\frac{|\mathbf{r} - \mathbf{R}_i|^2}{2(\sigma_i^-)^2}\right). \label{eq:g_sigma_minus}
\end{equation}

For a periodic interfacial configuration, the total dual-charge ACKS2 energy functional $E_{\mathrm{ACKS2}}$ is expressed as the sum of six terms~\cite{Verstraelen2013JCP,Ko2021NatCommun,Hu2025NatCommun}:
\begin{equation}
E_{\mathrm{ACKS2}} = E_{\mathrm{On\text{-}site}} + E_{\mathrm{Coulomb}}^{\mathrm{PC\text{-}PME}} + E_{\mathrm{corr}}^{\mathrm{Gauss}} + E_{\mathrm{Coupling}} + E_{\mathrm{Softness}} + E_{\mathrm{corr}}^{\mathrm{dipole}}. \label{eq:e_acks2_six}
\end{equation}

\noindent\textbf{On-site atomic charge energy ($E_{\mathrm{On\text{-}site}}$).} The local intra-atomic energy is expanded to second order in the net atomic charge $q_i = q_i^+ + q_i^-$:
\begin{equation}
E_{\mathrm{On\text{-}site}} = \sum_{i=1}^{N} \left[ \chi_i^0 (q_i^+ + q_i^-) + \frac{1}{2} J_i (q_i^+ + q_i^-)^2 \right], \label{eq:e_onsite}
\end{equation}
where $\chi_i^0$ and $J_i$ are the environment-dependent effective atomic electronegativity and chemical hardness (idempotential) of atom $i$ predicted by the ACKS2 parameter head.

\noindent\textbf{Long-range point-charge Coulomb energy ($E_{\mathrm{Coulomb}}^{\mathrm{PC\text{-}PME}}$).} The periodic long-range electrostatic interaction among the net atomic charges $\{q_i = q_i^+ + q_i^-\}_{i=1}^{N}$ centered at $\{\mathbf{R}_i\}$ is evaluated using the PME method~\cite{Darden1993JCP,Essmann1995JCP}. To prevent unphysical divergence at coincident atomic centers, the ionic core $q_i^+$ and valence shell $q_i^-$ of the same atom $i$ are combined into a single net point charge $q_i$ inside the PME summation rather than treated as two interacting point charges at $\mathbf{R}_i$.

\noindent\textbf{Short-range Gaussian electrostatic correction ($E_{\mathrm{corr}}^{\mathrm{Gauss}}$).} Because the valence electrons occupy finite Gaussian distributions of width $\sigma_i^-$ whereas PME treats $q_i$ as point charges, a short-range Gaussian correction is applied to replace the point-charge Coulomb kernel within the neighbor cutoff and to account for intra-atomic core-valence and self-energy interactions:
\begin{equation}
E_{\mathrm{corr}}^{\mathrm{Gauss}} = E_{\mathrm{inter}}^{\mathrm{Gauss}} + E_{\mathrm{intra}}^{\mathrm{Gauss}} + E_{\mathrm{self}}^- - E_{q=0}. \label{eq:e_corr_gauss}
\end{equation}
Specifically, the inter-atomic short-range correction $E_{\mathrm{inter}}^{\mathrm{Gauss}}$ sums the core-valence ($+-$, $-+$) and valence-valence ($--$) complementary error function ($\operatorname{erfc}$) terms over neighbor pairs $j \in \mathcal{N}_i$ ($j \neq i$) (the core-core $++$ correction vanishes identically in the point-core limit $\sigma_i^+ \to 0$ since $\operatorname{erfc}(\infty)=0$ for $r_{ij} > 0$):
\begin{equation}
E_{\mathrm{inter}}^{\mathrm{Gauss}} = -\frac{1}{2}\sum_{i=1}^{N}\sum_{\substack{j\in\mathcal{N}_i\\ j\neq i}} \frac{1}{r_{ij}}\left[ q_i^+ q_j^- \operatorname{erfc}\!\left(\frac{r_{ij}}{\sqrt{2}\gamma_{ij}^{+-}}\right) + q_i^- q_j^+ \operatorname{erfc}\!\left(\frac{r_{ij}}{\sqrt{2}\gamma_{ij}^{-+}}\right) + q_i^- q_j^- \operatorname{erfc}\!\left(\frac{r_{ij}}{\sqrt{2}\gamma_{ij}^{--}}\right) \right], \label{eq:e_inter_gauss}
\end{equation}
where $r_{ij} = |\mathbf{R}_i - \mathbf{R}_j|$ and $\gamma_{ij}^{ab} = \sqrt{(\sigma_i^a)^2 + (\sigma_j^b)^2}$ for $a,b \in \{+,-\}$ (with $\sigma_i^+ \to 0$ realized numerically using a small positive regularization constant $10^{-6}$ in our implementation).

The intra-atomic core-valence Coulomb attraction $E_{\mathrm{intra}}^{\mathrm{Gauss}}$ and the valence Gaussian self-energy $E_{\mathrm{self}}^-$ (the point-core self-energy $E_{\mathrm{self}}^+$ is divergent and is thus omitted) are given by:
\begin{align}
E_{\mathrm{intra}}^{\mathrm{Gauss}} &= \sum_{i=1}^{N}\sqrt{\frac{2}{\pi}}\frac{q_i^+ q_i^-}{\sqrt{(\sigma_i^+)^2 + (\sigma_i^-)^2}}, \label{eq:e_intra_gauss} \\
E_{\mathrm{self}}^- &= \sum_{i=1}^{N}\frac{(q_i^-)^2}{2\sqrt{\pi}\sigma_i^-}. \label{eq:e_self_minus}
\end{align}
Note that in the pristine ACKS2 model (see Supplementary Section~\ref{sec:si_pristine}), the self-energy contribution $\sum_{i=1}^{N} q_i^2/(2\sqrt{\pi}\sigma_i)$ in the Gaussian charge correction vanishes for a neutral atom ($q_i = 0$). However, a neutral atom corresponds to $q_i^- = -q_i^+$ in our dual-charge framework, for which Eqs.~\eqref{eq:e_intra_gauss} and~\eqref{eq:e_self_minus} yield a nonzero intra-atomic reference baseline $E_{q=0}$:
\begin{equation}
E_{q=0} = -\sum_{i=1}^{N}\sqrt{\frac{2}{\pi}}\frac{(q_i^+)^2}{\sqrt{(\sigma_i^+)^2 + (\sigma_i^-)^2}} + \sum_{i=1}^{N}\frac{(q_i^+)^2}{2\sqrt{\pi}\sigma_i^-}. \label{eq:e_q0}
\end{equation}
This baseline term is therefore subtracted in Eq.~\eqref{eq:e_corr_gauss}.

\noindent\textbf{Charge-potential coupling ($E_{\mathrm{Coupling}}$) and Kohn-Sham softness energy ($E_{\mathrm{Softness}}$).} Following the ACKS2 formalism~\cite{Verstraelen2013JCP}, the net atomic charges couple bilinearly to auxiliary atomic potentials $\mathbf{U} = (U_1, \dots, U_N)^{\mathsf{T}}$, while the spatial extent of nonlocal electronic response is regulated by the symmetric bond-softness matrix $X \in \mathbf{R}^{N\times N}$:
\begin{align}
E_{\mathrm{Coupling}} &= \sum_{i=1}^{N} (q_i^+ + q_i^-) U_i, \label{eq:e_coupling} \\
E_{\mathrm{Softness}} &= \frac{1}{2}\sum_{i=1}^{N}\sum_{j=1}^{N} X_{ij} U_i U_j, \label{eq:e_softness}
\end{align}
with matrix elements
\begin{align}
X_{ij} &= \begin{cases}
X_{\mathrm{soft}}\,\left(\dfrac{2r_{ij}}{C_i + C_j}\right)^{3}\left(1 - \dfrac{2r_{ij}}{C_i + C_j}\right)^{6}, & r_{ij} < \dfrac{C_i + C_j}{2}, \\[8pt]
0, & r_{ij} \ge \dfrac{C_i + C_j}{2},
\end{cases} \quad (i \neq j), \label{eq:x_ij} \\
X_{ii} &= -\sum_{\substack{j=1\\ j\neq i}}^{N} X_{ij}, \label{eq:x_ii}
\end{align}
where $C_i$ is the trainable element-specific softness cutoff radius and $X_{\mathrm{soft}}$ is the trainable element-pair softness amplitude.

\noindent\textbf{Slab dipole correction ($E_{\mathrm{corr}}^{\mathrm{dipole}}$).} To eliminate spurious dipolar interactions between periodic slab images along the surface-normal direction $\alpha$ (with box length $L_\alpha$ and coordinate $r_{i,\alpha}$), the dipole correction~\cite{Yeh1999JCP} is included:
\begin{equation}
E_{\mathrm{corr}}^{\mathrm{dipole}} = \frac{2\pi}{\Omega}\left[ M_\alpha(\mathbf{q})^2 - Q_{\mathrm{Total}}\sum_{i=1}^{N} q_i r_{i,\alpha}^2 - \frac{L_\alpha^2}{12} Q_{\mathrm{Total}}^2 \right], \qquad M_\alpha(\mathbf{q}) = \sum_{i=1}^{N} q_i r_{i,\alpha}. \label{eq:e_dipole}
\end{equation}

For fixed ionic core charges $\mathbf{q}^+ = (q_1^+, q_2^+, \dots, q_N^+)^{\mathsf{T}}$, $E_{\mathrm{ACKS2}}(\mathbf{q}^-, \mathbf{U})$ is a quadratic functional of the unknown valence charges $\mathbf{q}^- = (q_1^-, q_2^-, \dots, q_N^-)^{\mathsf{T}}$ and auxiliary potentials $\mathbf{U}$:
\begin{equation}
E_{\mathrm{ACKS2}}(\mathbf{q}^-, \mathbf{U}) = \frac{1}{2}(\mathbf{q}^-)^{\mathsf{T}}H_-\mathbf{q}^- + \mathbf{g}_-^{\mathsf{T}}\mathbf{q}^- + (\mathbf{q}^-)^{\mathsf{T}}\mathbf{U} + (\mathbf{q}^+)^{\mathsf{T}}\mathbf{U} + \frac{1}{2}\mathbf{U}^{\mathsf{T}}H_U\mathbf{U} + C_0. \label{eq:e_acks2_dual_quad}
\end{equation}
Here, $C_0$ contains all terms independent of $(\mathbf{q}^-, \mathbf{U})$. Imposing the stationarity conditions under global charge conservation $\mathbf{1}^{\mathsf{T}}\mathbf{q}^- = Q_{\mathrm{Total}} - \sum_{i=1}^{N} q_i^+$ and the zero-mean potential gauge $\mathbf{1}^{\mathsf{T}}\mathbf{U} = 0$ via Lagrange multipliers $\tilde{\lambda}$ and $\tilde{\mu}$ yields the $(2N+2)\times(2N+2)$ KKT linear system:
\begin{equation}
\begin{bmatrix}
H_- & \mathbf{1} & I & \mathbf{0} \\
\mathbf{1}^{\mathsf{T}} & 0 & \mathbf{0}^{\mathsf{T}} & 0 \\
I & \mathbf{0} & H_U & \mathbf{1} \\
\mathbf{0}^{\mathsf{T}} & 0 & \mathbf{1}^{\mathsf{T}} & 0
\end{bmatrix}
\begin{bmatrix}
\mathbf{q}^- \\
\tilde{\lambda} \\
\mathbf{U} \\
\tilde{\mu}
\end{bmatrix}
=
\begin{bmatrix}
-\mathbf{g}_- \\
Q_{\mathrm{Total}} - \sum_{i=1}^{N} q_i^+ \\
-\mathbf{q}^+ \\
0
\end{bmatrix}, \label{eq:kkt_dual}
\end{equation}
where $H_- = \frac{\partial^2 E_{\mathrm{ACKS2}}}{\partial \mathbf{q}^- \partial \mathbf{q}^-}$, $H_U = \frac{\partial^2 E_{\mathrm{ACKS2}}}{\partial \mathbf{U} \partial \mathbf{U}} = X$, and $\mathbf{g}_- = \left.\frac{\partial E_{\mathrm{ACKS2}}(\mathbf{q}^-, \mathbf{U}=\mathbf{0})}{\partial \mathbf{q}^-}\right|_{\mathbf{q}^-=\mathbf{0}}$. Solving this linear system directly yields the equilibrated valence charges $\mathbf{q}^-$ and auxiliary potentials $\mathbf{U}$.

This linear system can be solved either directly via matrix inversion ($\mathcal{O}(N^{3})$ time and $\mathcal{O}(N^{2})$ memory) or iteratively via a matrix-free edge-space Schur-complement preconditioned conjugate gradient (Edge-Schur PCG) solver that projects the constrained equations onto active charge-transfer edges. Given the stringent GPU memory constraints of joint training, we adopt Edge-Schur PCG for its minimal $\mathcal{O}(N)$ memory footprint.

\subsection{Neural Network Architecture and Joint Training Details}
\label{sec:nn_training}

We employed two independently parameterized FACTO embedding networks~\cite{Liu2026FACTO} to initialize the residual and ACKS2 branches. We summarize their architectures in Table~\ref{tab:architecture}. Eligible backbone matrix parameters were optimized using Muon~\cite{Jordan2024Muon}. Readout-head parameters, elemental embedding/projection parameters, and other non-matrix parameters used auxiliary AdamW~\cite{Loshchilov2019ICLR}. The global $\ell_2$ parameter-gradient norm was clipped at $5$. We used a step-wise cosine schedule for the learning rate with a lower bound of $1\%$ of the initial value. Learning-rate warmup, Muon momentum warmup, and alignment damping were disabled. We summarize these settings in Table~\ref{tab:optimizer}.

\begin{table}[htbp]
    \centering
    \caption{\textbf{FACTO backbone and readout settings.}}
    \label{tab:architecture}
    \begin{tabular}{lp{5.2cm}p{5.2cm}}
        \toprule
        \textbf{Parameter} & \textbf{Residual Branch} & \textbf{ACKS2 Branch} \\
        \midrule
        Interaction layers & 6 & 2 \\
        Scalar width & 768 & 128 \\
        Grouped-attention groups & 6 & 1 \\
        Tensor-channel multiplicities & 128, 64, 32, 16 for $l = 1\text{-}4$ & 64, 32, 16 for $l = 1\text{-}3$ \\
        Readout dimensions & $4608 \to 1$ & $256 \to 64 \to 3$ \\
        Hidden activation & No hidden layer in the specified linear readout & $\mathrm{Tanh}$ \\
        Readout bias and postprocessing & Bias-free linear map; trainable element-wise scale and shift & Parameter corrections with positive hardness/width transformations \\
        Outputs & Residual energy; forces from energy differentiation & Electronegativity, hardness, valence Gaussian width \\
        \bottomrule
    \end{tabular}
\end{table}

\begin{table}[htbp]
    \centering
    \caption{\textbf{Optimizer-specific settings.}}
    \label{tab:optimizer}
    \begin{tabular}{lll}
        \toprule
        \textbf{Setting} & \textbf{Muon} & \textbf{Auxiliary AdamW} \\
        \midrule
        Initial learning rate & $10^{-3}$ & $5 \times 10^{-4}$ \\
        Momentum / $\beta$ & $0.95$ & $(0.9,\, 0.95)$ \\
        Nesterov updates & Enabled & Not specified for AdamW \\
        Newton-Schulz iterations & $5$ & Not applicable \\
        Update-scale coefficient $\gamma$ & $0.18$ & Not applicable \\
        Numerical $\varepsilon$ & Not specified for Muon & $10^{-10}$ \\
        \bottomrule
    \end{tabular}
\end{table}

\subsection{Dataset Generation and Active Learning Workflow}
\label{sec:dataset_al}

\noindent\textbf{Electrode and electrolyte chemical space.} To capture realistic interfacial chemistry across diverse lithium-ion battery anodes, we constructed an interfacial reaction dataset spanning three representative electrode materials including metallic $\mathrm{Li}$, lithiated graphite ($\mathrm{LiC_4}$), and amorphous lithiated silicon ($\mathrm{Li_{15}Si_4}$), paired with a broad combinatorial space of liquid electrolyte formulations (full chemical names and formulas are provided in Supplementary Table~\ref{tab:si_electrolytes}). The explored chemical space comprises:
\begin{itemize}
\item \textbf{3 lithium salts:} $\mathrm{LiPF_6}$, $\mathrm{LiFSI}$, and $\mathrm{LiTFSI}$;
\item \textbf{20 primary solvents/diluents:} EC, DEC, DMC, EMC, DME, TTE, THF, BTFE, MA, DMSO, DOL, PC, DMET, DEGDM, TGDME, METHF, FEMC, GBL, SFL, and AN;
\item \textbf{20 electrolyte additives:} FEC, VC, $\mathrm{LiNO_3}$, $\mathrm{LiPO_2F_2}$, ES, PS, PST, VEC, $\mathrm{LiBF_4}$, $\mathrm{LiDFOB}$, $\mathrm{SO_2Cl_2}$, $\mathrm{LiI}$, $\mathrm{LiBr}$, DTD, DFEC, TFPC, MMDS, TMPO, TFP, and DFD.
\end{itemize}
The above electrolyte formulation set covers the chemical elements C, H, O, Li, Si, S, N, P, B, F, Cl, Br, and I. Each electrolyte formulation was constructed by combining one lithium salt at a concentration of $1~\mathrm{M}$, two primary solvents at a $1:1$ molar ratio, and either one or two additives at $2~\mathrm{wt\%}$ each. Combinatorial enumeration across all salts, solvent pairs, and additive combinations generated a master electrolyte formulation catalog containing more than 120,000 distinct formulations.

\begin{figure}[!t]
    \centering
    \includegraphics[width=0.95\textwidth]{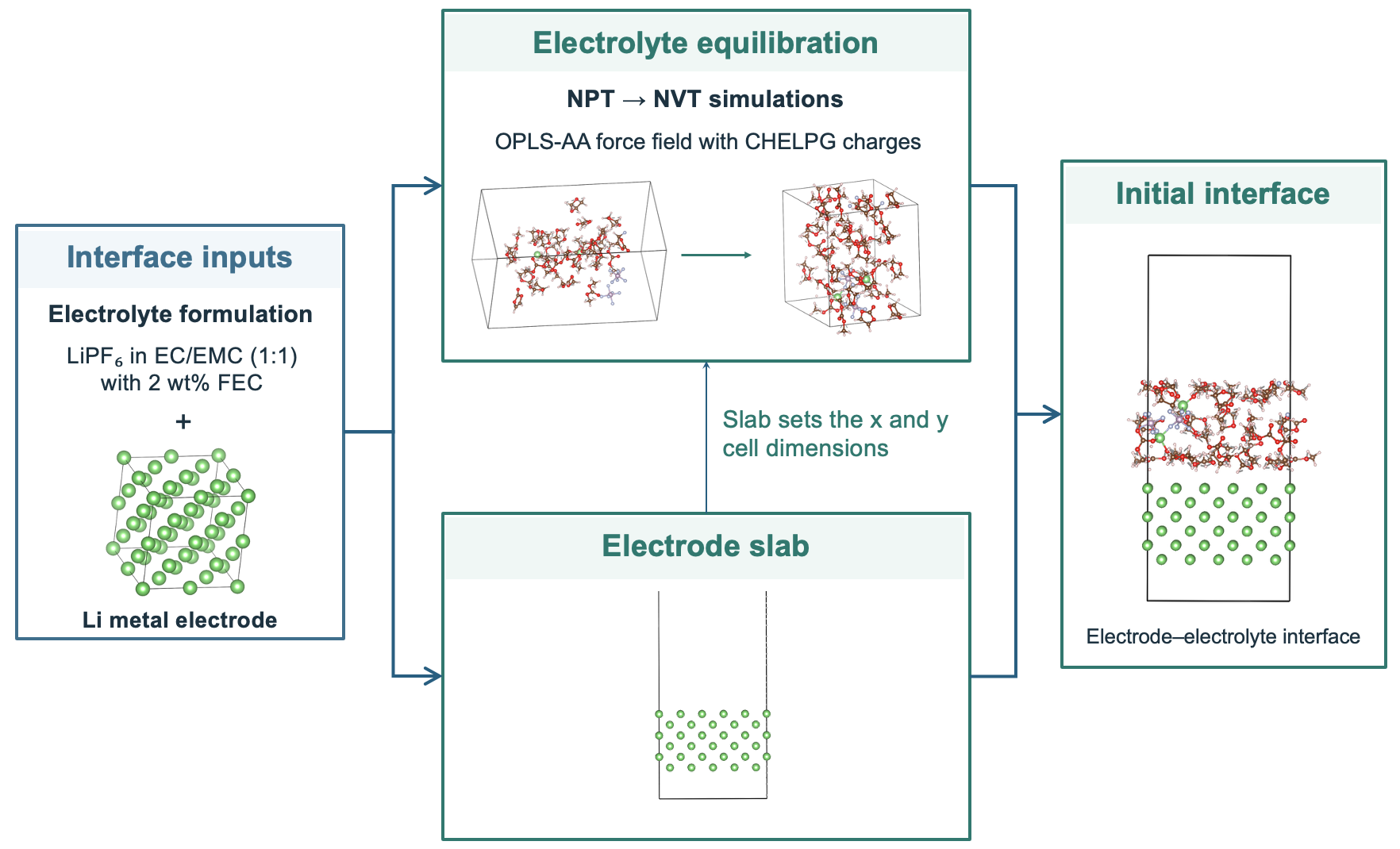}
    \caption{\textbf{Automated workflow for generating initial electrode-electrolyte interfacial configurations.} An electrolyte formulation drawn from the combinatorial recipe catalog (e.g., $1~\mathrm{M}$ $\mathrm{LiPF_6}$ in $1:1$ EC/EMC with $2~\mathrm{wt\%}$ FEC) is packed and equilibrated via sequential $NpT \to NVT$ classical MD simulations using the OPLS-AA force field with CHELPG charges while fixing the lateral ($x, y$) box dimensions to match the cleaved electrode slab, and then combined with the electrode slab to build the composite interface.}
    \label{fig:interface_gen}
\end{figure}

\noindent\textbf{Automated electrode-electrolyte interface generator.} Given a specific electrolyte formulation and one of the three anode materials, initial composite interface models were constructed using an automated workflow shown in Fig.~\ref{fig:interface_gen}. First, the lateral ($x$ and $y$) dimensions of the bulk electrolyte simulation box were fixed to match the in-plane supercell dimensions of the cleaved electrode slab, while the initial normal ($z$) dimension was chosen sufficiently large to avoid unphysical short-range intermolecular overlaps when packing the constituent ions and molecules via Packmol~\cite{Martinez2009JCC}. Second, the packed bulk electrolyte was equilibrated in GROMACS~\cite{Abraham2015SoftwareX} using the OPLS-AA force field~\cite{Jorgensen1996JACS} with CHELPG atomic partial charges~\cite{Breneman1990JCC} through a sequential three-stage classical MD protocol: (i) a $300~\mathrm{ps}$ high-pressure isothermal-isobaric ($NpT$) compression, (ii) a $100~\mathrm{ps}$ ambient-pressure $NpT$ relaxation, and (iii) a $300~\mathrm{ps}$ room-temperature canonical ($NVT$) equilibration. Throughout $NpT$ runs, the lateral ($x$ and $y$) box lengths were held constant and barostat pressure coupling was applied exclusively along the $z$ direction. Following bulk electrolyte relaxation, the equilibrated electrolyte slab was stacked onto the electrode surface to form the initial electrode-electrolyte interface configuration.

\noindent\textbf{Initial dataset generation.} To initialize the active learning workflow, we randomly sampled 200 electrolyte formulations and paired them with the three anode slabs using the interface generator, yielding a total of 600 initial interfacial configurations. Each system was evolved for 5,000 steps of AIMD in the $NVT$ ensemble at $600~\mathrm{K}$ using the Perdew-Burke-Ernzerhof (PBE) functional~\cite{Perdew1996PRL} to accelerate interfacial bond-breaking reactions. Along each AIMD trajectory, snapshots were extracted every 500 steps and relabeled via single-point DFT calculations~\cite{Li2016CMS,Zhou2025JCPABACUS} with the $\mathrm{r^2SCAN}$ meta-GGA functional~\cite{Furness2020JPCL} to generate the initial labeled training dataset.

\noindent\textbf{Active learning workflow.} To systematically explore reactive interfacial configurations across the 120,000-formulation space, we employed an iterative active learning workflow~\cite{Zhang2020CPC} consisting of three sequential modules---\textbf{Training}, \textbf{Exploration}, and \textbf{Labeling} (Fig.~\ref{fig:al_workflow}):

\begin{figure}[!t]
    \centering
    \includegraphics[width=0.95\textwidth]{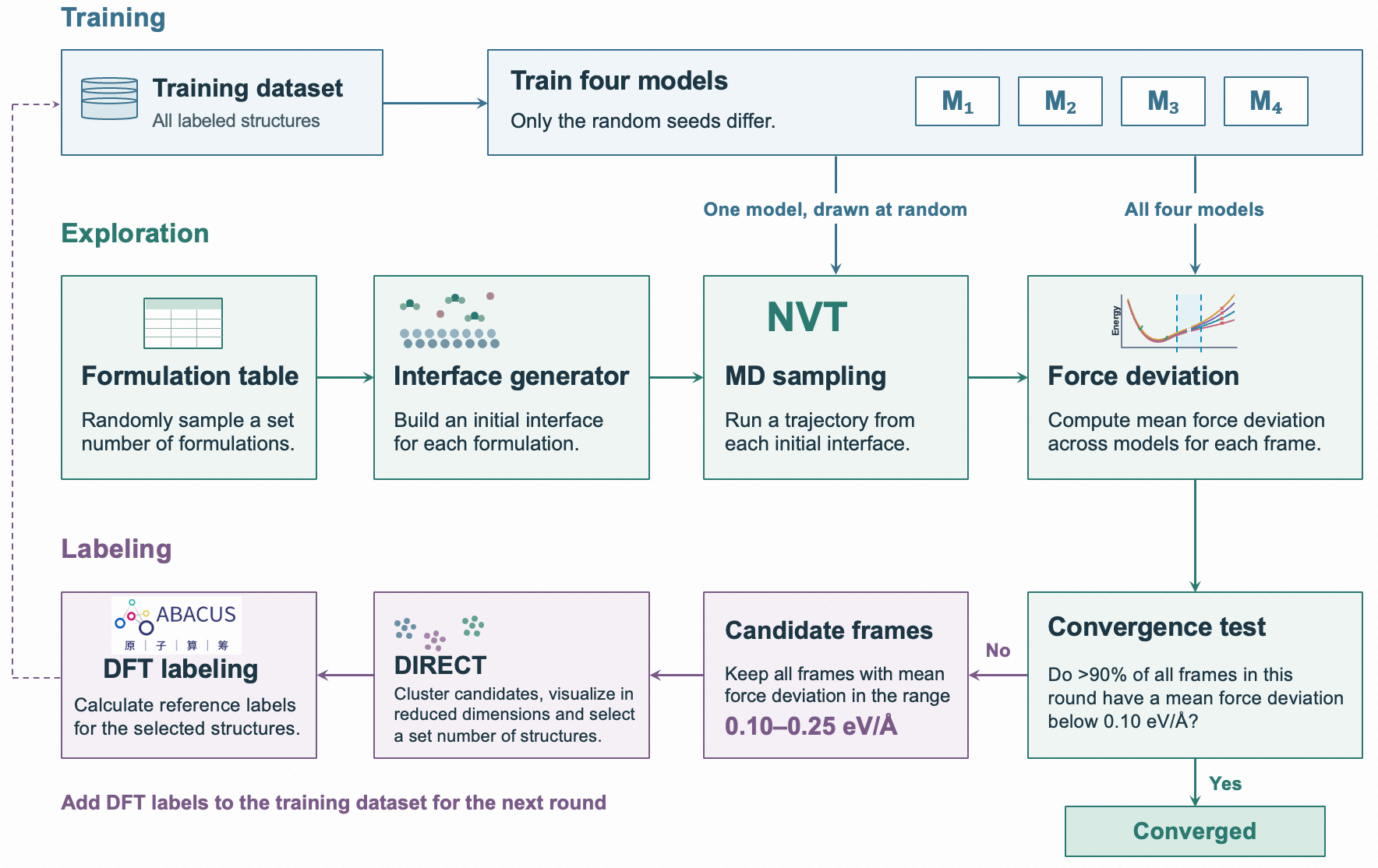}
    \caption{\textbf{Closed-loop active learning workflow for interfacial dataset construction.} Each iteration cycles through \textbf{Training} (training four FACTO-ACKS2 models $\mathcal{M}_1\text{--}\mathcal{M}_4$ initialized with different random seeds), \textbf{Exploration} (sampling 2,000 formulations across three electrodes, running $NVT$ MD trajectories with a randomly chosen model, and evaluating the mean atomic force deviation $\bar{\sigma}_F$ across all four models), and \textbf{Labeling} (clustering candidate frames with $\bar{\sigma}_F \in [0.10,\, 0.25]~\mathrm{eV\cdot\text{\AA}^{-1}}$ via DIRECT sampling and computing reference ABACUS $\mathrm{r^2SCAN}$ DFT labels) until $>90\%$ of sampled frames satisfy $\bar{\sigma}_F < 0.10~\mathrm{eV\cdot\text{\AA}^{-1}}$.}
    \label{fig:al_workflow}
\end{figure}

\begin{itemize}
\item \textbf{Training:} In each iteration, an ensemble of $M = 4$ FACTO-ACKS2 models ($\mathcal{M}_1, \mathcal{M}_2, \mathcal{M}_3, \mathcal{M}_4$) sharing identical architectures and training hyperparameters, differing only in their random initialization seeds, was trained on all currently labeled interfacial structures for 200 epochs using the Muon optimizer~\cite{Jordan2024Muon} under a cosine annealing learning-rate schedule decaying from $10^{-3}$ to $10^{-5}$. More details about the architecture and optimizer settings are provided in Section~\ref{sec:nn_training} and Tables~\ref{tab:architecture} and~\ref{tab:optimizer}.
\item \textbf{Exploration:} In each round, 2,000 electrolyte formulations were randomly sampled from the recipe catalog and combined with the three electrodes via the interface generator to build 6,000 initial interfacial configurations. Each configuration was propagated in the $NVT$ ensemble using one model drawn at random from $\{\mathcal{M}_1, \dots, \mathcal{M}_4\}$, with the MD trajectory length progressively extended across iterations up to a maximum of $200~\mathrm{ps}$. For each sampled frame containing $N$ atoms, all $M = 4$ models were evaluated to compute the frame-averaged atomic force deviation $\bar{\sigma}_F$:
\begin{equation}
\bar{\sigma}_F = \frac{1}{N}\sum_{i=1}^{N} \sigma_{F,i} = \frac{1}{N}\sum_{i=1}^{N} \sqrt{\frac{1}{M}\sum_{m=1}^{M} \left\| \mathbf{F}_i^{(m)} - \bar{\mathbf{F}}_i \right\|_2^2}, \qquad \bar{\mathbf{F}}_i = \frac{1}{M}\sum_{m=1}^{M} \mathbf{F}_i^{(m)}, \label{eq:sigma_f_al}
\end{equation}
where $\mathbf{F}_i^{(m)}$ denotes the force vector on atom $i$ predicted by model $\mathcal{M}_m$. Frames exhibiting $\bar{\sigma}_F \in [0.10,\, 0.25]~\mathrm{eV\cdot\text{\AA}^{-1}}$ were regarded as candidate structures. The active learning loop was considered converged when more than $90\%$ of all sampled frames in the round exhibited $\bar{\sigma}_F < 0.10~\mathrm{eV\cdot\text{\AA}^{-1}}$.
\item \textbf{Labeling:} Candidate frames collected from the exploration stage were mapped into a reduced structural descriptor space and partitioned into clusters via the DIRECT (DImensionality-Reduced Encoded Clusters with sTratified) sampling algorithm~\cite{Qi2024NPJCM}. One representative configuration was selected from each cluster for single-point ABACUS $\mathrm{r^2SCAN}$ DFT labeling (energy, atomic forces, and smeared reciprocal-space charge density), and the newly labeled structures were merged into the training dataset to initiate the next iteration.
\end{itemize}

\subsection{DFT Calculation Details}
\label{sec:dft_details}

We performed all DFT calculations using the Atomic-orbital Based Ab-initio Computation at UStc (ABACUS) software package (version LTS)~\cite{Li2016CMS,Zhou2025JCPABACUS}. Exchange-correlation interactions were described by the regularized-restored strongly constrained and appropriately normed ($\mathrm{r^2SCAN}$) meta-generalized gradient approximation (meta-GGA) functional~\cite{Furness2020JPCL}, supplemented by Grimme's DFT-D3 dispersion correction with Becke-Johnson damping (D3BJ)~\cite{Grimme2010JCP,Grimme2011JCC} to capture long-range van der Waals interactions. Kohn-Sham wavefunctions were expanded in linear combinations of numerical atomic orbital (NAO) basis sets at the double-zeta plus polarization (DZP) level. We list settings for the basis sets and pseudopotentials in Table~\ref{tab:basis_core}. Because of the large supercell dimensions of the interfacial slab models, we used a $\Gamma$-centered $\mathbf{k}$-point mesh. We also applied the dipole correction~\cite{Bengtsson1999PRB} to eliminate spurious electrostatic interactions between periodic slab images. For non-neutral DFT calculations, we used an adjustable total number of electrons with a compensating charge plate implemented in the ABACUS code. We set the self-consistent field (SCF) electronic energy convergence threshold to $10^{-6}~\mathrm{Ry}$.

\begin{table}[htbp]
    \centering
    \caption{\textbf{Basis settings and fixed ionic core charges.}}
    \label{tab:basis_core}
    \begin{tabular}{lllll}
        \toprule
        \textbf{Element} & \textbf{Valence Configuration} & \textbf{NAO Basis} & \textbf{Radial Cutoff (Bohr)} & \textbf{Core Charge ($e$)} \\
        \midrule
        H  & $1\mathrm{s}^1$ & $2\mathrm{s}1\mathrm{p}$ & 6 & 1 \\
        Li & $1\mathrm{s}^2 2\mathrm{s}^1$ & $4\mathrm{s}1\mathrm{p}$ & 7 & 3 \\
        B  & $2\mathrm{s}^2 2\mathrm{p}^1$ & $2\mathrm{s}2\mathrm{p}1\mathrm{d}$ & 8 & 3 \\
        C  & $2\mathrm{s}^2 2\mathrm{p}^2$ & $2\mathrm{s}2\mathrm{p}1\mathrm{d}$ & 7 & 4 \\
        N  & $2\mathrm{s}^2 2\mathrm{p}^3$ & $2\mathrm{s}2\mathrm{p}1\mathrm{d}$ & 7 & 5 \\
        O  & $2\mathrm{s}^2 2\mathrm{p}^4$ & $2\mathrm{s}2\mathrm{p}1\mathrm{d}$ & 7 & 6 \\
        F  & $2\mathrm{s}^2 2\mathrm{p}^5$ & $2\mathrm{s}2\mathrm{p}1\mathrm{d}$ & 7 & 7 \\
        Si & $3\mathrm{s}^2 3\mathrm{p}^2$ & $2\mathrm{s}2\mathrm{p}1\mathrm{d}$ & 7 & 4 \\
        P  & $3\mathrm{s}^2 3\mathrm{p}^3$ & $2\mathrm{s}2\mathrm{p}1\mathrm{d}$ & 7 & 5 \\
        S  & $3\mathrm{s}^2 3\mathrm{p}^4$ & $2\mathrm{s}2\mathrm{p}1\mathrm{d}$ & 7 & 6 \\
        Cl & $3\mathrm{s}^2 3\mathrm{p}^5$ & $2\mathrm{s}2\mathrm{p}1\mathrm{d}$ & 7 & 7 \\
        Br & $4\mathrm{s}^2 4\mathrm{p}^5$ & $2\mathrm{s}2\mathrm{p}1\mathrm{d}$ & 7 & 7 \\
        I  & $4\mathrm{d}^{10} 5\mathrm{s}^2 5\mathrm{p}^5$ & $2\mathrm{s}2\mathrm{p}2\mathrm{d}1\mathrm{f}$ & 7 & 17 \\
        \bottomrule
    \end{tabular}
\end{table}

\subsection{Molecular Dynamics Simulation Details}
\label{sec:md_details}

We performed all machine-learning-driven MD simulations with the Atomic Simulation Environment (ASE) package~\cite{HjorthLarsen2017JPCM} interfaced with the trained FACTO-ACKS2 potential. Three-dimensional (3D) periodic boundary conditions (PBC) were applied throughout all simulations. We used a timestep of $1~\mathrm{fs}$ to integrate Newton's equations of motion. We used the Nos\'{e}-Hoover~\cite{Nose1984JCP,Hoover1985PRA} thermostat in all $NVT$ simulations.

\clearpage

\bibliographystyle{unsrtnat}
\begingroup
\raggedright
\bibliography{main}

\begin{thebibliography}{68}
\providecommand{\natexlab}[1]{#1}
\providecommand{\url}[1]{\texttt{#1}}
\expandafter\ifx\csname urlstyle\endcsname\relax
  \providecommand{\doi}[1]{doi: #1}\else
  \providecommand{\doi}{doi: \begingroup \urlstyle{rm}\Url}\fi

\bibitem[Xu(2004)]{Xu2004ChemRev}
Kang Xu.
\newblock Nonaqueous liquid electrolytes for lithium-based rechargeable
  batteries.
\newblock \emph{Chemical Reviews}, 104\penalty0 (10):\penalty0 4303--4418,
  2004.
\newblock \doi{10.1021/cr030203g}.

\bibitem[Xu(2014)]{Xu2014ChemRev}
Kang Xu.
\newblock Electrolytes and interphases in {Li}-ion batteries and beyond.
\newblock \emph{Chemical Reviews}, 114\penalty0 (23):\penalty0 11503--11618,
  2014.
\newblock \doi{10.1021/cr500003w}.

\bibitem[Peled(1979)]{Peled1979JES}
E.~Peled.
\newblock The electrochemical behavior of alkali and alkaline earth metals in
  nonaqueous battery systems---the solid electrolyte interphase model.
\newblock \emph{Journal of The Electrochemical Society}, 126\penalty0
  (12):\penalty0 2047--2051, 1979.
\newblock \doi{10.1149/1.2128859}.

\bibitem[Verma et~al.(2010)Verma, Maire, and Nov{\'a}k]{Verma2010EA}
Pallavi Verma, Pascal Maire, and Petr Nov{\'a}k.
\newblock A review of the features and analyses of the solid electrolyte
  interphase in {Li}-ion batteries.
\newblock \emph{Electrochimica Acta}, 55\penalty0 (22):\penalty0 6332--6341,
  2010.
\newblock \doi{10.1016/j.electacta.2010.05.072}.

\bibitem[Cheng et~al.(2016)Cheng, Zhang, Zhao, Wei, Zhang, and
  Zhang]{Cheng2016AdvSci}
Xin-Bing Cheng, Rui Zhang, Chen-Zi Zhao, Fei Wei, Ji-Guang Zhang, and Qiang
  Zhang.
\newblock A review of solid electrolyte interphases on lithium metal anode.
\newblock \emph{Advanced Science}, 3\penalty0 (3):\penalty0 1500213, 2016.
\newblock \doi{10.1002/advs.201500213}.

\bibitem[Peled and Menkin(2017)]{Peled2017JES}
E.~Peled and S.~Menkin.
\newblock Review---{SEI}: Past, present and future.
\newblock \emph{Journal of The Electrochemical Society}, 164\penalty0
  (7):\penalty0 A1703--A1719, 2017.
\newblock \doi{10.1149/2.1441707jes}.

\bibitem[Takenaka et~al.(2021)Takenaka, Bouibes, Yamada, Nagaoka, and
  Yamada]{Takenaka2021AdvMater}
Norio Takenaka, Amine Bouibes, Yuki Yamada, Masataka Nagaoka, and Atsuo Yamada.
\newblock Frontiers in theoretical analysis of solid electrolyte interphase
  formation mechanism.
\newblock \emph{Advanced Materials}, 33\penalty0 (37):\penalty0 2100574, 2021.
\newblock \doi{10.1002/adma.202100574}.

\bibitem[Leung and Budzien(2010)]{Leung2010PCCP}
Kevin Leung and Joanne~L. Budzien.
\newblock \textit{Ab initio} molecular dynamics simulations of the initial
  stages of solid--electrolyte interphase formation on lithium ion battery
  graphitic anodes.
\newblock \emph{Physical Chemistry Chemical Physics}, 12\penalty0
  (25):\penalty0 6583--6586, 2010.
\newblock \doi{10.1039/b925853a}.

\bibitem[Kamphaus et~al.(2019)Kamphaus, Angarita-Gomez, Qin, Shao, Engelhard,
  Mueller, Murugesan, and Balbuena]{Kamphaus2019ACSAMI}
Ethan~P. Kamphaus, Stefany Angarita-Gomez, Xueping Qin, Minhua Shao, Mark
  Engelhard, Karl~T. Mueller, Vijayakumar Murugesan, and Perla~B. Balbuena.
\newblock Role of inorganic surface layer on solid electrolyte interphase
  evolution at {Li}-metal anodes.
\newblock \emph{ACS Applied Materials \& Interfaces}, 11\penalty0
  (34):\penalty0 31467--31476, 2019.
\newblock \doi{10.1021/acsami.9b07587}.

\bibitem[Behler and Parrinello(2007)]{Behler2007PRL}
J{\"o}rg Behler and Michele Parrinello.
\newblock Generalized neural-network representation of high-dimensional
  potential-energy surfaces.
\newblock \emph{Physical Review Letters}, 98\penalty0 (14):\penalty0 146401,
  2007.
\newblock \doi{10.1103/PhysRevLett.98.146401}.

\bibitem[Zhang et~al.(2018)Zhang, Han, Wang, Car, and E]{Zhang2018PRL}
Linfeng Zhang, Jiequn Han, Han Wang, Roberto Car, and Weinan E.
\newblock Deep potential molecular dynamics: A scalable model with the accuracy
  of quantum mechanics.
\newblock \emph{Physical Review Letters}, 120\penalty0 (14):\penalty0 143001,
  2018.
\newblock \doi{10.1103/PhysRevLett.120.143001}.

\bibitem[Unke et~al.(2021{\natexlab{a}})Unke, Chmiela, Sauceda, Gastegger,
  Poltavsky, Sch{\"u}tt, Tkatchenko, and M{\"u}ller]{Unke2021ChemRev}
Oliver~T. Unke, Stefan Chmiela, Huziel~E. Sauceda, Michael Gastegger, Igor
  Poltavsky, Kristof~T. Sch{\"u}tt, Alexandre Tkatchenko, and Klaus-Robert
  M{\"u}ller.
\newblock Machine learning force fields.
\newblock \emph{Chemical Reviews}, 121\penalty0 (16):\penalty0 10142--10186,
  2021{\natexlab{a}}.
\newblock \doi{10.1021/acs.chemrev.0c01111}.

\bibitem[Batzner et~al.(2022)Batzner, Musaelian, Sun, Geiger, Mailoa,
  Kornbluth, Molinari, Smidt, and Kozinsky]{Batzner2022NatCommun}
Simon Batzner, Albert Musaelian, Lixin Sun, Mario Geiger, Jonathan~P. Mailoa,
  Mordechai Kornbluth, Nicola Molinari, Tess~E. Smidt, and Boris Kozinsky.
\newblock {E(3)}-equivariant graph neural networks for data-efficient and
  accurate interatomic potentials.
\newblock \emph{Nature Communications}, 13\penalty0 (1):\penalty0 2453, 2022.
\newblock \doi{10.1038/s41467-022-29939-5}.

\bibitem[Batatia et~al.(2022)Batatia, Kov{\'a}cs, Simm, Ortner, and
  Cs{\'a}nyi]{Batatia2022MACE}
Ilyes Batatia, D{\'a}vid~P{\'e}ter Kov{\'a}cs, Gregor N.~C. Simm, Christoph
  Ortner, and G{\'a}bor Cs{\'a}nyi.
\newblock {MACE}: Higher order equivariant message passing neural networks for
  fast and accurate force fields.
\newblock In \emph{Advances in Neural Information Processing Systems
  (NeurIPS)}, volume~35, pages 11423--11436, 2022.
\newblock \doi{10.52202/068431-0830}.

\bibitem[Musaelian et~al.(2023)Musaelian, Batzner, Johansson, Sun, Owen,
  Kornbluth, and Kozinsky]{Musaelian2023NatCommun}
Albert Musaelian, Simon Batzner, Anders Johansson, Lixin Sun, Cameron~J. Owen,
  Mordechai Kornbluth, and Boris Kozinsky.
\newblock Learning local equivariant representations for large-scale atomistic
  dynamics.
\newblock \emph{Nature Communications}, 14\penalty0 (1):\penalty0 579, 2023.
\newblock \doi{10.1038/s41467-023-36329-y}.

\bibitem[Deng et~al.(2023)Deng, Zhong, Jun, Riebesell, Han, Bartel, and
  Ceder]{Deng2023NMI}
Bowen Deng, Peichen Zhong, KyuJung Jun, Janosh Riebesell, Kevin Han,
  Christopher~J. Bartel, and Gerbrand Ceder.
\newblock {CHGNet} as a pretrained universal neural network potential for
  charge-informed atomistic modelling.
\newblock \emph{Nature Machine Intelligence}, 5\penalty0 (9):\penalty0
  1031--1041, 2023.
\newblock \doi{10.1038/s42256-023-00716-3}.

\bibitem[Liao et~al.(2024)Liao, Wood, Das, and Smidt]{Liao2024ICLR}
Yi-Lun Liao, Brandon Wood, Abhishek Das, and Tess Smidt.
\newblock {EquiformerV2}: Improved equivariant transformer for scaling to
  higher-degree representations.
\newblock In \emph{International Conference on Learning Representations
  (ICLR)}, 2024.
\newblock \doi{10.48550/arXiv.2306.12059}.

\bibitem[Park et~al.(2024)Park, Kim, Hwang, and Han]{Park2024JCTC}
Yutack Park, Jaesun Kim, Seungwoo Hwang, and Seungwu Han.
\newblock Scalable parallel algorithm for graph neural network interatomic
  potentials in molecular dynamics simulations.
\newblock \emph{Journal of Chemical Theory and Computation}, 20\penalty0
  (11):\penalty0 4857--4868, 2024.
\newblock \doi{10.1021/acs.jctc.4c00190}.

\bibitem[Anstine and Isayev(2023)]{Anstine2023JPCA}
Dylan~M. Anstine and Olexandr Isayev.
\newblock Machine learning interatomic potentials and long-range physics.
\newblock \emph{The Journal of Physical Chemistry A}, 127\penalty0
  (11):\penalty0 2417--2431, 2023.
\newblock \doi{10.1021/acs.jpca.2c06778}.

\bibitem[Ghasemi et~al.(2015)Ghasemi, Hofstetter, Saha, and
  Goedecker]{Ghasemi2015PRB}
S.~Alireza Ghasemi, Albert Hofstetter, Santanu Saha, and Stefan Goedecker.
\newblock Interatomic potentials for ionic systems with density functional
  accuracy based on charge densities obtained by a neural network.
\newblock \emph{Physical Review B}, 92\penalty0 (4):\penalty0 045131, 2015.
\newblock \doi{10.1103/PhysRevB.92.045131}.

\bibitem[Ko et~al.(2021)Ko, Finkler, Goedecker, and Behler]{Ko2021NatCommun}
Tsz~Wai Ko, Jonas~A. Finkler, Stefan Goedecker, and J{\"o}rg Behler.
\newblock A fourth-generation high-dimensional neural network potential with
  accurate electrostatics including non-local charge transfer.
\newblock \emph{Nature Communications}, 12\penalty0 (1):\penalty0 398, 2021.
\newblock \doi{10.1038/s41467-020-20427-2}.

\bibitem[Unke et~al.(2021{\natexlab{b}})Unke, Chmiela, Gastegger, Sch{\"u}tt,
  Sauceda, and M{\"u}ller]{Unke2021SpookyNet}
Oliver~T. Unke, Stefan Chmiela, Michael Gastegger, Kristof~T. Sch{\"u}tt,
  Huziel~E. Sauceda, and Klaus-Robert M{\"u}ller.
\newblock {SpookyNet}: Learning force fields with electronic degrees of freedom
  and nonlocal effects.
\newblock \emph{Nature Communications}, 12\penalty0 (1):\penalty0 7273,
  2021{\natexlab{b}}.
\newblock \doi{10.1038/s41467-021-27504-0}.

\bibitem[Unke and Meuwly(2019)]{Unke2019JCTC}
Oliver~T. Unke and Markus Meuwly.
\newblock {PhysNet}: A neural network for predicting energies, forces, dipole
  moments, and partial charges.
\newblock \emph{Journal of Chemical Theory and Computation}, 15\penalty0
  (6):\penalty0 3678--3693, 2019.
\newblock \doi{10.1021/acs.jctc.9b00181}.

\bibitem[Song et~al.(2024)Song, Han, Henkelman, and Li]{Song2024JCTC}
Zichen Song, Jian Han, Graeme Henkelman, and Lei Li.
\newblock Charge-optimized electrostatic interaction atom-centered neural
  network algorithm.
\newblock \emph{Journal of Chemical Theory and Computation}, 20\penalty0
  (5):\penalty0 2088--2097, 2024.
\newblock \doi{10.1021/acs.jctc.3c01254}.

\bibitem[Cheng(2025)]{Cheng2025npj}
Bingqing Cheng.
\newblock Latent {Ewald} summation for machine learning of long-range
  interactions.
\newblock \emph{npj Computational Materials}, 11\penalty0 (1):\penalty0 80,
  2025.
\newblock \doi{10.1038/s41524-025-01577-7}.

\bibitem[King et~al.(2025)King, Kim, Zhong, and Cheng]{King2025NatCommun}
Daniel~S. King, Dongjin Kim, Peichen Zhong, and Bingqing Cheng.
\newblock Machine learning of charges and long-range interactions from energies
  and forces.
\newblock \emph{Nature Communications}, 16\penalty0 (1):\penalty0 8763, 2025.
\newblock \doi{10.1038/s41467-025-63852-x}.

\bibitem[Kim et~al.(2025)Kim, Wang, Vargas, Zhong, King, Inizan, and
  Cheng]{Kim2025JCTC}
Dongjin Kim, Xiaoyu Wang, Santiago Vargas, Peichen Zhong, Daniel~S. King,
  Theo~Jaffrelot Inizan, and Bingqing Cheng.
\newblock A universal augmentation framework for long-range electrostatics in
  machine learning interatomic potentials.
\newblock \emph{Journal of Chemical Theory and Computation}, 21\penalty0
  (24):\penalty0 12709--12724, 2025.
\newblock \doi{10.1021/acs.jctc.5c01400}.

\bibitem[Mortier et~al.(1986)Mortier, Ghosh, and Shankar]{Mortier1986JACS}
Wilfried~J. Mortier, Swapan~K. Ghosh, and S.~Shankar.
\newblock Electronegativity-equalization method for the calculation of atomic
  charges in molecules.
\newblock \emph{Journal of the American Chemical Society}, 108\penalty0
  (15):\penalty0 4315--4320, 1986.
\newblock \doi{10.1021/ja00275a013}.

\bibitem[Rappe and Goddard(1991)]{Rappe1991JPC}
Anthony~K. Rappe and William~A. Goddard, III.
\newblock Charge equilibration for molecular dynamics simulations.
\newblock \emph{The Journal of Physical Chemistry}, 95\penalty0 (8):\penalty0
  3358--3363, 1991.
\newblock \doi{10.1021/j100161a070}.

\bibitem[Chen and Mart{\'i}nez(2007)]{Chen2007CPL}
Jiahao Chen and Todd~J. Mart{\'i}nez.
\newblock {QTPIE}: Charge transfer with polarization current equalization. a
  fluctuating charge model with correct asymptotics.
\newblock \emph{Chemical Physics Letters}, 438\penalty0 (4--6):\penalty0
  315--320, 2007.
\newblock \doi{10.1016/j.cplett.2007.02.065}.

\bibitem[Verstraelen et~al.(2013)Verstraelen, Ayers, Van~Speybroeck, and
  Waroquier]{Verstraelen2013JCP}
T.~Verstraelen, P.~W. Ayers, V.~Van~Speybroeck, and M.~Waroquier.
\newblock {ACKS2}: Atom-condensed {Kohn--Sham DFT} approximated to second
  order.
\newblock \emph{The Journal of Chemical Physics}, 138\penalty0 (7):\penalty0
  074108, 2013.
\newblock \doi{10.1063/1.4791569}.

\bibitem[Han and Kim(2026)]{Han2026JCTC}
Da~Bean Han and Hyun~Woo Kim.
\newblock A charge-consistent long-range machine-learned interatomic potential
  compatible with quantum linear system algorithms.
\newblock \emph{Journal of Chemical Theory and Computation}, 22\penalty0
  (22):\penalty0 12272--12283, 2026.
\newblock \doi{10.1021/acs.jctc.6c01621}.

\bibitem[Meister and Schwarz(1994)]{Meister1994JPC}
J.~Meister and W.~H.~E. Schwarz.
\newblock Principal components of ionicity.
\newblock \emph{The Journal of Physical Chemistry}, 98\penalty0 (33):\penalty0
  8245--8252, 1994.
\newblock \doi{10.1021/j100084a048}.

\bibitem[Fonseca~Guerra et~al.(2004)Fonseca~Guerra, Handgraaf, Baerends, and
  Bickelhaupt]{FonsecaGuerra2004JCC}
C{\'e}lia Fonseca~Guerra, Jan-Willem Handgraaf, Evert~Jan Baerends, and
  F.~Matthias Bickelhaupt.
\newblock Voronoi deformation density ({VDD}) charges: Assessment of the
  {Mulliken, Bader, Hirshfeld, Weinhold, and VDD} methods for charge analysis.
\newblock \emph{Journal of Computational Chemistry}, 25\penalty0 (2):\penalty0
  189--210, 2004.
\newblock \doi{10.1002/jcc.10351}.

\bibitem[Wiberg and Rablen(2018)]{Wiberg2018JOC}
Kenneth~B. Wiberg and Paul~R. Rablen.
\newblock Atomic charges.
\newblock \emph{The Journal of Organic Chemistry}, 83\penalty0 (24):\penalty0
  15463--15469, 2018.
\newblock \doi{10.1021/acs.joc.8b02740}.

\bibitem[Cho et~al.(2020)Cho, Sylvetsky, Eshafi, Santra, Efremenko, and
  Martin]{Cho2020CPHC}
Minsik Cho, Nitai Sylvetsky, Sarah Eshafi, Golokesh Santra, Irena Efremenko,
  and Jan M.~L. Martin.
\newblock The atomic partial charges arboretum: Trying to see the forest for
  the trees.
\newblock \emph{ChemPhysChem}, 21\penalty0 (8):\penalty0 688--696, 2020.
\newblock \doi{10.1002/cphc.202000040}.

\bibitem[Hirshfeld(1977)]{Hirshfeld1977TCA}
F.~L. Hirshfeld.
\newblock Bonded-atom fragments for describing molecular charge densities.
\newblock \emph{Theoretica Chimica Acta}, 44\penalty0 (2):\penalty0 129--138,
  1977.
\newblock \doi{10.1007/BF00549096}.

\bibitem[Ko et~al.(2026)Ko, Bernales, and Aspuru-Guzik]{Ko2026AI4S}
Tsz~Wai Ko, Varinia Bernales, and Alan Aspuru-Guzik.
\newblock Foundational potentials for molecules and materials: A game changer
  in atomistic simulations?
\newblock \emph{AI for Science}, 2\penalty0 (4):\penalty0 043001, 2026.
\newblock \doi{10.1088/3050-287X/aec468}.

\bibitem[Dajnowicz et~al.(2022)Dajnowicz, Agarwal, Stevenson, Jacobson,
  Ramezanghorbani, Leswing, Friesner, Halls, and Abel]{Dajnowicz2022JPCB}
Steven Dajnowicz, Garvit Agarwal, James~M. Stevenson, Leif~D. Jacobson, Farhad
  Ramezanghorbani, Karl Leswing, Richard~A. Friesner, Mathew~D. Halls, and
  Robert Abel.
\newblock High-dimensional neural network potential for liquid electrolyte
  simulations.
\newblock \emph{The Journal of Physical Chemistry B}, 126\penalty0
  (33):\penalty0 6271--6280, 2022.
\newblock \doi{10.1021/acs.jpcb.2c03746}.

\bibitem[Eastman et~al.(2023)Eastman, Behara, Dotson, Galvelis, Herr, Horton,
  Mao, Chodera, Pritchard, Wang, De~Fabritiis, and
  Markland]{Eastman2023SciData}
Peter Eastman, Pavan~Kumar Behara, David~L. Dotson, Raimondas Galvelis, John~E.
  Herr, Josh~T. Horton, Yuezhi Mao, John~D. Chodera, Benjamin~P. Pritchard,
  Yuanqing Wang, Gianni De~Fabritiis, and Thomas~E. Markland.
\newblock {SPICE}, a dataset of drug-like molecules and peptides for training
  machine learning potentials.
\newblock \emph{Scientific Data}, 10\penalty0 (1):\penalty0 11, 2023.
\newblock \doi{10.1038/s41597-022-01882-6}.

\bibitem[Kov{\'a}cs et~al.(2025)Kov{\'a}cs, Moore, Browning, Batatia, Horton,
  Pu, Kapil, Witt, Magd{\u{a}}u, Cole, and Cs{\'a}nyi]{Kovacs2025JACS}
D{\'a}vid~P{\'e}ter Kov{\'a}cs, J.~Harry Moore, Nicholas~J. Browning, Ilyes
  Batatia, Joshua~T. Horton, Yixuan Pu, Venkat Kapil, William~C. Witt,
  Ioan-Bogdan Magd{\u{a}}u, Daniel~J. Cole, and G{\'a}bor Cs{\'a}nyi.
\newblock {MACE-OFF}: Short-range transferable machine learning force fields
  for organic molecules.
\newblock \emph{Journal of the American Chemical Society}, 147\penalty0
  (21):\penalty0 17598--17611, 2025.
\newblock \doi{10.1021/jacs.4c07099}.

\bibitem[Gong et~al.(2025)Gong, Zhang, Mu, Pu, Wang, Han, Yu, Chen, Zheng,
  Wang, Chen, Yang, Wu, Shi, Gao, Yan, and Xiang]{Gong2025NMI}
Sheng Gong, Yumin Zhang, Zhenliang Mu, Zhichen Pu, Hongyi Wang, Xu~Han, Zhiao
  Yu, Mengyi Chen, Tianze Zheng, Zhi Wang, Lifei Chen, Zhenze Yang, Xiaojie Wu,
  Shaochen Shi, Weihao Gao, Wen Yan, and Liang Xiang.
\newblock A predictive machine learning force-field framework for liquid
  electrolyte development.
\newblock \emph{Nature Machine Intelligence}, 7\penalty0 (4):\penalty0
  543--552, 2025.
\newblock \doi{10.1038/s42256-025-01009-7}.

\bibitem[Sahoo et~al.(2025)Sahoo, Maraschin, Varley, Levine, Ulissi, Zitnick,
  Takemura, Gauthier, Govindarajan, and Shuaibi]{Sahoo2025OC25}
Sushree~Jagriti Sahoo, Mikael Maraschin, Joel~B. Varley, Daniel~S. Levine,
  Zachary Ulissi, C.~Lawrence Zitnick, Wayu Takemura, Joseph~A. Gauthier,
  Nitish Govindarajan, and Muhammed Shuaibi.
\newblock Insights into {CO} dimerization at electrified {Cu} interfaces from
  large-scale machine learning simulations.
\newblock \emph{arXiv preprint arXiv:2509.17862}, 2025.
\newblock \doi{10.48550/arXiv.2509.17862}.

\bibitem[Busk et~al.(2026)Busk, Frost, Krishnan, Kristoffersen, Mikkelsen, Qin,
  Yang, Hansen, Bhowmik, and Vegge]{Busk2026SoLiD26}
Jonas Busk, Emil J.~P. Frost, Yogeshwaran Krishnan, Henrik~H. Kristoffersen,
  August E.~G. Mikkelsen, Xueping Qin, Xin Yang, Heine~A. Hansen, Arghya
  Bhowmik, and Tejs Vegge.
\newblock {SoLiD26}: A first principles solid-liquid interface dataset for
  machine-learned interatomic potentials.
\newblock \emph{arXiv preprint arXiv:2609.28013}, 2026.
\newblock \doi{10.48550/arXiv.2609.28013}.

\bibitem[Liu et~al.(2026)Liu, Han, Gong, Yang, Zheng, Xia, Yu, Xu, and
  Yan]{Liu2026FACTO}
Siyuan Liu, Chang Han, Sheng Gong, Yanping Yang, Tianze Zheng, Yu~Xia, Kuang
  Yu, Shenzhen Xu, and Wen Yan.
\newblock {FACTO}: Fast atom-centered tensor operator for accurate and
  efficient foundational machine-learned interatomic potentials.
\newblock \emph{arXiv preprint arXiv:2611.03276}, 2026.
\newblock \doi{10.48550/arXiv.2611.03276}.

\bibitem[Furness et~al.(2020)Furness, Kaplan, Ning, Perdew, and
  Sun]{Furness2020JPCL}
James~W. Furness, Aaron~D. Kaplan, Jinliang Ning, John~P. Perdew, and Jianwei
  Sun.
\newblock Accurate and numerically efficient {$\mathrm{r^2SCAN}$}
  meta-generalized gradient approximation.
\newblock \emph{The Journal of Physical Chemistry Letters}, 11\penalty0
  (19):\penalty0 8208--8215, 2020.
\newblock \doi{10.1021/acs.jpclett.0c02405}.

\bibitem[Lieb(1983)]{Lieb1983IJQC}
Elliott~H. Lieb.
\newblock Density functionals for {Coulomb} systems.
\newblock \emph{International Journal of Quantum Chemistry}, 24\penalty0
  (3):\penalty0 243--277, 1983.
\newblock \doi{10.1002/qua.560240302}.

\bibitem[Hu et~al.(2025)Hu, Huang, Zhou, Wang, Zhu, Cheng, Fu, Wang, Dai, Yu,
  and Xu]{Hu2025NatCommun}
Taiping Hu, Haichao Huang, Guobing Zhou, Xinyan Wang, Jiaxin Zhu, Zheng Cheng,
  Fangjia Fu, Xiaoxu Wang, Fuzhi Dai, Kuang Yu, and Shenzhen Xu.
\newblock Observation of dendrite formation at {Li} metal-electrolyte interface
  by a machine-learning enhanced constant potential framework.
\newblock \emph{Nature Communications}, 16\penalty0 (1):\penalty0 7379, 2025.
\newblock \doi{10.1038/s41467-025-62824-5}.

\bibitem[Darden et~al.(1993)Darden, York, and Pedersen]{Darden1993JCP}
Tom Darden, Darrin York, and Lee Pedersen.
\newblock Particle mesh {Ewald}: An $n\cdot\log(n)$ method for {Ewald} sums in
  large systems.
\newblock \emph{The Journal of Chemical Physics}, 98\penalty0 (12):\penalty0
  10089--10092, 1993.
\newblock \doi{10.1063/1.464397}.

\bibitem[Essmann et~al.(1995)Essmann, Perera, Berkowitz, Darden, Lee, and
  Pedersen]{Essmann1995JCP}
Ulrich Essmann, Lalith Perera, Max~L. Berkowitz, Tom Darden, Hsing Lee, and
  Lee~G. Pedersen.
\newblock A smooth particle mesh {Ewald} method.
\newblock \emph{The Journal of Chemical Physics}, 103\penalty0 (19):\penalty0
  8577--8593, 1995.
\newblock \doi{10.1063/1.470117}.

\bibitem[Yeh and Berkowitz(1999)]{Yeh1999JCP}
In-Chul Yeh and Max~L. Berkowitz.
\newblock Ewald summation for systems with slab geometry.
\newblock \emph{The Journal of Chemical Physics}, 111\penalty0 (7):\penalty0
  3155--3162, 1999.
\newblock \doi{10.1063/1.479595}.

\bibitem[Jordan et~al.(2024)Jordan, Jin, Boza, You, Cesista, Newhouse, and
  Bernstein]{Jordan2024Muon}
Keller Jordan, Yuchen Jin, Vlado Boza, Jiacheng You, Franz Cesista, Laker
  Newhouse, and Jeremy Bernstein.
\newblock {Muon}: An optimizer for hidden layers in neural networks.
\newblock \urlstyle{rm}\url{https://kellerjordan.github.io/posts/muon/}, 2024.

\bibitem[Loshchilov and Hutter(2019)]{Loshchilov2019ICLR}
Ilya Loshchilov and Frank Hutter.
\newblock Decoupled weight decay regularization.
\newblock In \emph{International Conference on Learning Representations
  (ICLR)}, 2019.
\newblock \doi{10.48550/arXiv.1711.05101}.

\bibitem[Mart{\'i}nez et~al.(2009)Mart{\'i}nez, Andrade, Birgin, and
  Mart{\'i}nez]{Martinez2009JCC}
L.~Mart{\'i}nez, R.~Andrade, E.~G. Birgin, and J.~M. Mart{\'i}nez.
\newblock {PACKMOL}: A package for building initial configurations for
  molecular dynamics simulations.
\newblock \emph{Journal of Computational Chemistry}, 30\penalty0 (13):\penalty0
  2157--2164, 2009.
\newblock \doi{10.1002/jcc.21224}.

\bibitem[Abraham et~al.(2015)Abraham, Murtola, Schulz, P{\'a}ll, Smith, Hess,
  and Lindahl]{Abraham2015SoftwareX}
Mark~James Abraham, Teemu Murtola, Roland Schulz, Szil{\'a}rd P{\'a}ll,
  Jeremy~C. Smith, Berk Hess, and Erik Lindahl.
\newblock {GROMACS}: High performance molecular simulations through multi-level
  parallelism from laptops to supercomputers.
\newblock \emph{SoftwareX}, 1--2:\penalty0 19--25, 2015.
\newblock \doi{10.1016/j.softx.2015.06.001}.

\bibitem[Jorgensen et~al.(1996)Jorgensen, Maxwell, and
  Tirado-Rives]{Jorgensen1996JACS}
William~L. Jorgensen, David~S. Maxwell, and Julian Tirado-Rives.
\newblock Development and testing of the {OPLS} all-atom force field on
  conformational energetics and properties of organic liquids.
\newblock \emph{Journal of the American Chemical Society}, 118\penalty0
  (45):\penalty0 11225--11236, 1996.
\newblock \doi{10.1021/ja9621760}.

\bibitem[Breneman and Wiberg(1990)]{Breneman1990JCC}
Curt~M. Breneman and Kenneth~B. Wiberg.
\newblock Determining atom-centered monopoles from molecular electrostatic
  potentials. {The} need for high sampling density in formamide conformational
  analysis.
\newblock \emph{Journal of Computational Chemistry}, 11\penalty0 (3):\penalty0
  361--373, 1990.
\newblock \doi{10.1002/jcc.540110311}.

\bibitem[Perdew et~al.(1996)Perdew, Burke, and Ernzerhof]{Perdew1996PRL}
John~P. Perdew, Kieron Burke, and Matthias Ernzerhof.
\newblock Generalized gradient approximation made simple.
\newblock \emph{Physical Review Letters}, 77\penalty0 (18):\penalty0
  3865--3868, 1996.
\newblock \doi{10.1103/PhysRevLett.77.3865}.

\bibitem[Li et~al.(2016)Li, Liu, Chen, Lin, Ren, Lin, Yang, and He]{Li2016CMS}
Pengfei Li, Xiaohui Liu, Mohan Chen, Peize Lin, Xinguo Ren, Lin Lin, Chao Yang,
  and Lixin He.
\newblock Large-scale \textit{ab initio} simulations based on systematically
  improvable atomic basis.
\newblock \emph{Computational Materials Science}, 112:\penalty0 503--517, 2016.
\newblock \doi{10.1016/j.commatsci.2015.07.004}.

\bibitem[Zhou et~al.(2025)Zhou, Zheng, Liu, Lu, Liu, Lin, Huang, Peng, Bao,
  Cai, Jin, Wu, Zhang, Jin, Ji, Shen, Liu, Sun, Cao, Sun, Liu, Chen, Liu, Li,
  Han, Liang, Bao, Deng, Liu, Chen, Ren, Zhang, Liu, Fu, Liu, Li, Wen, Tang,
  Xu, Duan, Wang, Gu, Dai, Zheng, Zhong, Xiang, Gong, Zhao, Zhang, Ou, Jiang,
  Liu, Xu, Xu, Ren, He, Zhang, and Chen]{Zhou2025JCPABACUS}
Weiqing Zhou, Daye Zheng, Qianrui Liu, Denghui Lu, Yu~Liu, Peize Lin, Yike
  Huang, Xingliang Peng, Jie~J. Bao, Chun Cai, Zuxin Jin, Jing Wu, Haochong
  Zhang, Gan Jin, Yuyang Ji, Zhenxiong Shen, Xiaohui Liu, Liang Sun, Yu~Cao,
  Menglin Sun, Jianchuan Liu, Tao Chen, Renxi Liu, Yuanbo Li, Haozhi Han,
  Xinyuan Liang, Taoni Bao, Zichao Deng, Tao Liu, Nuo Chen, Hongxu Ren,
  Xiaoyang Zhang, Zhaoqing Liu, Yiwei Fu, Maochang Liu, Zhuoyuan Li, Tongqi
  Wen, Zechen Tang, Yong Xu, Wenhui Duan, Xiaoyang Wang, Qiangqiang Gu, Fu-Zhi
  Dai, Qijing Zheng, Yang Zhong, Hongjun Xiang, Xingao Gong, Jin Zhao, Yuzhi
  Zhang, Qi~Ou, Hong Jiang, Shi Liu, Ben Xu, Shenzhen Xu, Xinguo Ren, Lixin He,
  Linfeng Zhang, and Mohan Chen.
\newblock {ABACUS}: An electronic structure analysis package for the {AI} era.
\newblock \emph{The Journal of Chemical Physics}, 163\penalty0 (19):\penalty0
  192501, 2025.
\newblock \doi{10.1063/5.0297563}.

\bibitem[Zhang et~al.(2020)Zhang, Wang, Chen, Zeng, Zhang, Wang, and
  E]{Zhang2020CPC}
Yuzhi Zhang, Haidi Wang, Weijie Chen, Jinzhe Zeng, Linfeng Zhang, Han Wang, and
  Weinan E.
\newblock {DP-GEN}: A concurrent learning platform for the generation of
  reliable deep learning based potential energy models.
\newblock \emph{Computer Physics Communications}, 253:\penalty0 107206, 2020.
\newblock \doi{10.1016/j.cpc.2020.107206}.

\bibitem[Qi et~al.(2024)Qi, Ko, Wood, Pham, and Ong]{Qi2024NPJCM}
Ji~Qi, Tsz~Wai Ko, Brandon~C. Wood, Tuan~Anh Pham, and Shyue~Ping Ong.
\newblock Robust training of machine learning interatomic potentials with
  dimensionality reduction and stratified sampling.
\newblock \emph{npj Computational Materials}, 10\penalty0 (1):\penalty0 43,
  2024.
\newblock \doi{10.1038/s41524-024-01227-4}.

\bibitem[Grimme et~al.(2010)Grimme, Antony, Ehrlich, and Krieg]{Grimme2010JCP}
Stefan Grimme, Jens Antony, Stephan Ehrlich, and Helge Krieg.
\newblock A consistent and accurate \textit{ab initio} parametrization of
  density functional dispersion correction ({DFT-D}) for the 94 elements
  {H--Pu}.
\newblock \emph{The Journal of Chemical Physics}, 132\penalty0 (15):\penalty0
  154104, 2010.
\newblock \doi{10.1063/1.3382344}.

\bibitem[Grimme et~al.(2011)Grimme, Ehrlich, and Goerigk]{Grimme2011JCC}
Stefan Grimme, Stephan Ehrlich, and Lars Goerigk.
\newblock Effect of the damping function in dispersion corrected density
  functional theory.
\newblock \emph{Journal of Computational Chemistry}, 32\penalty0 (7):\penalty0
  1456--1465, 2011.
\newblock \doi{10.1002/jcc.21759}.

\bibitem[Bengtsson(1999)]{Bengtsson1999PRB}
Lennart Bengtsson.
\newblock Dipole correction for surface supercell calculations.
\newblock \emph{Physical Review B}, 59\penalty0 (19):\penalty0 12301--12304,
  1999.
\newblock \doi{10.1103/PhysRevB.59.12301}.

\bibitem[Hjorth~Larsen et~al.(2017)Hjorth~Larsen, J{\o}rgen~Mortensen,
  Blomqvist, Castelli, Christensen, Du{\l}ak, Friis, Groves, Hammer, Hargus,
  Hermes, Jennings, Bjerre~Jensen, Kermode, Kitchin, Leonhard~Kolsbjerg, Kubal,
  Kaasbjerg, Lysgaard, Bergmann~Maronsson, Maxson, Olsen, Pastewka, Peterson,
  Rostgaard, Schi{\o}tz, Sch{\"u}tt, Strange, Thygesen, Vegge, Vilhelmsen,
  Walter, Zeng, and Jacobsen]{HjorthLarsen2017JPCM}
Ask Hjorth~Larsen, Jens J{\o}rgen~Mortensen, Jakob Blomqvist, Ivano~E.
  Castelli, Rune Christensen, Marcin Du{\l}ak, Jesper Friis, Michael~N. Groves,
  Bj{\o}rk Hammer, Cory Hargus, Eric~D. Hermes, Paul~C. Jennings, Peter
  Bjerre~Jensen, James Kermode, John~R. Kitchin, Esben Leonhard~Kolsbjerg,
  Joseph Kubal, Kristen Kaasbjerg, Steen Lysgaard, J{\'o}n Bergmann~Maronsson,
  Tristan Maxson, Thomas Olsen, Lars Pastewka, Andrew Peterson, Carsten
  Rostgaard, Jakob Schi{\o}tz, Ole Sch{\"u}tt, Mikkel Strange, Kristian~S.
  Thygesen, Tejs Vegge, Lasse Vilhelmsen, Michael Walter, Zhenhua Zeng, and
  Karsten~W. Jacobsen.
\newblock The atomic simulation environment---a {Python} library for working
  with atoms.
\newblock \emph{Journal of Physics: Condensed Matter}, 29\penalty0
  (27):\penalty0 273002, 2017.
\newblock \doi{10.1088/1361-648X/aa680e}.

\bibitem[Nos{\'e}(1984)]{Nose1984JCP}
Shuichi Nos{\'e}.
\newblock A unified formulation of the constant temperature molecular dynamics
  methods.
\newblock \emph{The Journal of Chemical Physics}, 81\penalty0 (1):\penalty0
  511--519, 1984.
\newblock \doi{10.1063/1.447334}.

\bibitem[Hoover(1985)]{Hoover1985PRA}
William~G. Hoover.
\newblock Canonical dynamics: Equilibrium phase-space distributions.
\newblock \emph{Physical Review A}, 31\penalty0 (3):\penalty0 1695--1697, 1985.
\newblock \doi{10.1103/PhysRevA.31.1695}.

\end{thebibliography}
\endgroup

\clearpage
% =========================================================================
\FloatBarrier
\clearpage

% --- Reset & format counters with S-prefix and unique hyperref anchors ---
\setcounter{section}{0}
\setcounter{subsection}{0}
\setcounter{equation}{0}
\setcounter{figure}{0}
\setcounter{table}{0}
\renewcommand{\thesection}{S\arabic{section}}
\renewcommand{\thesubsection}{S\arabic{section}.\arabic{subsection}}
\renewcommand{\theequation}{S\arabic{equation}}
\renewcommand{\thefigure}{S\arabic{figure}}
\renewcommand{\thetable}{S\arabic{table}}
\makeatletter
\renewcommand{\theHsection}{SI.\arabic{section}}
\renewcommand{\theHsubsection}{SI.\arabic{section}.\arabic{subsection}}
\renewcommand{\theHequation}{SI.\arabic{equation}}
\renewcommand{\theHfigure}{SI.\arabic{figure}}
\renewcommand{\theHtable}{SI.\arabic{table}}

% --- Independent Supplementary Reference Numbering [1]--[7] ---
\newcommand{\sirefnum@VerstraelenJCP}{1}
\newcommand{\sirefnum@DardenJCP}{2}
\newcommand{\sirefnum@EssmannJCP}{3}
\newcommand{\sirefnum@YehJCP}{4}
\newcommand{\sirefnum@BrummePRB}{5}
\newcommand{\sirefnum@RoosCP}{6}
\newcommand{\sirefnum@LandrumRDKit}{7}

\newif\if@sireffirst
\newcommand{\@printcitesi}[1]{%
  \if@sireffirst\@sireffirstfalse\else,\penalty\@m\ \fi
  \hyperlink{siref:\csname sirefnum@#1\endcsname}{\csname sirefnum@#1\endcsname}%
}
\DeclareRobustCommand{\citesi}[1]{%
  \begingroup
  \@sireffirsttrue
  [\forcsvlist{\@printcitesi}{#1}]%
  \endgroup
}
\newcommand{\sibibitem}[2]{%
  \item[\hypertarget{siref:#1}{[#1]}] #2%
}
\makeatother

\captionsetup[figure]{name={Supplementary Figure}}
\captionsetup[table]{name={Supplementary Table}}

{\centering
\seedblue{\hrule height 0.5pt}
\vskip 5mm
{\fontsize{16}{19}\selectfont\sffamily\bfseries Supplementary Information\par}
\vskip 3mm
{\normalsize\sffamily FACTO-ACKS2: A charge-density-informed machine learning interatomic potential for reactive solid-electrolyte interfaces\par}
\vskip 5mm
\seedblue{\hrule height 0.5pt}
\par}
\vskip 6mm

\section{Supplementary Methods}
\label{sec:si_methods}
% =========================================================================

\subsection{The Pristine ACKS2 Model}
\label{sec:si_pristine}

In the pristine single-charge formulation of the ACKS2~\citesi{VerstraelenJCP} model, each atom $i \in \{1, \dots, N\}$ located at nuclear position $\mathbf{R}_i$ in a periodic simulation supercell of volume $\Omega$ is represented by a single Gaussian charge $q_i$ with width $\sigma_i$ together with an auxiliary atomic potential variable $U_i$. For a periodic interfacial slab system, the total energy functional of the pristine ACKS2 model is expressed as the sum of six contributions:
\begin{equation}
E_{\mathrm{ACKS2}}^{\mathrm{pristine}}(\mathbf{q}, \mathbf{U}) = E_{\mathrm{On\text{-}site}}(\mathbf{q}) + E_{\mathrm{Coulomb}}^{\mathrm{PC\text{-}PME}}(\mathbf{q}) + E_{\mathrm{corr}}^{\mathrm{Gauss}}(\mathbf{q}) + E_{\mathrm{Coupling}}(\mathbf{q}, \mathbf{U}) + E_{\mathrm{Softness}}(\mathbf{U}) + E_{\mathrm{corr}}^{\mathrm{dipole}}(\mathbf{q}), \label{eq:si_pristine_tot}
\end{equation}
where $\mathbf{q} = (q_1, \dots, q_N)^{\mathsf{T}}$ and $\mathbf{U} = (U_1, \dots, U_N)^{\mathsf{T}}$. The physical meaning and mathematical expression of each term are given as follows:

\noindent\textbf{On-site atomic charge energy ($E_{\mathrm{On\text{-}site}}$).} Expanding the local intra-atomic energy to second order in the net atomic charge $q_i$ gives:
\begin{equation}
E_{\mathrm{On\text{-}site}}(\mathbf{q}) = \sum_{i=1}^{N} \left( \chi_i^0 q_i + \frac{1}{2} J_i q_i^2 \right), \label{eq:si_pristine_onsite}
\end{equation}
where $\chi_i^0$ and $J_i > 0$ denote the environment-dependent intrinsic electronegativity and chemical hardness of atom $i$, respectively.

\noindent\textbf{Long-range point-charge Coulomb energy ($E_{\mathrm{Coulomb}}^{\mathrm{PC\text{-}PME}}$).} The periodic electrostatic interaction among point charges $\{q_i\}_{i=1}^{N}$ centered at $\{\mathbf{R}_i\}_{i=1}^{N}$ is evaluated via smooth particle-mesh Ewald (PME) summation~\citesi{DardenJCP,EssmannJCP}:
\begin{equation}
E_{\mathrm{Coulomb}}^{\mathrm{PC\text{-}PME}}(\mathbf{q}) = E_{\mathrm{real}} + E_{\mathrm{recip}} + E_{\mathrm{self}}. \label{eq:si_pme_decomp}
\end{equation}
Here, $E_{\mathrm{real}}$, $E_{\mathrm{recip}}$ and $E_{\mathrm{self}}$ represent the energy contributions from the real space, reciprocal space and self energy, respectively,
\begin{align}
E_{\mathrm{real}} &= \frac{1}{2} \sum_{i=1}^{N} \sum_{j \neq i}^{N_{\mathrm{neigh}}} q_i q_j \frac{\operatorname{erfc}\!\left(\frac{r_{ij}}{\sqrt{2}\eta}\right)}{r_{ij}}, \label{eq:si_pme_real} \\
E_{\mathrm{recip}} &= \frac{2\pi}{\Omega} \sum_{\mathbf{k}\neq \mathbf{0}} \frac{\exp\!\left(-\frac{\eta^2|\mathbf{k}|^2}{2}\right)}{|\mathbf{k}|^2} \left|\sum_{i=1}^{N} q_i \exp\!\left(\mathrm{i}\mathbf{k}\cdot\mathbf{R}_i\right)\right|^2, \label{eq:si_pme_recip} \\
E_{\mathrm{self}} &= -\sum_{i=1}^{N} \frac{q_i^2}{\sqrt{2\pi}\eta}, \label{eq:si_pme_self}
\end{align}
where $\eta$ denotes the Gaussian screening width, related to the Ewald splitting parameter $\kappa$ used in PME calculations by $\eta = \frac{1}{\sqrt{2}\kappa}$. $r_{ij} = |\mathbf{R}_i - \mathbf{R}_j|$ is the minimum-image interatomic distance.

\noindent\textbf{Short-range Gaussian electrostatic correction ($E_{\mathrm{corr}}^{\mathrm{Gauss}}$).} Converting the point-charge PME energy into the Gaussian-charge electrostatic energy therefore requires adding the short-range pairwise correction and Gaussian self-energy:
\begin{align}
E_{\mathrm{corr}}^{\mathrm{Gauss}}(\mathbf{q}) &= -\frac{1}{2}\sum_{i=1}^{N}\sum_{\substack{j\in\mathcal{N}_i\\ j\neq i}} q_i q_j \frac{\operatorname{erfc}\!\left(\dfrac{r_{ij}}{\sqrt{2}\gamma_{ij}}\right)}{r_{ij}} + \sum_{i=1}^{N} \frac{q_i^2}{2\sqrt{\pi}\sigma_i}, \label{eq:si_pristine_gauss} \\
\gamma_{ij} &= \sqrt{\sigma_i^2 + \sigma_j^2}. \label{eq:si_pristine_gamma}
\end{align}

\noindent\textbf{Charge-potential coupling ($E_{\mathrm{Coupling}}$) and Kohn-Sham softness energy ($E_{\mathrm{Softness}}$).} Originating from the second-order Legendre transform of the non-interacting Kohn-Sham kinetic energy functional~\citesi{VerstraelenJCP}, the atomic charges couple bilinearly to the auxiliary atomic potentials $\mathbf{U}$, while the spatial range of non-local charge delocalization is governed by the symmetric bond-softness matrix $X \in \mathbf{R}^{N\times N}$:
\begin{align}
E_{\mathrm{Coupling}}(\mathbf{q}, \mathbf{U}) &= \sum_{i=1}^{N} q_i U_i = \mathbf{q}^{\mathsf{T}}\mathbf{U}, \label{eq:si_pristine_coupling} \\
E_{\mathrm{Softness}}(\mathbf{U}) &= \frac{1}{2}\sum_{i=1}^{N}\sum_{j=1}^{N} X_{ij} U_i U_j = \frac{1}{2}\mathbf{U}^{\mathsf{T}} X \mathbf{U}, \label{eq:si_pristine_softness} \\
X_{ij} &= \begin{cases}
\displaystyle X_{\mathrm{soft}} \left(\frac{2R_{ij}}{C_i + C_j}\right)^3 \left(1 - \frac{2R_{ij}}{C_i + C_j}\right)^6, & R_{ij} < \dfrac{C_i + C_j}{2}, \\[6pt]
0, & R_{ij} \ge \dfrac{C_i + C_j}{2},
\end{cases} \label{eq:si_pristine_xij} \\
X_{ii} &= -\sum_{\substack{j=1\\ j\neq i}}^{N} X_{ij}. \label{eq:si_pristine_xii}
\end{align}

\noindent\textbf{Slab dipole correction ($E_{\mathrm{corr}}^{\mathrm{dipole}}$).} For slab supercells with surface-normal axis $\alpha$ and normal box length $L_\alpha$, spurious dipolar interactions across periodic slab images are removed via~\citesi{YehJCP}:
\begin{equation}
E_{\mathrm{corr}}^{\mathrm{dipole}}(\mathbf{q}) = \frac{2\pi}{\Omega}\left[ M_\alpha(\mathbf{q})^2 - Q_{\mathrm{Total}}\sum_{i=1}^{N} q_i r_{i,\alpha}^2 - \frac{L_\alpha^2}{12} Q_{\mathrm{Total}}^2 \right], \qquad M_\alpha(\mathbf{q}) = \sum_{i=1}^{N} q_i r_{i,\alpha}. \label{eq:si_pristine_dipole}
\end{equation}

At fixed nuclear positions $\{\mathbf{R}_i\}$, $E_{\mathrm{ACKS2}}^{\mathrm{pristine}}(\mathbf{q}, \mathbf{U})$ is a quadratic functional:
\begin{equation}
E_{\mathrm{ACKS2}}^{\mathrm{pristine}}(\mathbf{q}, \mathbf{U}) = \frac{1}{2}\mathbf{q}^{\mathsf{T}} H_q \mathbf{q} + \mathbf{g}_q^{\mathsf{T}}\mathbf{q} + \mathbf{q}^{\mathsf{T}}\mathbf{U} + \frac{1}{2}\mathbf{U}^{\mathsf{T}} H_U \mathbf{U} + C_0, \label{eq:si_pristine_quad}
\end{equation}
where $H_q = \frac{\partial^2 E_{\mathrm{ACKS2}}^{\mathrm{pristine}}}{\partial \mathbf{q}\,\partial \mathbf{q}}$, $H_U = \frac{\partial^2 E_{\mathrm{ACKS2}}^{\mathrm{pristine}}}{\partial \mathbf{U}\,\partial \mathbf{U}} = X$, $\mathbf{g}_q = \left.\frac{\partial E_{\mathrm{ACKS2}}^{\mathrm{pristine}}(\mathbf{q}, \mathbf{U}=\mathbf{0})}{\partial \mathbf{q}}\right|_{\mathbf{q}=\mathbf{0}}$, and $C_0$ collects constant terms independent of $(\mathbf{q}, \mathbf{U})$.

Equilibrating the electronic degrees of freedom corresponds to solving the constrained saddle-point problem $\min_{\mathbf{q}} \max_{\mathbf{U}} E_{\mathrm{ACKS2}}^{\mathrm{pristine}}(\mathbf{q}, \mathbf{U})$ subject to global charge conservation $\mathbf{1}^{\mathsf{T}}\mathbf{q} = Q_{\mathrm{Total}}$ and the zero-mean potential gauge $\mathbf{1}^{\mathsf{T}}\mathbf{U} = 0$. Introducing Lagrange multipliers $\tilde{\lambda}$ and $\tilde{\mu}$ defines the Lagrangian:
\begin{equation}
\mathcal{L}^{\mathrm{pristine}}(\mathbf{q}, \mathbf{U}, \tilde{\lambda}, \tilde{\mu}) = E_{\mathrm{ACKS2}}^{\mathrm{pristine}}(\mathbf{q}, \mathbf{U}) + \tilde{\lambda}\!\left(\mathbf{1}^{\mathsf{T}}\mathbf{q} - Q_{\mathrm{Total}}\right) + \tilde{\mu}\!\left(\mathbf{1}^{\mathsf{T}}\mathbf{U}\right). \label{eq:si_pristine_lagr}
\end{equation}
Enforcing the first-order stationarity conditions with respect to $\mathbf{q}$, $\tilde{\lambda}$, $\mathbf{U}$, and $\tilde{\mu}$ yields:
\begin{equation}
\frac{\partial \mathcal{L}^{\mathrm{pristine}}}{\partial \mathbf{q}} = H_q \mathbf{q} + \mathbf{g}_q + \mathbf{U} + \tilde{\lambda}\mathbf{1} = \mathbf{0}, \qquad \frac{\partial \mathcal{L}^{\mathrm{pristine}}}{\partial \mathbf{U}} = \mathbf{q} + H_U \mathbf{U} + \tilde{\mu}\mathbf{1} = \mathbf{0}. \label{eq:si_pristine_stat}
\end{equation}
Combining these stationarity equations with the two linear constraints produces the $(2N+2)\times(2N+2)$ Karush-Kuhn-Tucker (KKT) linear system of the pristine ACKS2 model:
\begin{equation}
\begin{bmatrix}
H_q & \mathbf{1} & I & \mathbf{0} \\
\mathbf{1}^{\mathsf{T}} & 0 & \mathbf{0}^{\mathsf{T}} & 0 \\
I & \mathbf{0} & H_U & \mathbf{1} \\
\mathbf{0}^{\mathsf{T}} & 0 & \mathbf{1}^{\mathsf{T}} & 0
\end{bmatrix}
\begin{bmatrix}
\mathbf{q} \\
\tilde{\lambda} \\
\mathbf{U} \\
\tilde{\mu}
\end{bmatrix}
=
\begin{bmatrix}
-\mathbf{g}_q \\
Q_{\mathrm{Total}} \\
\mathbf{0} \\
0
\end{bmatrix}. \label{eq:si_pristine_kkt}
\end{equation}

\subsection{Complete Derivation of the Core-Valence Dual-Charge ACKS2 Model}
\label{sec:si_dual}

To establish a direct physical correspondence with pseudopotential Kohn-Sham DFT, where each atom consists of a frozen point-like ionic core and a diffuse valence electron distribution, we extend the pristine single-charge ACKS2 formulation by decomposing the net atomic charge $q_i$ into a fixed ionic core charge $q_i^+ \equiv Z_i > 0$ and a variable Gaussian valence electron charge $q_i^- < 0$:
\begin{equation}
q_i = q_i^+ + q_i^-, \qquad \rho_i(\mathbf{r}) = q_i^+ G_{\sigma_i^+}(\mathbf{r} - \mathbf{R}_i) + q_i^- G_{\sigma_i^-}(\mathbf{r} - \mathbf{R}_i), \label{eq:si_dual_decomp}
\end{equation}
where $\sigma_i^- > 0$ is the environment-dependent valence Gaussian width predicted by the ACKS2 parameter head, and the ionic core is taken in the point-charge limit $\sigma_i^+ \to 0^+$, reducing $\rho_i(\mathbf{r})$ to
\begin{equation}
\rho_i(\mathbf{r}) = q_i^+\delta(\mathbf{r} - \mathbf{R}_i) + q_i^- G_{\sigma_i^-}(\mathbf{r} - \mathbf{R}_i). \label{eq:si_dual_pointcore}
\end{equation}
Substituting $q_i = q_i^+ + q_i^-$ into $E_{\mathrm{On\text{-}site}}$, $E_{\mathrm{Coulomb}}^{\mathrm{PC\text{-}PME}}$, $E_{\mathrm{Coupling}}$, $E_{\mathrm{Softness}}$, and $E_{\mathrm{corr}}^{\mathrm{dipole}}$ leaves their mathematical forms unchanged in terms of the net atomic charge $q_i$. Crucially, inside $E_{\mathrm{Coulomb}}^{\mathrm{PC\text{-}PME}}$, the concentric core charge $q_i^+$ and valence charge $q_i^-$ on the same atom $i$ are combined into a single net point charge $q_i$ at $\mathbf{R}_i$, avoiding any divergent $r_{ii} = 0$ point-charge interaction in the PME summation. However, because $q_i^+$ and $q_i^-$ possess distinct spatial widths ($\sigma_i^+ \to 0^+$ versus $\sigma_i^- > 0$), the short-range Gaussian correction $E_{\mathrm{corr}}^{\mathrm{Gauss}}$ must be derived by expanding all inter-atomic and intra-atomic Coulomb interactions between the core and valence distributions:

\noindent\textbf{Inter-atomic Gaussian corrections.} Each neighbor pair $(i, j)$ ($j \in \mathcal{N}_i,\, j \neq i$) generates four Gaussian-minus-point-charge correction channels with combined widths $\gamma_{ij}^{ab} = \sqrt{(\sigma_i^a)^2 + (\sigma_j^b)^2}$ for $a, b \in \{+, -\}$:
\begin{equation}
E_{\mathrm{inter}}^{\mathrm{Gauss}} = -\frac{1}{2}\sum_{i=1}^{N}\sum_{\substack{j\in\mathcal{N}_i\\ j\neq i}} \frac{1}{r_{ij}} \sum_{a\in\{+,-\}} \sum_{b\in\{+,-\}} q_i^a q_j^b \operatorname{erfc}\!\left(\frac{r_{ij}}{\sqrt{2}\gamma_{ij}^{ab}}\right). \label{eq:si_dual_inter_4ch}
\end{equation}
In the point-core limit $\sigma_i^+, \sigma_j^+ \to 0^+$, $\gamma_{ij}^{++} \to 0^+$ and hence $\operatorname{erfc}[r_{ij}/(\sqrt{2}\gamma_{ij}^{++})] \to \operatorname{erfc}(\infty) = 0$ for all non-coincident atom pairs ($r_{ij} > 0$). Thus, the core-core ($++$) correction vanishes identically, leaving the three inter-atomic channels ($+-$, $-+$, $--$) presented in the Methods section:
\begin{equation}
E_{\mathrm{inter}}^{\mathrm{Gauss}} = -\frac{1}{2}\sum_{i=1}^{N}\sum_{\substack{j\in\mathcal{N}_i\\ j\neq i}} \frac{1}{r_{ij}}\left[ q_i^+ q_j^- \operatorname{erfc}\!\left(\frac{r_{ij}}{\sqrt{2}\gamma_{ij}^{+-}}\right) + q_i^- q_j^+ \operatorname{erfc}\!\left(\frac{r_{ij}}{\sqrt{2}\gamma_{ij}^{-+}}\right) + q_i^- q_j^- \operatorname{erfc}\!\left(\frac{r_{ij}}{\sqrt{2}\gamma_{ij}^{--}}\right) \right]. \label{eq:si_dual_inter_3ch}
\end{equation}

\begin{samepage}
\noindent\textbf{Intra-atomic core-valence interaction and Gaussian self-energies.} Within a single atom $i$ ($\mathbf{R}_i = \mathbf{R}_j$, $r_{ii} = 0$), the Coulomb attraction between the core distribution $q_i^+ G_{\sigma_i^+}$ and the concentric valence Gaussian $q_i^- G_{\sigma_i^-}$ is finite:
\begin{equation}
\begin{aligned}
E_{\mathrm{intra}}^{\mathrm{Gauss}} &= \sum_{i=1}^{N} \iint \frac{q_i^+ G_{\sigma_i^+}(\mathbf{r}-\mathbf{R}_i)\, q_i^- G_{\sigma_i^-}(\mathbf{r}'-\mathbf{R}_i)}{|\mathbf{r} - \mathbf{r}'|}\,\mathrm{d}\mathbf{r}\,\mathrm{d}\mathbf{r}' \\[4pt]
    &= \sum_{i=1}^{N} q_i^+ q_i^- \lim_{r\to 0} \frac{\operatorname{erf}\!\left[r / \left(\sqrt{2}\sqrt{(\sigma_i^+)^2 + (\sigma_i^-)^2}\right)\right]}{r} \\[4pt]
    &= \sum_{i=1}^{N} \sqrt{\frac{2}{\pi}} \frac{q_i^+ q_i^-}{\sqrt{(\sigma_i^+)^2 + (\sigma_i^-)^2}}.
\end{aligned}
\label{eq:si_dual_intra}
\end{equation}
\end{samepage}
Meanwhile, the electrostatic self-energies of the valence and core Gaussian distributions are
\begin{align}
E_{\mathrm{self}}^- &= \sum_{i=1}^{N} \frac{(q_i^-)^2}{2\sqrt{\pi}\sigma_i^-}, \label{eq:si_dual_self_m} \\
E_{\mathrm{self}}^+ &= \sum_{i=1}^{N} \frac{(q_i^+)^2}{2\sqrt{\pi}\sigma_i^+}. \label{eq:si_dual_self_p}
\end{align}
$E_{\mathrm{self}}^+$ is omitted in the point-core limit $\sigma_i^+ \to 0^+$.

\noindent\textbf{Neutral-atom intra-atomic reference baseline ($E_{q=0}$).} For an electrically neutral atom ($q_i = 0$, i.e., $q_i^- = -q_i^+$), the sum $E_{\mathrm{intra}}^{\mathrm{Gauss}} + E_{\mathrm{self}}^-$ retains a non-zero intra-atomic offset:
\begin{equation}
E_{q=0} \equiv \left.\left(E_{\mathrm{intra}}^{\mathrm{Gauss}} + E_{\mathrm{self}}^-\right)\right|_{q_i^- = -q_i^+} = -\sum_{i=1}^{N}\sqrt{\frac{2}{\pi}}\frac{(q_i^+)^2}{\sqrt{(\sigma_i^+)^2 + (\sigma_i^-)^2}} + \sum_{i=1}^{N}\frac{(q_i^+)^2}{2\sqrt{\pi}\sigma_i^-}. \label{eq:si_dual_eq0}
\end{equation}
Subtracting $E_{q=0}$ yields the complete dual-charge Gaussian correction
\begin{equation}
E_{\mathrm{corr}}^{\mathrm{Gauss}} = E_{\mathrm{inter}}^{\mathrm{Gauss}} + E_{\mathrm{intra}}^{\mathrm{Gauss}} + E_{\mathrm{self}}^- - E_{q=0}, \label{eq:si_dual_corr_gauss}
\end{equation}
ensuring that the net intra-atomic Gaussian correction vanishes identically when $q_i = 0$.

\noindent\textbf{Dual-charge KKT linear solver.} Because the ionic core charges $\mathbf{q}^+ = (q_1^+, \dots, q_N^+)^{\mathsf{T}}$ are fixed constants, only the valence charges $\mathbf{q}^- = (q_1^-, \dots, q_N^-)^{\mathsf{T}}$ and auxiliary atomic potentials $\mathbf{U} = (U_1, \dots, U_N)^{\mathsf{T}}$ enter as variational unknowns. Collecting terms by order in $(\mathbf{q}^-, \mathbf{U})$ casts the total dual-charge ACKS2 energy functional into the quadratic form:
\begin{equation}
E_{\mathrm{ACKS2}}(\mathbf{q}^-, \mathbf{U}) = \frac{1}{2}(\mathbf{q}^-)^{\mathsf{T}} H_- \mathbf{q}^- + \mathbf{g}_-^{\mathsf{T}} \mathbf{q}^- + (\mathbf{q}^-)^{\mathsf{T}}\mathbf{U} + (\mathbf{q}^+)^{\mathsf{T}}\mathbf{U} + \frac{1}{2}\mathbf{U}^{\mathsf{T}} H_U \mathbf{U} + C_0, \label{eq:si_dual_quad}
\end{equation}
where $H_- = \frac{\partial^2 E_{\mathrm{ACKS2}}}{\partial \mathbf{q}^-\,\partial \mathbf{q}^-}$, $H_U = \frac{\partial^2 E_{\mathrm{ACKS2}}}{\partial \mathbf{U}\,\partial \mathbf{U}} = X$, $\mathbf{g}_- = \left.\frac{\partial E_{\mathrm{ACKS2}}(\mathbf{q}^-, \mathbf{U}=\mathbf{0})}{\partial \mathbf{q}^-}\right|_{\mathbf{q}^-=\mathbf{0}}$, and $C_0$ collects all terms independent of $(\mathbf{q}^-, \mathbf{U})$. Imposing global charge conservation $\mathbf{1}^{\mathsf{T}}(\mathbf{q}^+ + \mathbf{q}^-) = Q_{\mathrm{Total}}$ (equivalently, $\mathbf{1}^{\mathsf{T}}\mathbf{q}^- = Q_{\mathrm{Total}} - \sum_{i=1}^{N} q_i^+$) and the zero-mean potential gauge $\mathbf{1}^{\mathsf{T}}\mathbf{U} = 0$ via Lagrange multipliers $\tilde{\lambda}$ and $\tilde{\mu}$ defines the dual-charge Lagrangian:
\begin{equation}
\mathcal{L}(\mathbf{q}^-, \mathbf{U}, \tilde{\lambda}, \tilde{\mu}) = E_{\mathrm{ACKS2}}(\mathbf{q}^-, \mathbf{U}) + \tilde{\lambda}\!\left(\mathbf{1}^{\mathsf{T}}\mathbf{q}^- - Q_{\mathrm{Total}} + \sum_{i=1}^{N} q_i^+\right) + \tilde{\mu}\!\left(\mathbf{1}^{\mathsf{T}}\mathbf{U}\right). \label{eq:si_dual_lagr}
\end{equation}
Enforcing the stationarity conditions with respect to $\mathbf{q}^-$, $\tilde{\lambda}$, $\mathbf{U}$, and $\tilde{\mu}$ gives:
\begin{equation}
\frac{\partial \mathcal{L}}{\partial \mathbf{q}^-} = H_-\mathbf{q}^- + \mathbf{g}_- + \mathbf{U} + \tilde{\lambda}\mathbf{1} = \mathbf{0}, \qquad \frac{\partial \mathcal{L}}{\partial \mathbf{U}} = \mathbf{q}^- + \mathbf{q}^+ + H_U\mathbf{U} + \tilde{\mu}\mathbf{1} = \mathbf{0}. \label{eq:si_dual_stat}
\end{equation}
Compared with the pristine single-charge KKT system, holding $\mathbf{q}^+$ fixed shifts the charge-conservation target from $Q_{\mathrm{Total}}$ to $Q_{\mathrm{Total}} - \sum_{i=1}^{N} q_i^+$ and introduces the $-\mathbf{q}^+$ source vector on the right-hand side from differentiating the core-potential coupling $(\mathbf{q}^+)^{\mathsf{T}}\mathbf{U}$, yielding the $(2N+2)\times(2N+2)$ KKT linear system:
\begin{equation}
\begin{bmatrix}
H_- & \mathbf{1} & I & \mathbf{0} \\
\mathbf{1}^{\mathsf{T}} & 0 & \mathbf{0}^{\mathsf{T}} & 0 \\
I & \mathbf{0} & H_U & \mathbf{1} \\
\mathbf{0}^{\mathsf{T}} & 0 & \mathbf{1}^{\mathsf{T}} & 0
\end{bmatrix}
\begin{bmatrix}
\mathbf{q}^- \\
\tilde{\lambda} \\
\mathbf{U} \\
\tilde{\mu}
\end{bmatrix}
=
\begin{bmatrix}
-\mathbf{g}_- \\
Q_{\mathrm{Total}} - \sum_{i=1}^{N} q_i^+ \\
-\mathbf{q}^+ \\
0
\end{bmatrix}. \label{eq:si_dual_kkt}
\end{equation}

\subsection{Non-neutral Corrections}
\label{sec:si_nonneutral_corr}

\noindent\textbf{Physical picture of periodic charged slabs with a compensating charge plate.} When $\Delta N_e = N_e - \sum_{i=1}^{N} q_i^+$ excess electrons are introduced into a periodic interfacial supercell of volume $\Omega$ (where $N_e = -\sum_{i=1}^{N} q_i^-$ is the total valence electron count), the atomic core-valence subsystem carries a non-zero net charge $Q_{\mathrm{Total}} = \sum_{i=1}^{N}(q_i^+ + q_i^-) = -\Delta N_e \neq 0$. Under three-dimensional periodic boundary conditions, solving Poisson's equation requires vanishing net charge per unit cell ($\mathbf{k} = \mathbf{0}$ neutrality) to prevent electrostatic divergence. In periodic DFT calculations employing a planar compensating charge plate (monopole gate), the overall neutral electrostatic problem can be understood physically as the superposition of two individually charge-neutral periodic subsystems: (i) the charged interfacial slab of ionic cores $\{q_i^+\}$ and valence Gaussians $\{q_i^-\}$ (net charge $Q_{\mathrm{Total}} = -\Delta N_e$) immersed in a spatially uniform neutralizing background carrying charge $+\Delta N_e = -Q_{\mathrm{Total}}$; and (ii) a planar compensating charge plate carrying charge $Q_{\mathrm{gate}} = +\Delta N_e = -Q_{\mathrm{Total}}$ placed in the vacuum region parallel to the slab surface, embedded in an opposite uniform background carrying charge $-\Delta N_e = +Q_{\mathrm{Total}}$. Upon superposing the two subsystems, the two equal and opposite uniform backgrounds cancel out identically everywhere in space, leaving the physical configuration of a charged electrode-electrolyte interface balanced by a localized counter-charge plate in the vacuum region rather than an unphysical jellium background permeating the condensed phase~\citesi{BrummePRB}. Consequently, evaluating the first subsystem for finite-width Gaussian charges requires adding a Gaussian non-neutral background correction $E_{\mathrm{non\text{-}neutral}}^{\mathrm{Gauss}}$ to the point-charge PME baseline, while coupling with the second subsystem introduces the compensating plate interaction energy $E_{\mathrm{gate}}$:
\begin{equation}
E_{\mathrm{ACKS2}}^{\mathrm{non\text{-}neutral}} = E_{\mathrm{ACKS2}} + E_{\mathrm{non\text{-}neutral}}^{\mathrm{Gauss}} + E_{\mathrm{gate}}. \label{eq:si_nonneutral_tot}
\end{equation}

\noindent\textbf{Gaussian non-neutral background correction ($E_{\mathrm{non\text{-}neutral}}^{\mathrm{Gauss}}$).} For the first subsystem ($Q_{\mathrm{Total}} \neq 0$ in a uniform neutralizing background), standard Ewald summation for point charges contributes the background term $-\frac{\pi Q_{\mathrm{Total}}^2}{2\Omega\kappa^2}$, which is already included in $E_{\mathrm{Coulomb}}^{\mathrm{PC\text{-}PME}}(\mathbf{q}^+ + \mathbf{q}^-)$. Gaussian charge distributions of width $\sigma$ will introduce an additional correction term,
\begin{equation}
\frac{2\pi Q_{\mathrm{Total}}}{\Omega}\sum_{i} \sigma_i^2 q_i. \label{eq:si_gauss_bg_extra}
\end{equation}
Therefore, the complete non-neutral background correction for \textbf{Gaussian charges} takes the form
\begin{equation}
E_{\mathrm{non\text{-}neutral}}^{\mathrm{Gauss}} = -\frac{\pi Q_{\mathrm{Total}}^2}{2\Omega\kappa^2} + \frac{2\pi Q_{\mathrm{Total}}}{\Omega}\sum_{i=1}^{N} \sigma_i^2 q_i. \label{eq:si_gauss_bg_single}
\end{equation}
Treating the dual-charge system as $N$ ionic cores $(q_i^+, \sigma_i^+)$ and $N$ valence Gaussians $(q_i^-, \sigma_i^-)$ therefore requires supplementing point-charge PME with the finite-width term:
\begin{equation}
E_{\mathrm{non\text{-}neutral}}^{\mathrm{Gauss}} = -\frac{\pi Q_{\mathrm{Total}}^2}{2\Omega\kappa^2} + \frac{2\pi}{\Omega} Q_{\mathrm{Total}} \sum_{i=1}^{N} \left[ (\sigma_i^+)^2 q_i^+ + (\sigma_i^-)^2 q_i^- \right]. \label{eq:si_gauss_bg_dual}
\end{equation}
In the point-core limit $\sigma_i^+ \to 0$, the core contribution vanishes and $E_{\mathrm{non\text{-}neutral}}^{\mathrm{Gauss}}$ reduces to $\frac{2\pi}{\Omega} Q_{\mathrm{Total}} \sum_{i=1}^{N} (\sigma_i^-)^2 q_i^-$. For neutral systems ($Q_{\mathrm{Total}} = 0$), $E_{\mathrm{non\text{-}neutral}}^{\mathrm{Gauss}}$ also vanishes identically.

\noindent\textbf{Periodic monopole potential and compensating charge plate energy ($E_{\mathrm{gate}}$).} Let $\alpha$ denote the direct-lattice direction normal to the compensating plate located at fractional coordinate $s_{\mathrm{gate}}$, $A_\alpha$ the cross-sectional area spanned by the two in-plane lattice vectors, and $L_\alpha = \Omega / A_\alpha$ the interplanar normal period (applicable to both orthogonal and non-orthogonal cells). For each atom $i$ with fractional coordinate $u_{i,\alpha}$, its minimum-image fractional displacement from the plate is wrapped into $s_i = \operatorname{wrap}(u_{i,\alpha} - s_{\mathrm{gate}}) \in [-1/2,\, 1/2)$, corresponding to normal distance $z_i = L_\alpha s_i$. In the second subsystem, the periodic compensating plate of charge $Q_{\mathrm{gate}} = \Delta N_e = -Q_{\mathrm{Total}}$ and its neutralizing background $-Q_{\mathrm{gate}}/\Omega$ satisfy the one-dimensional periodic Poisson equation $\frac{\mathrm{d}^2 V_{\mathrm{mono}}}{\mathrm{d}z^2} = -\frac{4\pi Q_{\mathrm{gate}}}{A_\alpha}\left[\delta_{\mathrm{per}}(z) - \frac{1}{L_\alpha}\right]$. Integrating twice under periodic continuity at $z = \pm L_\alpha/2$, the electric-field jump across $z = 0$, and the zero cell-average potential gauge $\frac{1}{L_\alpha}\int_{-L_\alpha/2}^{L_\alpha/2} V_{\mathrm{mono}}(z)\,\mathrm{d}z = 0$ yields the analytical monopole potential acting on a unit positive charge:
\begin{equation}
V_{\mathrm{mono}}(s) = \frac{2\pi Q_{\mathrm{gate}} L_\alpha}{A_\alpha}\,g(s), \qquad g(s) = s^2 - |s| + \frac{1}{6}, \label{eq:si_vmono}
\end{equation}
where $s^2$ arises from the uniform compensating background, $-|s|$ represents the cusp generated by the planar $\delta$-sheet at $s = 0$, and $+\frac{1}{6}$ enforces zero mean potential across the cell. Integrating the total charge density $\rho_{\mathrm{Total}}(\mathbf{r}) = \rho_+(\mathbf{r}) + \rho_-(\mathbf{r}) + \rho_{\mathrm{gate}}(\mathbf{r})$ against $V_{\mathrm{mono}}$ yields three energy contributions:
\begin{itemize}
\item \textbf{Ionic-core-plate interaction:} Point ionic cores $\rho_+(\mathbf{r}) = \sum_{i=1}^{N} q_i^+\delta(\mathbf{r}-\mathbf{R}_i)$ sample $V_{\mathrm{mono}}$ directly at the nuclear positions, giving $E_{q^+} = \frac{2\pi Q_{\mathrm{gate}} L_\alpha}{A_\alpha}\sum_{i=1}^{N} q_i^+ g(s_i)$.
\item \textbf{Valence-Gaussian-plate interaction:} Because $V_{\mathrm{mono}}$ varies only along the normal direction, the three-dimensional integral $\int q_i^- G_{\sigma_i^-}(\mathbf{r}-\mathbf{R}_i) V_{\mathrm{mono}}(\mathbf{r})\,\mathrm{d}\mathbf{r}$ reduces exactly to a one-dimensional Gaussian expectation over normal displacement $X_i \sim \mathcal{N}(L_\alpha s_i, (\sigma_i^-)^2)$. Evaluating $\mathbb{E}[X_i^2] = L_\alpha^2(s_i^2 + \tau_i^2)$ and the folded-normal absolute moment $\mathbb{E}[|X_i|]$ on the principal branch with dimensionless width $\tau_i = \sigma_i^- / L_\alpha$ yields $E_{q^-} = \frac{2\pi Q_{\mathrm{gate}} L_\alpha}{A_\alpha}\sum_{i=1}^{N} q_i^- \bar{g}(s_i, \tau_i)$.
\item \textbf{Plate self-energy:} Evaluating $\frac{1}{2}\int_\Omega \rho_{\mathrm{gate}}(\mathbf{r}) V_{\mathrm{mono}}(\mathbf{r})\,\mathrm{d}\mathbf{r}$ at $s = 0$ (where $g(0) = 1/6$, with the factor $1/2$ preventing double counting of electrostatic self-interaction) yields the coordinate-independent constant $E_{\mathrm{gate,self}} = \frac{2\pi Q_{\mathrm{gate}}^2 L_\alpha}{12 A_\alpha}$.
\end{itemize}
Summing these three contributions gives the total compensating plate energy and Gaussian-smoothed shape function:
\begin{align}
E_{\mathrm{gate}} &= E_{q^+} + E_{q^-} + E_{\mathrm{gate,self}} = \frac{2\pi Q_{\mathrm{gate}} L_\alpha}{A_\alpha} \left[ \sum_{i=1}^{N} q_i^+ g(s_i) + \sum_{i=1}^{N} q_i^- \bar{g}(s_i, \tau_i) + \frac{Q_{\mathrm{gate}}}{12} \right], \label{eq:si_egate} \\
\bar{g}(s_i, \tau_i) &= s_i^2 + \tau_i^2 - \sqrt{\frac{2}{\pi}}\tau_i \exp\!\left(-\frac{s_i^2}{2\tau_i^2}\right) - s_i\operatorname{erf}\!\left(\frac{s_i}{\sqrt{2}\tau_i}\right) + \frac{1}{6}. \label{eq:si_gbar}
\end{align}
Here $\bar{g}(s_i, \tau_i)$ smoothly regularizes the derivative cusp at $s_i = 0$ and recovers $\lim_{\tau_i \to 0^+} \bar{g}(s_i, \tau_i) = g(s_i)$ in the point-charge limit. Both $E_{\mathrm{non\text{-}neutral}}^{\mathrm{Gauss}}$ and $E_{\mathrm{gate}}$ enter the dual-charge KKT linear system directly through their derivatives with respect to $\mathbf{q}^-$ in $H_-$ and $\mathbf{g}_-$.

\noindent\textbf{Modified slab dipole correction ($E_{\mathrm{corr}}^{\mathrm{dipole}}$) for non-neutral slabs.}
When a compensating charge plate carrying $Q_{\mathrm{gate}} = \Delta N_e = -Q_{\mathrm{Total}}$ is introduced at normal position $r_{\mathrm{gate},\alpha} = s_{\mathrm{gate}} L_\alpha$, the slab dipole correction in Eq.~\eqref{eq:si_pristine_dipole} must also incorporate the compensating plate. Keeping the same functional structure as Eq.~\eqref{eq:si_pristine_dipole}, the modified slab dipole correction term can be written as:
\begin{equation}
E_{\mathrm{corr}}^{\mathrm{dipole}}(\mathbf{q}, Q_{\mathrm{gate}}) = \frac{2\pi}{\Omega}\left[ \left(M_{\alpha}^{\mathrm{tot}}\right)^2 - Q_{\mathrm{sys}} S_{2,\alpha}^{\mathrm{tot}} - \frac{L_\alpha^2}{12} Q_{\mathrm{sys}}^2 \right], \label{eq:si_nonneutral_dipole}
\end{equation}
with
\begin{equation}
Q_{\mathrm{sys}} = \sum_{i=1}^{N} (q_i^+ + q_i^-) + Q_{\mathrm{gate}}, \qquad
M_{\alpha}^{\mathrm{tot}} = \sum_{i=1}^{N} (q_i^+ + q_i^-) r_{i,\alpha} + Q_{\mathrm{gate}} r_{\mathrm{gate},\alpha}, \qquad
S_{2,\alpha}^{\mathrm{tot}} = \sum_{i=1}^{N} (q_i^+ + q_i^-) r_{i,\alpha}^2 + Q_{\mathrm{gate}} r_{\mathrm{gate},\alpha}^2. \label{eq:si_nonneutral_dipole_moments}
\end{equation}
On the charge-conserved KKT manifold where $Q_{\mathrm{sys}} = Q_{\mathrm{Total}} + Q_{\mathrm{gate}} = 0$, the last two terms in Eq.~\eqref{eq:si_nonneutral_dipole} vanish identically and the equilibrium dipole energy reduces to
\begin{equation}
\left.E_{\mathrm{corr}}^{\mathrm{dipole}}\right|_{Q_{\mathrm{sys}}=0} = \frac{2\pi}{\Omega}\left(\sum_{i=1}^{N} (q_i^+ + q_i^-) r_{i,\alpha} + Q_{\mathrm{gate}} r_{\mathrm{gate},\alpha}\right)^2 \label{eq:si_nonneutral_dipole_eq}
\end{equation}

% =========================================================================
\clearpage
\section{Supplementary Notes}
\label{sec:si_notes}
% =========================================================================

\subsection{Transferability Across Variable Interfacial Electron Counts}
\label{sec:si_note_nonneutral}
\begin{figure}[!htbp]
    \centering
    \includegraphics[width=0.95\textwidth]{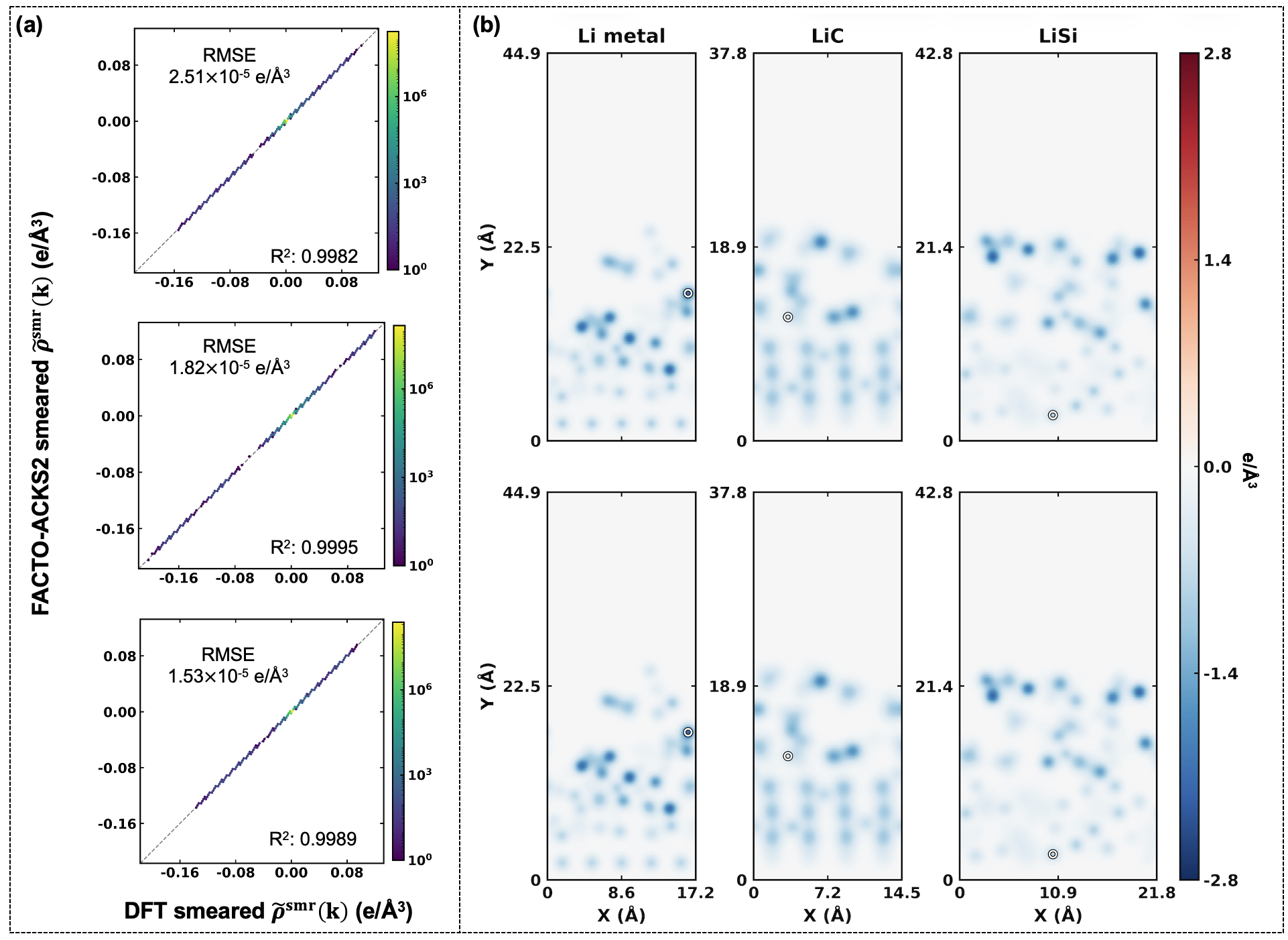}
    \caption{\textbf{Transferability of FACTO-ACKS2 to non-neutral interfacial configurations with variable total electron counts.} (\textbf{a}) Parity plots comparing FACTO-ACKS2 predictions with DFT reference values for Gaussian-smoothed reciprocal-space valence electronic charge-density coefficients at Li metal, LiC, and LiSi interfaces (top to bottom). (\textbf{b}) Real-space cross sections of the smoothed valence electronic charge density reconstructed from reciprocal-space coefficients for representative Li metal, LiC, and LiSi interfaces (left to right). The upper and lower rows show DFT and FACTO-ACKS2 results, respectively. Each column compares the same full-cell $XY$ plane through a selected atom, whose projected position is marked by a circle. All maps share a common color scale, with negative values reflecting the electronic charge convention.}
    \label{fig:si_nonneutral}
\end{figure}

Because global charge conservation enters the ACKS2 KKT linear system explicitly as a constraint, we further examined whether the ACKS2 branch parameterized solely on neutral ($Q_{\mathrm{Total}} = 0$) interfaces can predict charge density distributions when the total electron number is varied by prescribing a non-zero system charge $Q_{\mathrm{Total}}$ in the KKT solver. Specifically, we randomly sample 1,000 configurations for each anode from the full dataset (3,000 configurations in total) and assign each system a random excess electron count within the range of $[-0.15,\, 0.25]$. We further perform single-point DFT calculations to obtain charge densities. We note that the non-neutral ACKS2 energy formulation should completely consider the non-neutral correction terms mentioned in Supplementary Section~\ref{sec:si_nonneutral_corr}. The model accurately reproduces both reciprocal-space ($\mathrm{RMSE} = 2.51\times 10^{-5}$, $1.82\times 10^{-5}$, and $1.53\times 10^{-5}~e\cdot\text{\AA}^{-3}$ for metallic $\mathrm{Li}$, $\mathrm{LiC}_4$, and $\mathrm{Li}_{15}\mathrm{Si}_4$, respectively) and real-space DFT charge densities for non-neutral interfacial configurations (Supplementary Fig.~\ref{fig:si_nonneutral}), demonstrating strong physical transferability across different charge states.

\clearpage
\subsection{Benchmark of Li-F Bond Dissociation Against SA-CASSCF}
\label{sec:si_note_lif}
\begin{figure}[!t]
    \centering
    \includegraphics[width=0.90\textwidth]{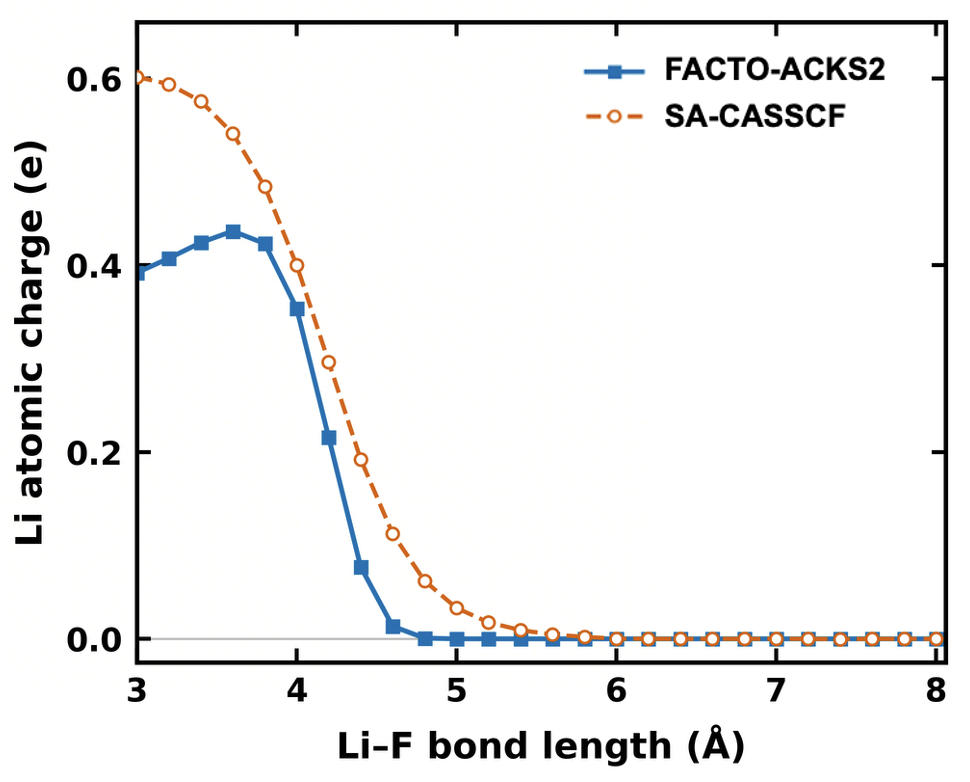}
    \caption{\textbf{Comparison of $\mathrm{Li}$ atomic charge predicted by FACTO-ACKS2 and SA-CASSCF along the $\mathrm{Li\text{-}F}$ bond dissociation pathway.} Evolution of the net $\mathrm{Li}$ atomic charge (in $e$) as a function of the $\mathrm{Li\text{-}F}$ internuclear distance ($3.0\text{-}8.0~\text{\AA}$). Both FACTO-ACKS2 (blue solid curve with filled squares) and the multireference SA-CASSCF benchmark (orange dashed curve with open circles) capture the ionic-to-neutral charge-transfer transition around $3.8\text{-}4.8~\text{\AA}$ and converge to neutral atomic fragments ($q_{\mathrm{Li}} = 0~e$) in the dissociation limit.}
    \label{fig:si_lif}
\end{figure}

In this work, our motivation for extending the original single-charge ACKS2 formulation to the dual-charge core-valence representation ($q_i = q_i^+ + q_i^-$) is to mirror the frozen-core plus valence-electron partition of pseudopotential DFT and thereby establish a direct, physically consistent comparison with reference DFT charge densities. To verify that this intrinsic bond-dissociation advantage of the ACKS2 formalism is faithfully preserved under our dual-charge extension and end-to-end joint parameterization, we evaluated the $\mathrm{Li}$ atomic charge along the homolytic dissociation pathway of a diatomic $\mathrm{Li\text{-}F}$ molecule across bond lengths $r_{\mathrm{Li\text{-}F}} \in [3.0,\, 8.0]~\text{\AA}$ and benchmarked the FACTO-ACKS2 predictions against multireference state-averaged complete active space self-consistent field (SA-CASSCF)~\citesi{RoosCP} calculations (Supplementary Fig.~\ref{fig:si_lif}). As $r_{\mathrm{Li\text{-}F}}$ increases from $3.0$ to $8.0~\text{\AA}$, FACTO-ACKS2 accurately reproduces the ionic-to-neutral charge-transfer transition between $3.8$ and $4.8~\text{\AA}$ and converges cleanly to neutral fragments ($q_{\mathrm{Li}} = 0~e$) for $r_{\mathrm{Li\text{-}F}} \ge 4.8~\text{\AA}$, in close agreement with the SA-CASSCF reference profile. This capability is critical for faithfully modeling reductive bond-breaking reactions and radical intermediates during solid-electrolyte interphase (SEI) formation.

% =========================================================================
\section{Supplementary Figures}
\label{sec:si_figures}
% =========================================================================

\begin{figure}[!t]
    \centering
    \includegraphics[width=0.90\textwidth]{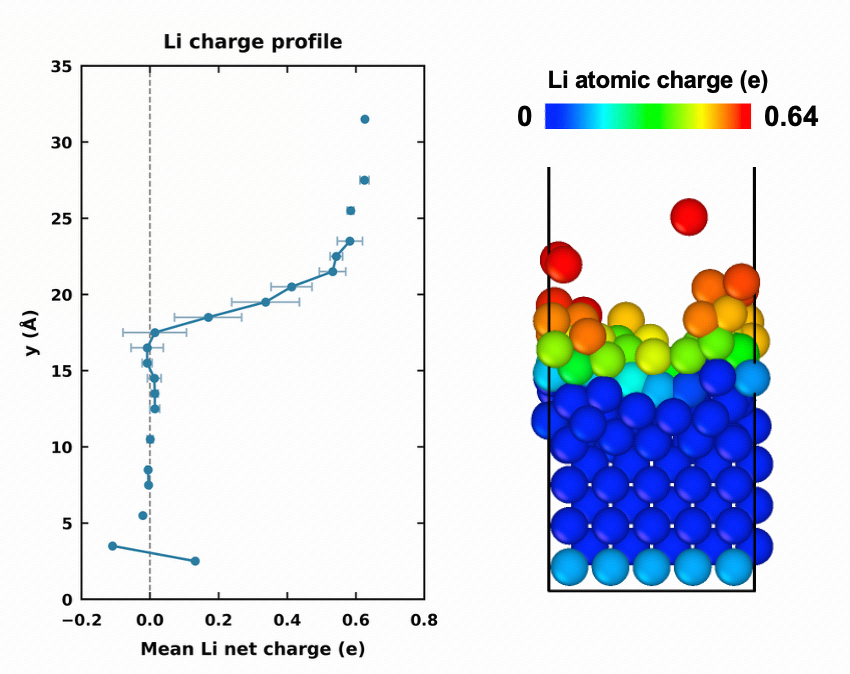}
    \caption{\textbf{Lithium atomic charge distribution across a metallic Li-electrolyte interface predicted by FACTO-ACKS2.} Left: mean $\mathrm{Li}$ net charge ($e$) as a function of the slab-normal coordinate, with horizontal error bars indicating standard deviations within each height bin and the vertical dashed line marking $0~e$. Right: corresponding spatial distribution of $\mathrm{Li}$ atoms colored by predicted ACKS2 atomic charge ($0$ to $0.64~e$), with non-Li atoms omitted for clarity.}
    \label{fig:si_li_charge}
\end{figure}

% =========================================================================
\FloatBarrier
\section{Supplementary Tables}
\label{sec:si_tables}
% =========================================================================

\begin{longtable}{@{} >{\bfseries}l p{6.2cm} c c @{}}
\caption{\textbf{Summary of the 43 electrolyte species (3 lithium salts, 20 primary solvents and diluents, and 20 electrolyte additives) in the explored interfacial chemical space.} 2D chemical structures are rendered at a uniform bond length using RDKit~\citesi{LandrumRDKit}.}
\label{tab:si_electrolytes} \\
\toprule
\textbf{Abbreviation} & \textbf{Chemical Name} & \textbf{Formula} & \textbf{2D Structure} \\
\midrule
\endfirsthead
\multicolumn{4}{@{}l}{\small\textit{Supplementary Table S1 (continued)}} \\[2pt]
\toprule
\textbf{Abbreviation} & \textbf{Chemical Name} & \textbf{Formula} & \textbf{2D Structure} \\
\midrule
\endhead
\midrule
\multicolumn{4}{r@{}}{\small\textit{Continued on next page}} \\
\endfoot
\bottomrule
\endlastfoot
\multicolumn{4}{@{}l}{\textbf{Lithium salts (3 species)}} \\
\midrule
LiPF6 & Lithium hexafluorophosphate & $\text{LiPF}_6$ & \raisebox{-0.45\height}{\includegraphics[width=3.6cm]{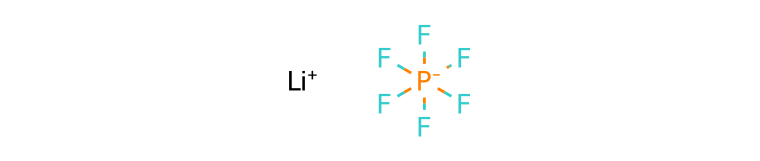}} \\[4pt]
LiFSI & Lithium bis(fluorosulfonyl)imide & $\text{LiF}_2\text{NO}_4\text{S}_2$ & \raisebox{-0.45\height}{\includegraphics[width=3.6cm]{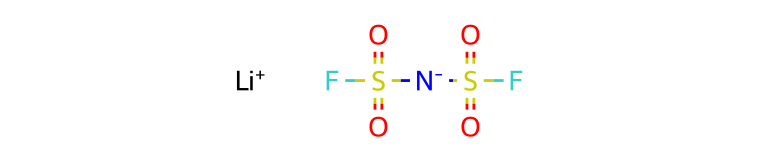}} \\[4pt]
LiTFSI & Lithium bis(trifluoromethanesulfonyl)imide & $\text{LiC}_2\text{F}_6\text{NO}_4\text{S}_2$ & \raisebox{-0.45\height}{\includegraphics[width=3.6cm]{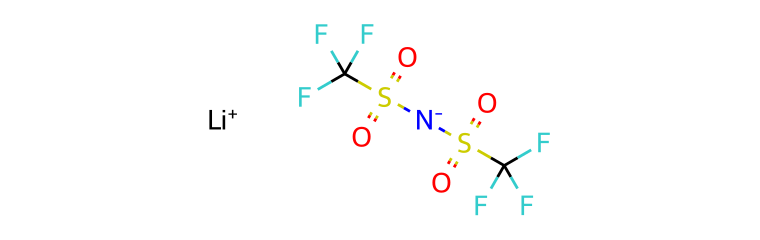}} \\[4pt]
\midrule
\multicolumn{4}{@{}l}{\textbf{Primary solvents and diluents (20 species)}} \\
\midrule
TTE & 1,1,2,2-Tetrafluoroethyl 2,2,3,3-tetrafluoropropyl ether & $\text{C}_5\text{H}_4\text{F}_8\text{O}$ & \raisebox{-0.45\height}{\includegraphics[width=3.6cm]{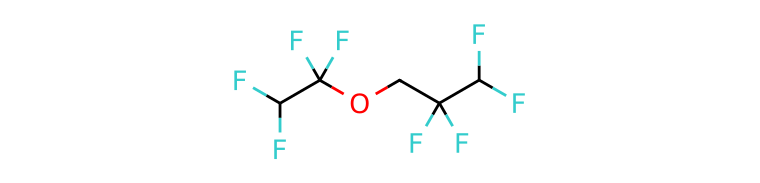}} \\[4pt]
THF & Tetrahydrofuran & $\text{C}_4\text{H}_8\text{O}$ & \raisebox{-0.45\height}{\includegraphics[width=3.6cm]{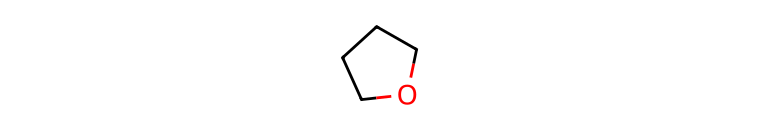}} \\[4pt]
BTFE & Bis(2,2,2-trifluoroethyl) ether & $\text{C}_4\text{H}_4\text{F}_6\text{O}$ & \raisebox{-0.45\height}{\includegraphics[width=3.6cm]{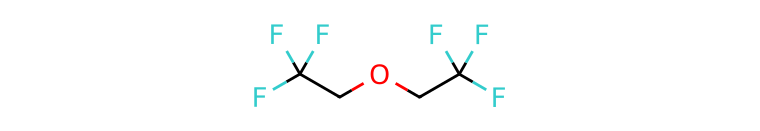}} \\[4pt]
MA & Methyl acetate & $\text{C}_3\text{H}_6\text{O}_2$ & \raisebox{-0.45\height}{\includegraphics[width=3.6cm]{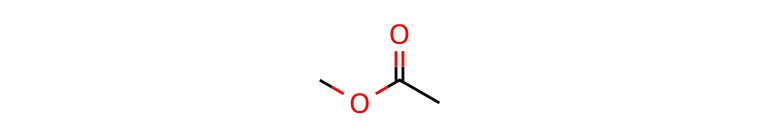}} \\[4pt]
DMSO & Dimethyl sulfoxide & $\text{C}_2\text{H}_6\text{OS}$ & \raisebox{-0.45\height}{\includegraphics[width=3.6cm]{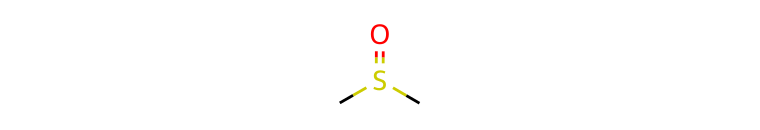}} \\[4pt]
DOL & 1,3-Dioxolane & $\text{C}_3\text{H}_6\text{O}_2$ & \raisebox{-0.45\height}{\includegraphics[width=3.6cm]{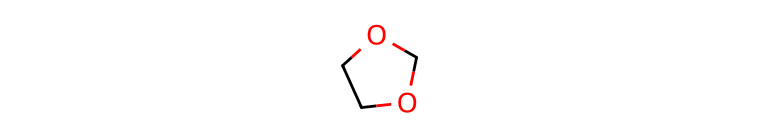}} \\[4pt]
DME & Dimethyl ether & $\text{C}_2\text{H}_6\text{O}$ & \raisebox{-0.45\height}{\includegraphics[width=3.6cm]{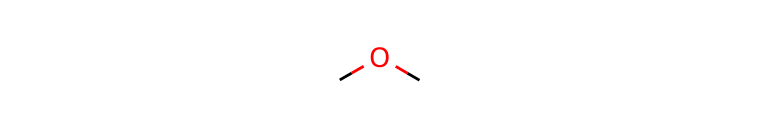}} \\[4pt]
EC & Ethylene carbonate & $\text{C}_3\text{H}_4\text{O}_3$ & \raisebox{-0.45\height}{\includegraphics[width=3.6cm]{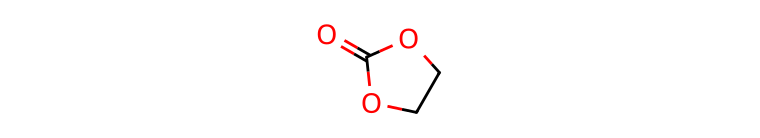}} \\[4pt]
EMC & Ethyl methyl carbonate & $\text{C}_4\text{H}_8\text{O}_3$ & \raisebox{-0.45\height}{\includegraphics[width=3.6cm]{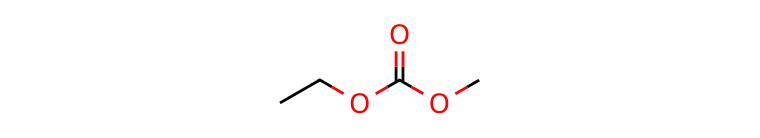}} \\[4pt]
DEC & Diethyl carbonate & $\text{C}_5\text{H}_{10}\text{O}_3$ & \raisebox{-0.45\height}{\includegraphics[width=3.6cm]{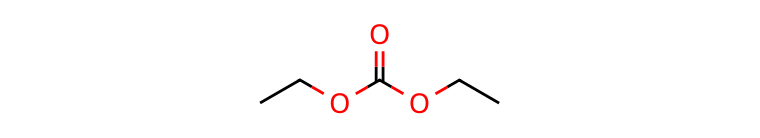}} \\[4pt]
DMC & Dimethyl carbonate & $\text{C}_3\text{H}_6\text{O}_3$ & \raisebox{-0.45\height}{\includegraphics[width=3.6cm]{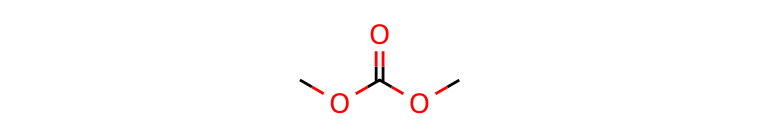}} \\[4pt]
PC & Propylene carbonate & $\text{C}_4\text{H}_6\text{O}_3$ & \raisebox{-0.45\height}{\includegraphics[width=3.6cm]{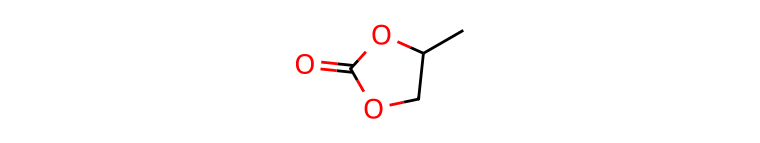}} \\[4pt]
DMET & 1,2-Dimethoxyethane (monoglyme) & $\text{C}_4\text{H}_{10}\text{O}_2$ & \raisebox{-0.45\height}{\includegraphics[width=3.6cm]{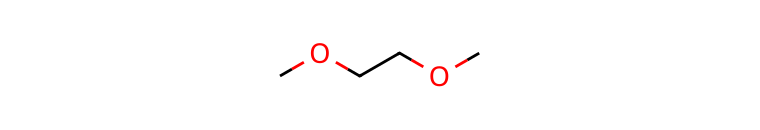}} \\[4pt]
DEGDM & Diethylene glycol dimethyl ether (diglyme) & $\text{C}_6\text{H}_{14}\text{O}_3$ & \raisebox{-0.45\height}{\includegraphics[width=3.6cm]{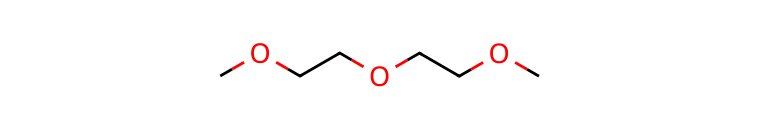}} \\[4pt]
TGDME & Triethylene glycol dimethyl ether (triglyme) & $\text{C}_8\text{H}_{18}\text{O}_4$ & \raisebox{-0.45\height}{\includegraphics[width=3.6cm]{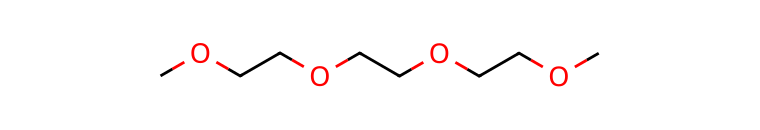}} \\[4pt]
METHF & 2-Methyltetrahydrofuran & $\text{C}_5\text{H}_{10}\text{O}$ & \raisebox{-0.45\height}{\includegraphics[width=3.6cm]{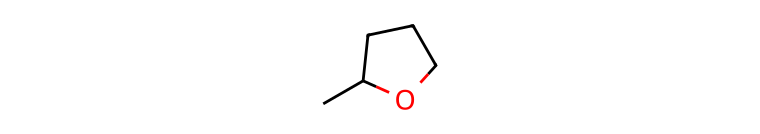}} \\[4pt]
FEMC & Methyl 2,2,2-trifluoroethyl carbonate & $\text{C}_4\text{H}_5\text{F}_3\text{O}_3$ & \raisebox{-0.45\height}{\includegraphics[width=3.6cm]{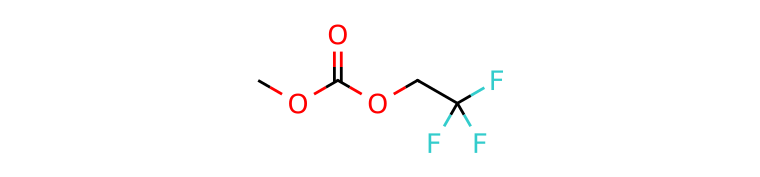}} \\[4pt]
GBL & $\gamma$-Butyrolactone & $\text{C}_4\text{H}_6\text{O}_2$ & \raisebox{-0.45\height}{\includegraphics[width=3.6cm]{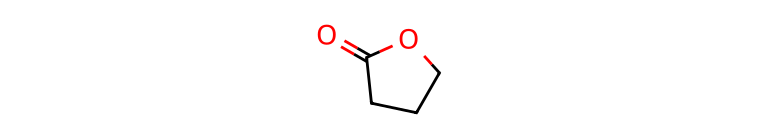}} \\[4pt]
SFL & Sulfolane (tetrahydrothiophene 1,1-dioxide) & $\text{C}_4\text{H}_8\text{O}_2\text{S}$ & \raisebox{-0.45\height}{\includegraphics[width=3.6cm]{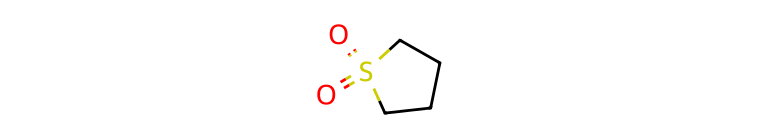}} \\[4pt]
AN & Acetonitrile & $\text{C}_2\text{H}_3\text{N}$ & \raisebox{-0.45\height}{\includegraphics[width=3.6cm]{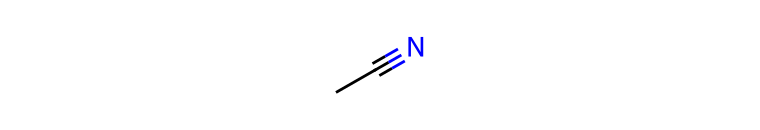}} \\[4pt]
\midrule
\multicolumn{4}{@{}l}{\textbf{Electrolyte additives (20 species)}} \\
\midrule
SO2Cl2 & Sulfuryl chloride & $\text{SO}_2\text{Cl}_2$ & \raisebox{-0.45\height}{\includegraphics[width=3.6cm]{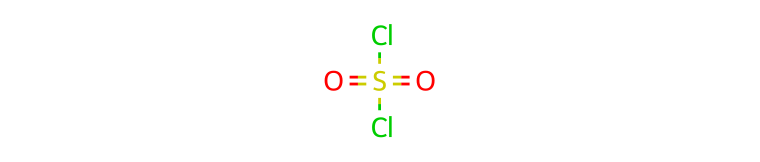}} \\[4pt]
LiDFOB & Lithium difluoro(oxalato)borate & $\text{LiBC}_2\text{F}_2\text{O}_4$ & \raisebox{-0.45\height}{\includegraphics[width=3.6cm]{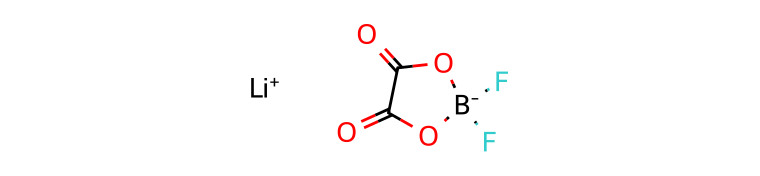}} \\[4pt]
LiI & Lithium iodide & $\text{LiI}$ & \raisebox{-0.45\height}{\includegraphics[width=3.6cm]{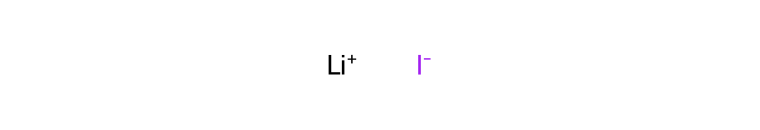}} \\[4pt]
LiBr & Lithium bromide & $\text{LiBr}$ & \raisebox{-0.45\height}{\includegraphics[width=3.6cm]{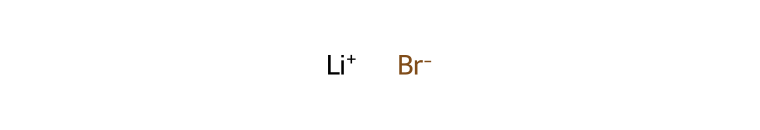}} \\[4pt]
DTD & 1,3,2-Dioxathiolane 2,2-dioxide (ethylene sulfate) & $\text{C}_2\text{H}_4\text{O}_4\text{S}$ & \raisebox{-0.45\height}{\includegraphics[width=3.6cm]{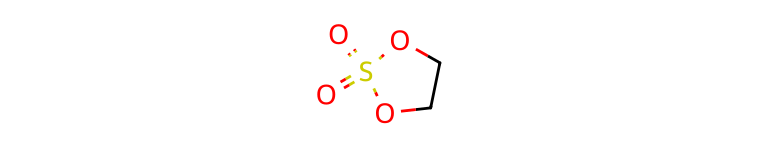}} \\[4pt]
DFEC & 4,5-Difluoro-1,3-dioxolan-2-one (difluoroethylene carbonate) & $\text{C}_3\text{H}_2\text{F}_2\text{O}_3$ & \raisebox{-0.45\height}{\includegraphics[width=3.6cm]{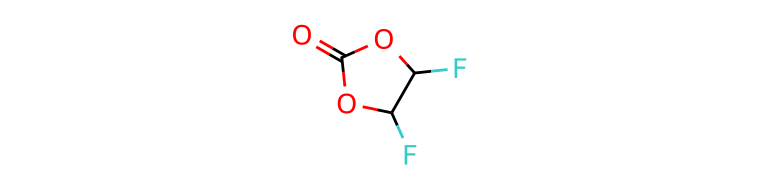}} \\[4pt]
TFPC & 4-(Trifluoromethyl)-1,3-dioxolan-2-one (trifluoropropylene carbonate) & $\text{C}_4\text{H}_3\text{F}_3\text{O}_3$ & \raisebox{-0.45\height}{\includegraphics[width=3.6cm]{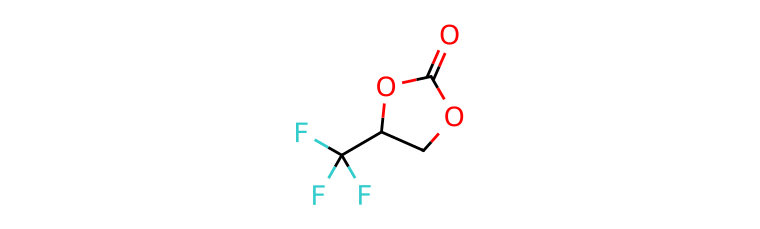}} \\[4pt]
LiPO2F2 & Lithium difluorophosphate & $\text{LiPO}_2\text{F}_2$ & \raisebox{-0.45\height}{\includegraphics[width=3.6cm]{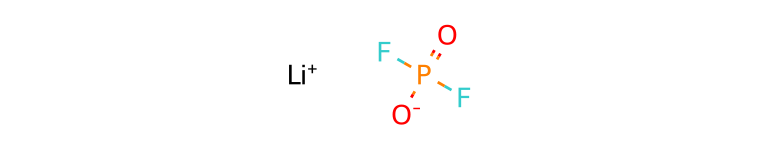}} \\[4pt]
FEC & Fluoroethylene carbonate (4-fluoro-1,3-dioxolan-2-one) & $\text{C}_3\text{H}_3\text{FO}_3$ & \raisebox{-0.45\height}{\includegraphics[width=3.6cm]{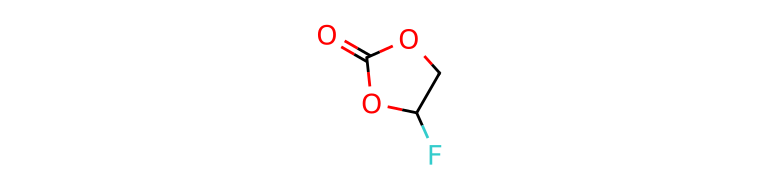}} \\[4pt]
VC & Vinylene carbonate (1,3-dioxol-2-one) & $\text{C}_3\text{H}_2\text{O}_3$ & \raisebox{-0.45\height}{\includegraphics[width=3.6cm]{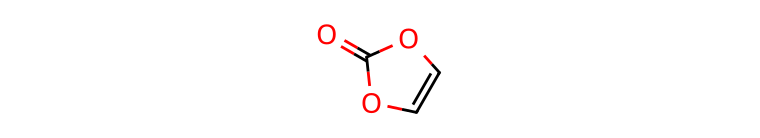}} \\[4pt]
LiNO3 & Lithium nitrate & $\text{LiNO}_3$ & \raisebox{-0.45\height}{\includegraphics[width=3.6cm]{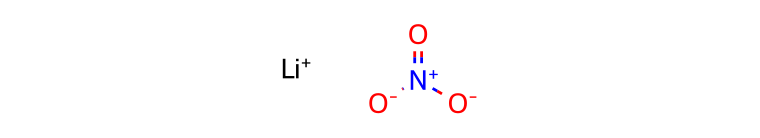}} \\[4pt]
MMDS & Methylene methanedisulfonate (1,5,2,4-dioxadithiane 2,2,4,4-tetraoxide) & $\text{C}_2\text{H}_4\text{O}_6\text{S}_2$ & \raisebox{-0.45\height}{\includegraphics[width=3.6cm]{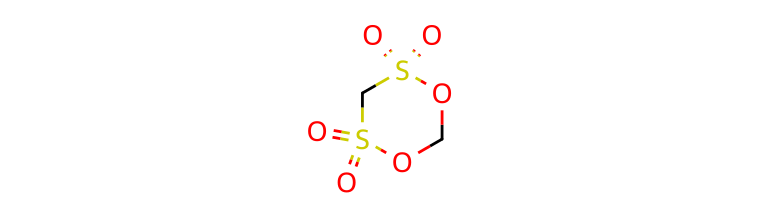}} \\[4pt]
TMPO & Trimethyl phosphate & $\text{C}_3\text{H}_9\text{O}_4\text{P}$ & \raisebox{-0.45\height}{\includegraphics[width=3.6cm]{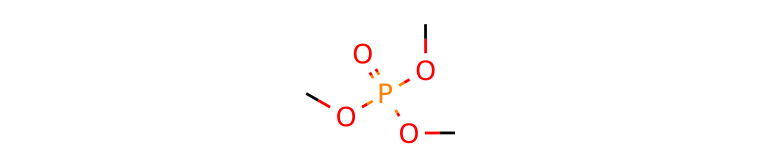}} \\[4pt]
TFP & Tris(2,2,2-trifluoroethyl) phosphate & $\text{C}_6\text{H}_6\text{F}_9\text{O}_4\text{P}$ & \raisebox{-0.45\height}{\includegraphics[width=3.6cm]{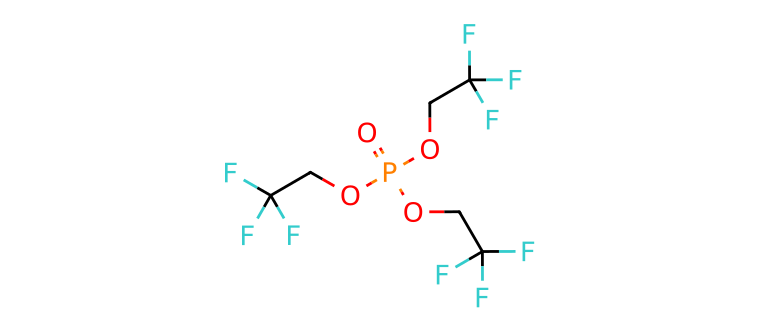}} \\[4pt]
LiBF4 & Lithium tetrafluoroborate & $\text{LiBF}_4$ & \raisebox{-0.45\height}{\includegraphics[width=3.6cm]{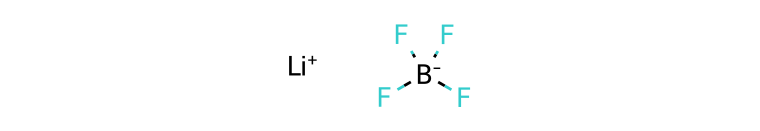}} \\[4pt]
DFD & Bis(fluoromethyl) carbonate & $\text{C}_3\text{H}_4\text{F}_2\text{O}_3$ & \raisebox{-0.45\height}{\includegraphics[width=3.6cm]{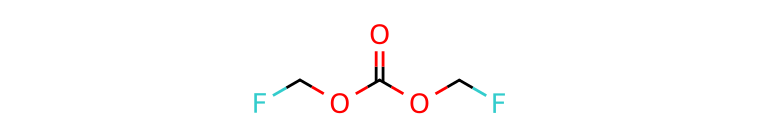}} \\[4pt]
ES & Ethylene sulfite (1,3,2-dioxathiolane 2-oxide) & $\text{C}_2\text{H}_4\text{O}_3\text{S}$ & \raisebox{-0.45\height}{\includegraphics[width=3.6cm]{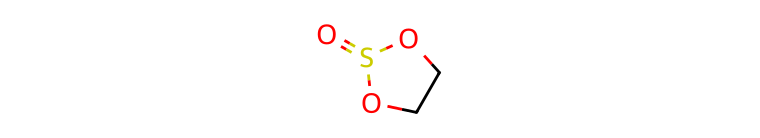}} \\[4pt]
PS & 1,3-Propane sultone (1,2-oxathiolane 2,2-dioxide) & $\text{C}_3\text{H}_6\text{O}_3\text{S}$ & \raisebox{-0.45\height}{\includegraphics[width=3.6cm]{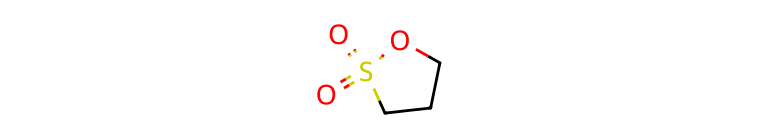}} \\[4pt]
PST & Prop-1-ene-1,3-sultone (1,2-oxathiole 2,2-dioxide) & $\text{C}_3\text{H}_4\text{O}_3\text{S}$ & \raisebox{-0.45\height}{\includegraphics[width=3.6cm]{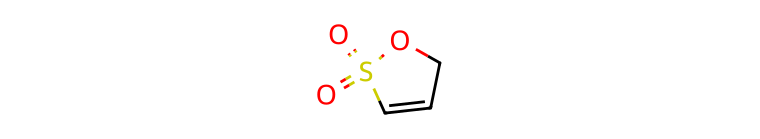}} \\[4pt]
VEC & Vinyl ethylene carbonate (4-ethenyl-1,3-dioxolan-2-one) & $\text{C}_5\text{H}_6\text{O}_3$ & \raisebox{-0.45\height}{\includegraphics[width=3.6cm]{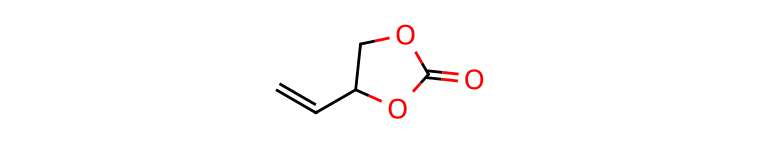}} \\[4pt]
\end{longtable}

% =========================================================================
\section{Supplementary References}
\label{sec:si_refs}
% =========================================================================

\begingroup
\small
\raggedright
\begin{list}{}{%
  \settowidth{\labelwidth}{[7]}%
  \setlength{\leftmargin}{\labelwidth}%
  \addtolength{\leftmargin}{\labelsep}%
  \setlength{\itemsep}{4pt}%
  \setlength{\parsep}{0pt}%
}
\sibibitem{1}{T.~Verstraelen, P.~W. Ayers, V.~Van~Speybroeck, and M.~Waroquier. {ACKS2}: Atom-condensed {Kohn-Sham DFT} approximated to second order. \emph{The Journal of Chemical Physics}, 138(7):074108, 2013. \doi{10.1063/1.4791569}.}

\sibibitem{2}{Tom Darden, Darrin York, and Lee Pedersen. Particle mesh {Ewald}: An $N\cdot\log(N)$ method for {Ewald} sums in large systems. \emph{The Journal of Chemical Physics}, 98(12):10089-10092, 1993. \doi{10.1063/1.464397}.}

\sibibitem{3}{Ulrich Essmann, Lalith Perera, Max~L. Berkowitz, Tom Darden, Hsing Lee, and Lee~G. Pedersen. A smooth particle mesh {Ewald} method. \emph{The Journal of Chemical Physics}, 103(19):8577-8593, 1995. \doi{10.1063/1.470117}.}

\sibibitem{4}{In-Chul Yeh and Max~L. Berkowitz. {Ewald} summation for systems with slab geometry. \emph{The Journal of Chemical Physics}, 111(7):3155-3162, 1999. \doi{10.1063/1.479595}.}

\sibibitem{5}{Thomas Brumme, Matteo Calandra, and Francesco Mauri. Electrochemical doping of few-layer {ZrNCl} from first principles: Electronic and structural properties in field-effect configuration. \emph{Physical Review B}, 89(24):245406, 2014. \doi{10.1103/PhysRevB.89.245406}.}

\sibibitem{6}{Bj{\"o}rn~O. Roos, Peter~R. Taylor, and Per~E.~M. Sigbahn. A complete active space {SCF} method ({CASSCF}) using a density matrix formulated super-{CI} approach. \emph{Chemical Physics}, 48(2):157-173, 1980. \doi{10.1016/0301-0104(80)80045-0}.}

\sibibitem{7}{Greg Landrum, Paolo Tosco, Ricardo Rodriguez, Brian Kelley, David Cosgrove, Riccardo Vianello, Peter Gedeck, Nadine Schneider, Eisuke Kawashima, Gareth Jones, Dan Nealschneider, Andrew Dalke, Matt Swain, Samo Turk, Alexander Savelyev, Alain Vaucher, Maciej W{\'o}jcikowski, Ichiru Take, Vincent~F. Scalfani, Rachel Walker, Kazuya Ujihara, Daniel Probst, Guillaume Godin, Axel Pahl, Juuso Lehtivarjo, Francois Berenger, Jason Biggs, Strets123, JP, and DoliathGavid. {RDKit}: Open-source cheminformatics. \emph{Zenodo}, 2026. \doi{10.5281/zenodo.591637}.}
\end{list}
\endgroup
\end{document}